\documentclass[particles,article,accept,oneauthor,pdftex,10pt,a4paper]{Definitions/mdpi}
\IfFileExists{aas_macros.sty}{\usepackage{aas_macros}}{}
\usepackage{amsmath,amssymb,bm,graphicx,booktabs,microtype,color,lineno}
\providecommand{\doi}[1]{\href{https://doi.org/#1}{\nolinkurl{doi:#1}}}
\newcommand{\Tr}{\operatorname{Tr}}
\newcommand{\tr}{\operatorname{tr}}

\newcommand{\dd}{\mathrm{d}}
\newcommand{\ii}{\mathrm{i}}
\newcommand{\J}{\mathcal J}
\newcommand{\F}{\mathcal F}

\newcommand{\avg}[1]{\left\langle #1\right\rangle}
\newcommand{\one}{\mathbf{1}}
\newcommand{\Sgap}{{}^{1}S_0}
\newcommand{\Pgap}{{}^{3}P_2}
\definecolor{red}{rgb}{0.8,0,0}
\definecolor{violet}{rgb}{0.4,0,0.4}
\definecolor{green}{rgb}{0,0.5,0.0}
\definecolor{navy}{rgb}{0.0,0.0,0.6}
\definecolor{orange}{rgb}{0.8,0.2,0.0}

\firstpage{1}
\articlenumber{xxx-xxx}
\doinum{10.3390/particles10xxxxx}
\pubvolume{xx}
\issuenum{y}
\pubyear{2026}
\copyrightyear{2026}
\history{Received:  202x; Accepted:  202x;  Published: 202x }
\updates{yes}
\pdfoutput=1

\Title{ Superfluid current conversion at a transparent singlet--triplet pairing interface in neutron matter}
\Author{
 Armen Sedrakian    $^{1,2}$\orcidA{}
            }
\address{\noindent
$^{1}$ \quad \textls[-25]{Institute of Theoretical Physics, University of Wroc\l{}aw, 50-204 Wroc\l{}aw, Poland} \\
$^{2}$ \quad  Frankfurt Institute for Advanced Studies, D-60438 Frankfurt am Main,
  Germany}

\corres{Correspondence: sedrakian@fias.uni-frankfurt.de}

\AuthorNames{ Armen Sedrakian}

\abstract{We address the problem of how a neutron supercurrent is
  transmitted through the interface between the $^1S_0$ and $^3P_2$
  superfluid phases in neutron stars, where the pairing symmetry
  changes and the current carried by singlet pairs must be converted
  into a current of triplet pairs. Starting from the Nambu--Gor'kov
  formalism with a separable pairing interaction, we show that for
  spin-independent quasiparticle propagation and a fixed real triplet
  tensor the equilibrium current--phase relation contains only even
  Josephson harmonics. We then derive the coupled two-channel
  Ginzburg--Landau equations from the microscopic grand potential and
  solve them numerically for a transparent, continuous interface with
  model profiles of the local critical temperatures. The two
  condensates are coupled only at quartic order; this coupling locks
  their relative phase at $\pm\pi/2$ in the absence of flow, and
  deviations from this value transfer current between the two channels
  while the total neutron current is conserved. If both pairing
  channels become locally critical at the center of the transition
  layer, the maximum stationary current
  decreases inversely with the layer width for broad layers. If pairing persists throughout the
  layer, the maximum current increases with the width. We
  conclude that the strength of the pairing in the transition layer,
  rather than the change of pairing symmetry or the absence of the
  first harmonic, determines whether the interface acts as a weak
  link.}


\begin{document}

\section{Introduction}

Microscopic calculations of neutron matter favour pairing in the
spin-singlet \(\Sgap\) channel at low densities and suggest that
pairing in the coupled spin-triplet \(\Pgap\)--\({}^{3}F_2\) channel
may occur above nuclear saturation density~\cite{Sedrakian2019}.  When
the neutron superfluid in a neutron star decelerates or accelerates,
its quantized vortices may cross the interface between the two phases;
for reviews see Refs.~\cite{Haskell2018,Link2026}.  A neutron current
normal to this interface must pass through a region in which the
pairing symmetry changes. Sedrakian and Rau \cite{Sedrakian2025}
considered the Josephson response of such an interface and its
possible coupling to the proton superconductor to neutron superfluid
via entrainment, see Ref.~\cite{Allard2021} and references
therein. The entrainment (Andreev--Bashkin) effect arises in
multicomponent superfluids: the mass current of each component depends
on the superfluid velocities of all components, so that the flow of
one condensate carries along a non-dissipative current of the
other~\cite{Andreev1976}.  In Ref.~\cite{Sedrakian2025} the two sides
of the interface were described by scalar condensate fields and a
phenomenological pair-transfer boundary condition at a sharp planar
interface. It was recognized there that $P$-wave pairing would
complicate this simplified picture, since both the symmetry and the
strength of the interface current depend on the microscopic difference
between singlet and triplet pairing.

In condensed matter physics it is known that the leading Josephson
harmonic between singlet and triplet superconductors is suppressed
when spin is conserved~\cite{Hasegawa1998,Asano2003,Lu2009}, and that
spin-dependent scattering can lift this selection rule. Similar
arguments are expected to apply to the interface between the $S$-wave
and $P$-wave neutron superfluids. The mixed neutron
\(\Sgap\)--\(\Pgap\) GL functional was studied
earlier by Yasui, Inotani and Nitta~\cite{Yasui2020} for homogeneous
matter. Here we address the inhomogeneous transport problem. We go
beyond the assumptions of Ref.~\cite{Sedrakian2025} by keeping the
spin structure of the triplet gap and by allowing the two pairing
amplitudes to vary continuously through the transition, in a specific
model: a planar interface, spin-degenerate propagation in
the normal state, and a fixed real triplet tensor. A vanishing first
harmonic does not tell us whether the interface acts as a weak link. The
two condensates are pairing channels of the \emph{same} fermion
species, so that a transparent interface between them need not have
two independently conserved condensate currents. The question is
therefore how the current carried by singlet pairs on one side becomes
a current of triplet pairs on the other.

We start from the Nambu--Gor'kov formalism
and adopt a schematic separable pairing interaction in the
$\Sgap$ and $\Pgap$ channels. This allows us to retain the
spin and angular dependence of the pairing interaction
while identifying those features of the Josephson effect
which follow from the symmetries of the two condensates
and are largely independent of the microscopic details
of the interaction. Subsequently, we derive the GL
 functional from the underlying microscopic
thermodynamic potential and use it to study self-consistently
the spatial variation of the two order parameters and the
conversion of the supercurrent across the interface.

The microscopic determination of the magnitudes and density dependence
of the neutron pairing gaps remains an active area of research. The
results depend on the underlying nucleon--nucleon interaction, the
inclusion of three-body forces, the treatment of short- and long-range
correlations, medium polarization effects, and, at sufficiently high
densities, relativistic corrections
\cite{Ding2016,Drischler2017,Urban2020,Ramanan2021,Krotscheck2023,Krotscheck2026}.
The $\Sgap$ gap at low densities is fairly well constrained, but the
magnitude and density range of the $\Pgap$ gap are
not~\cite{Sedrakian2019}, so that it is not known whether the density
intervals of the two types of pairing overlap. We therefore consider
different model profiles of the local critical temperatures and
examine the sensitivity of the Josephson current to the pairing in the
transition layer. In particular, recent variational and
parquet-diagram calculations suggest that short-range correlations can
substantially reduce the effective spin--orbit interaction in the
triplet channel, leading to a strong suppression of the $\Pgap$
pairing gap \cite{Krotscheck2023,Krotscheck2026}.

Ginzburg--Landau theory has a long history in the physics of
neutron-star superfluids. For the $\Pgap$ neutron condensate the GL
functional was derived in Refs.~\cite{Richardson1972,Fujita1972} and
developed by Sauls and collaborators, who determined the equilibrium
phases near the critical temperature, the strong-coupling corrections,
and the structure of quantized vortices and their response to magnetic
fields~\cite{Sauls1978,Muzikar1980,Sauls1982,Vulovic1984}. The GL
description of the coupled neutron superfluid and proton
superconductor, including their mutual entrainment, was given in
Refs.~\cite{Alpar1984,Sedrakian1980,Sedrakian1991}. More recently,
Yasui, Nitta and collaborators extended the $\Pgap$ functional to
higher orders in the order parameter and to strong magnetic fields,
and found a rich phase diagram together with topological defects
which are considerably more complex than the vortices of a scalar
condensate, among them non-Abelian half-quantized
vortices~\cite{Masuda2016,Mizushima2017,Yasui2019a,Yasui2019b,Masuda2020}.
In the present work we neglect the proton condensate and the
entrainment, and consider only the charge-neutral $\Sgap$ and $\Pgap$
neutron condensates. The treatment of the $\Sgap$ condensate is
standard and follows the BCS theory and its GL counterpart~\cite{Gorkov1959}.

This work is organized as follows. In Sec.~\ref{sec:micro} we
formulate the pairing problem for the two channels, derive the grand
potential and the gap equations, and define the neutron current
through the interface. Section~\ref{sec:sym} gives the quasiparticle
spectra and establishes the symmetry which removes the odd harmonics
from the current--phase relation. In Sec.~\ref{sec:gl} we derive the
two-channel GL functional, the coupled GL equations and the balance
law for the current, and obtain the current--phase relation in closed
form for a localized overlap with fixed condensate amplitudes.
Section~\ref{sec:num} presents the numerical solutions
for two profiles of the pairing strength, including
the current--phase relation across the interface,
the maximum current and the stability of the
stationary branches. Section~\ref{sec:discussion} relates these
results to the Josephson mechanism in neutron stars.
Section~\ref{sec:conclusions} summarizes our conclusions.
Appendix~\ref{app:tunnel} treats weak tunnelling between separate
reservoirs. Appendix~\ref{sec:rigid} considers a transparent
interface with either a sharp or a smooth prescribed pairing profile.
Appendix~\ref{app:qc} gives the self-consistent quasiclassical
equations for temperatures beyond the GL regime. We set $k_B=1$ and
keep $\hbar$ in the equations.

\section{Microscopic formulation of the pairing problem}
\label{sec:micro}

\subsection{Pairing interaction and angular-momentum projection}

Consider an interface between the $S$ and $P$ superfluids. We assume
translational invariance parallel to the interface and denote by \(x\)
the coordinate normal to it with the origin $x=0$ on the interface.
At temperatures small compared with the Fermi energy the local neutron
quasiparticle Hamiltonian in the normal state is given by
%---------
\begin{equation}
h_0(\bm k,x)=\xi_{\bm k}(x)\one,\qquad
 \xi_{\bm k}(x)\simeq\hbar v_F(x)[k-k_F(x)],
 \label{eq:normal}
\end{equation}
%-----------
where the quasiparticle energy is measured relative to the chemical
potential, $\one$ denotes the $2\times 2$ unit matrix in spin space, $k_F$ is the
Fermi wave number and $v_F(x)$ is the Fermi velocity
which incorporates the momentum dependence of the normal self-energy
near the Fermi surface. Thus, we assume that the normal state is
unpolarized and that the quasiparticle spectrum is spin degenerate.
The pairing interaction retains its spin and angular dependence. The
preference for the $J=2$ channel among the spin-triplet $P$ waves
arises primarily from the spin--orbit component of the
neutron--neutron interaction, while the tensor interaction couples the
$\Pgap$ and ${}^{3}F_2$ partial waves. We neglect this coupling in what follows.

For two neutrons with total isospin \(1\), fermionic antisymmetry
of the wave function requires even orbital angular momentum for spin
zero and odd orbital angular momentum for spin one.  The gap matrix
satisfies
\begin{eqnarray}
  \hat\Delta(-\hat{\bm k},x)=-\hat\Delta^{T}(\hat{\bm k},x), \qquad
  \hat{\Delta}(\hat{\boldsymbol{k}},
  x)=\left(\begin{array}{ll}\Delta_{\uparrow \uparrow}
             & \Delta_{\uparrow \downarrow} \\ \Delta_{\downarrow \uparrow} & \Delta_{\downarrow \downarrow}\end{array}\right),
 \label{eq:antisym}
\end{eqnarray}
where the hat on $\hat\Delta$ denotes a matrix in spin space and
$\hat{\bm k}=\bm k/|\bm k|$ is a unit vector.
Coupling the orbital harmonics $Y_{Lm}$ to the spin matrices
$\chi_{S\mu}$ gives the spin-angular basis for the partial wave
\({}^{2S+1}L_J\),
\begin{equation}
 \mathcal Y^{JM}_{LS}(\hat{\bm k})
 =\sum_{m\mu}\langle Lm,S\mu|JM\rangle
       Y_{Lm}(\hat{\bm k})\chi_{S\mu}.
 \label{eq:spinangular}
\end{equation}
The spin-singlet basis matrix \(\chi_{00}\) is
proportional to \(\ii\sigma_y\), whereas the three spin-triplet basis
matrices span the space generated by \(\sigma_i (\ii\sigma_y)\), with
\(i=1,2,3\), where $\sigma_i$ are the spin Pauli matrices. For \(L=S=1\) the
product of the two vector representations separates into a
trace, an antisymmetric tensor and a symmetric traceless
tensor, corresponding to \(J=0,1,2\), respectively.
Consequently a general pure \(\Pgap\) field is described by
a complex symmetric traceless $3\times 3$ tensor \(A_{ij}(x)\),
\begin{equation}
 \hat\Delta(\hat{\bm k},x)
  =\left[\psi(x)\one+\sum_{ij}\sigma_i A_{ij}(x)\hat k_j\right]
              \ii\sigma_y .
 \label{eq:tensorgap}
\end{equation}
The tensor \(A_{ij}\) has five independent complex components. In what
follows, we adopt the specific form \(A_{ij}(x)=a(x)Q_{ij}\), where
\(a(x)\) is a complex scalar amplitude and \(Q_{ij}\) is a fixed real,
symmetric, traceless tensor normalized according to
\(\operatorname{tr}Q^2=3\).

We transform the conventional particle--hole spinor to a basis in
which the hole components are time reversed,
$\widetilde{\Psi}_{\bm k}=U\Psi_{\bm k}$, with
\begin{equation}
\Psi_{\boldsymbol{k}}=
\begin{pmatrix}
c_{\boldsymbol{k}\uparrow}\\
c_{\boldsymbol{k}\downarrow}\\
c^\dagger_{-\boldsymbol{k}\uparrow}\\
c^\dagger_{-\boldsymbol{k}\downarrow}
\end{pmatrix},
\qquad
\widetilde{\Psi}_{\boldsymbol{k}}=
\begin{pmatrix}
c_{\boldsymbol{k}\uparrow}\\
c_{\boldsymbol{k}\downarrow}\\
c^\dagger_{-\boldsymbol{k}\downarrow}\\
-c^\dagger_{-\boldsymbol{k}\uparrow}
\end{pmatrix},
\qquad
U=\begin{pmatrix}
\mathbf{1}&0\\
0&\ii\sigma_y
\end{pmatrix}.
\label{eq:nambu_basis}
\end{equation}
In this convention the common spin factor
\(\ii\sigma_y\) disappears from the off-diagonal pairing block of the
Bogoliubov--de Gennes (BdG) Hamiltonian after redefining
\[
D=\hat{\Delta}(-\ii\sigma_y)
=\psi\mathbf{1}
+a\,\boldsymbol{\sigma}\cdot Q\hat{\boldsymbol{k}}.
\]

We adopt an effective separable pairing interaction in the $S$ and $P$
 channels, neglecting its radial momentum dependence in the
vicinity of the Fermi surface but keeping its spin and angular
dependence,
\begin{equation}
  V(\hat{\bm{k}},\hat{\bm{k}}';x)
  =-\sum_{i=S,P}g_i(x)
  \Gamma_i(\hat{\bm{k}})\otimes
  \Gamma_i^\dagger(\hat{\bm{k}}'),
  \label{eq:kernel}
\end{equation}
where $g_i>0$ are the effective coupling constants in the
respective pairing channels. The singlet and triplet vertices entering Eq.~\eqref{eq:kernel} are
\[
\Gamma_S=\mathbf{1},\qquad
\Gamma_P(\hat{\boldsymbol{k}})
=\boldsymbol{\sigma}\cdot Q\hat{\boldsymbol{k}}.
\]

The action of the interaction kernel on a momentum-dependent
spin matrix $M(\hat{\bm{k}})$ is obtained by contracting the
spin indices and integrating over the directions of the
relative momentum on the Fermi surface,
\begin{equation}
  \mathcal V[M](\hat{\bm{k}};x)
  =-\sum_{i=S,P}g_i(x)\Gamma_i(\hat{\bm{k}})
  \int\frac{\dd\Omega_{\bm{k}'}}{4\pi}
  \frac12\tr\left[
    \Gamma_i^\dagger(\hat{\bm{k}}')
    M(\hat{\bm{k}}')
  \right].
\end{equation}
Introducing the inner product
\begin{equation}
  (M,N)=\avg{\frac12\tr(M^\dagger N)},
\end{equation}
where the angular brackets denote an average over the Fermi
surface, we can write the interaction in the compact form
\begin{equation}
  \mathcal V[M]=-\sum_{i=S,P}
    g_i(x)\Gamma_i(\Gamma_i,M).
  \label{eq:separable}
\end{equation}
With the normalization $\tr Q^2=3$, the pairing vertices
satisfy the orthonormality condition
$(\Gamma_i,\Gamma_j)=\delta_{ij}$.

\subsection{Bogoliubov--de Gennes Hamiltonian and Nambu--Gor'kov propagator}
\label{sec:BdG_action}

In the Nambu basis $\widetilde{\Psi}_{\boldsymbol{k}}$ defined by Eq.~\eqref{eq:nambu_basis},
the mean-field Hamiltonian for a locally homogeneous state is
\begin{equation}
 \mathcal H_{\rm BdG}=
 \begin{pmatrix}
 \xi_{\bm k}\one & D \\
 D^\dagger & -\xi_{\bm k}\one
 \end{pmatrix},
 \qquad D=\hat\Delta(-\ii\sigma_y).
 \label{eq:bdg}
\end{equation}
The gap matrix \(\hat{\Delta}\) in the original particle--hole basis
satisfies the antisymmetry condition \eqref{eq:antisym}, whereas the
transformed pairing matrix \(D\) satisfies
\(D(\hat{\boldsymbol{k}})=\sigma_y
D^T(-\hat{\boldsymbol{k}})\sigma_y\).  The inverse normal-state Green function
in the same Nambu basis is
\begin{equation}\label{eq:G_normal}
  \mathcal G_0^{-1}=\ii\omega_n-\xi_{\bm k}\tau_3,
  \end{equation}
where \(\tau_i\)
are Pauli matrices in particle--hole space.
The full Nambu--Gor'kov propagator is
\begin{equation}
 \mathcal G=(\ii\omega_n-\mathcal H_{\rm BdG})^{-1}
 =\begin{pmatrix}G&F\\ \bar F&\bar G\end{pmatrix},
 \label{eq:gor}
\end{equation}
where $\omega_n=(2n+1)\pi T$ is a fermionic Matsubara frequency.  For
homogeneous matter, the quasiparticle dispersion relation is a scalar
in spin space and the off-diagonal blocks of $\mathcal H_{\rm BdG}^2$
therefore vanish.  Writing $B=\omega_n^2+\xi_{\bm k}^2$,
$U_1=B\one+DD^\dagger$ and $U_2=B\one+D^\dagger D$, multiplication by
$\ii\omega_n+\mathcal H_{\rm BdG}$ gives
\begin{equation}
 \mathcal G=-\begin{pmatrix}
 (\ii\omega_n+\xi_{\bm k})U_1^{-1}&D U_2^{-1}\\
 D^\dagger U_1^{-1}&(\ii\omega_n-\xi_{\bm k})U_2^{-1}
 \end{pmatrix}.
 \label{eq:ginv}
\end{equation}
In particular the anomalous propagator is given by $F=-U_1^{-1}D$ since $U_1D=DU_2$. Across an
interface the gaps depend on position, and the inverse in
Eq.~\eqref{eq:gor} acts on the spatial coordinates as well.
Equation~\eqref{eq:ginv} is then recovered only in the locally
homogeneous limit, in which the derivatives of the gaps are neglected.

\subsection{Grand potential, gap equations and neutron current}

We perform a Hubbard--Stratonovich transformation of
the separable interaction \eqref{eq:separable} in the
particle--particle channel, introducing the complex
pairing fields $\psi$ and $a$. The resulting action
is quadratic in the fermionic fields. For a given
configuration of the pairing fields, the full
Nambu--Gor'kov propagator obeys the Dyson equation
\begin{equation}
 \mathcal G=(\mathcal G_0^{-1}-\Sigma)^{-1}
 =(1-\mathcal G_0\Sigma)^{-1}\mathcal G_0,
 \qquad
 \Sigma=\begin{pmatrix}
  0&D\\
  D^\dagger&0
 \end{pmatrix},
 \label{eq:Dyson}
\end{equation}
where $\Sigma$ is the pairing self-energy.
Integrating out the fermionic degrees of freedom
and restricting ourselves to static pairing fields,
we obtain the mean-field grand potential relative
to the normal state
\begin{equation}
 \Omega[\psi,a]-\Omega_N
 =\int\dd^3r\left(\frac{|\psi|^2}{g_S}
                 +\frac{|a|^2}{g_P}\right)
 -\frac{T}{2}\sum_n
 \operatorname{Tr}\ln(1-\mathcal G_0\Sigma),
 \label{eq:action}
\end{equation}
where the sum is over the fermionic Matsubara frequencies,
$\omega_n=(2n+1)\pi T,$ $n=0,\pm1,\pm2,\ldots$.  The trace in this
equation includes orbital, Nambu and spin indices; the factor \(1/2\)
compensates Nambu doubling.  For inhomogeneous fields it is understood
as a functional trace over spatial coordinates {\it and }internal
indices.  Apart from the full trace $(\operatorname{Tr})$, below we
will use $\operatorname{tr}_s$ and $\operatorname{tr}_N$ which denote
traces over spin and Nambu (particle--hole) indices, respectively.
The logarithm in Eq.~\eqref{eq:action} already incorporates
the normal-state subtraction. We use the same ultraviolet cutoff
in the fermionic contribution and in the gap equations.

For a homogeneous system, translational invariance ensures that the
normal-state Green function \eqref{eq:G_normal} is diagonal in
momentum space. Therefore, the factor under the log
in Eq.~\eqref{eq:action} is
\begin{equation}
1-\mathcal G_0\Sigma =
 \begin{pmatrix}
  \mathbf{1}&-\dfrac{D}{\ii\omega_n-\xi_{\bm{k}}}\\[6pt]
  -\dfrac{D^\dagger}{\ii\omega_n+\xi_{\bm{k}}}
  &\mathbf{1}
\end{pmatrix},
\label{eq:Dyson_2}
\end{equation}
where we use the explicit expressions for the diagonal elements of the
normal-state propagator in the Nambu space, each element
corresponding to the particle and hole propagators given by
\( G_0(\bm k,\ii\omega_n) =(\ii\omega_n-\xi_{\bm k})^{-1},\) and
 \( \bar G_0(\bm k,\ii\omega_n) =-G_0(-\bm k,-\ii\omega_n)\), respectively.

The determinant of Eq.~\eqref{eq:Dyson_2} in the combined Nambu and
spin spaces can be reduced to a determinant in spin space alone (using
the determinant identity
$\det\left(\begin{smallmatrix} A&B\\ C&E\end{smallmatrix}\right) =\det
E\,\det(A-BE^{-1}C)$)
\begin{align}
 \det_{N,s}(1-\mathcal G_0\Sigma)
 &=\det_s\left[
 \mathbf{1}-\frac{DD^\dagger}
 {(\ii\omega_n-\xi_{\bm{k}})
  (\ii\omega_n+\xi_{\bm{k}})}
 \right]=\det_s\left[
 \mathbf{1}+
 \frac{DD^\dagger}{\omega_n^2+\xi_{\bm{k}}^2}
 \right].
\end{align}
Employing the identity $\tr\ln A=\ln\det A$, the trace
over Nambu and spin indices becomes
\begin{equation}
 \tr_{N,s}\ln(1-\mathcal G_0\Sigma)
 =\tr_s\ln\left[
 \mathbf{1}+
 \frac{DD^\dagger}{\omega_n^2+\xi_{\bm{k}}^2}
 \right].
\end{equation}
In the weak-coupling approximation and for temperatures small compared with
the Fermi energy, we decompose the momentum
integration into an integration over the quasiparticle energy
$\epsilon$ relative to the Fermi surface and an angular average,
\begin{equation}
 \int\frac{\dd^3 k}{(2\pi)^3}
 \simeq N(0)\int\dd\epsilon
 \int\frac{\dd\Omega_{\bm{k}}}{4\pi},
\end{equation}
where $N(0)$ is the density of states at the Fermi surface
per spin projection. The spin degeneracy is accounted for
explicitly by the spin trace.
The resulting thermodynamic potential density relative to
the normal state becomes
\begin{equation}
 \frac{1}{V}(\Omega-\Omega_N)=\frac{|\psi|^2}{g_S}+\frac{|a|^2}{g_P}
 \quad-\frac{N(0)T}{2}\sum_n
 \int\dd\epsilon\,
 \avg{\tr_s\ln\left[
 \mathbf{1}+
 \frac{DD^\dagger}{\omega_n^2+\epsilon^2}
 \right]}.
 \label{eq:uniformlog}
\end{equation}
For a pure singlet condensate, $D=\psi\mathbf{1}$,
the spin trace gives a factor of two, which cancels the
factor $1/2$ associated with Nambu doubling and
the standard BCS expression is recovered.

To derive the gap equations, we find the stationary points of the
thermodynamic potential~\eqref{eq:action} with respect to variations
of the order parameters at fixed temperature and chemical
potential. We treat the complex fields and their conjugates as
independent variables and introduce the notation $\Delta_S=\psi$ and
$\Delta_P=a$, so that
\begin{equation}
 D(\bm r,\hat{\bm k})=
 \sum_{i=S,P}\Delta_i(\bm r)\Gamma_i(\hat{\bm k}).
\end{equation}
The corresponding variation of the conjugate gap matrix is
\begin{equation}
 \delta D^\dagger(\bm r,\hat{\bm k})=
 \sum_{i=S,P}\delta\Delta_i^*(\bm r)
 \Gamma_i^\dagger(\hat{\bm k}).
\end{equation}

Consider first the variation of the fermionic contribution
to the thermodynamic potential. Employing the identity
\begin{equation}
 \delta\Tr\ln A=\Tr(A^{-1}\delta A),
\end{equation}
and noting that the normal-state propagator $\mathcal G_0$
is independent of the pairing fields, we obtain
\begin{align}
 \delta\Omega_{\rm f}
 &=-\frac{T}{2}\sum_n
 \delta\Tr\ln(1-\mathcal G_0\Sigma)
=\frac{T}{2}\sum_n
 \Tr\left[(1-\mathcal G_0\Sigma)^{-1}
 \mathcal G_0\,\delta\Sigma\right]
=\frac{T}{2}\sum_n
 \Tr(\mathcal G\,\delta\Sigma),
 \label{eq:variation_fermion}
\end{align}
where in the last step we have used the Dyson equation \eqref{eq:Dyson}.
The variation of the pairing self-energy with respect to
the conjugate fields is confined to the lower off-diagonal
block of the Nambu matrix. Consequently,
\begin{equation}
 \mathcal G\,\delta\Sigma
 =
 \begin{pmatrix}
 G & F\\
 \bar F & \bar G
 \end{pmatrix}
 \begin{pmatrix}
 0&0\\
 \delta D^\dagger&0
 \end{pmatrix}
 =
 \begin{pmatrix}
 F\delta D^\dagger&0\\
 \bar G\delta D^\dagger&0
 \end{pmatrix}.
\end{equation}
Taking the trace over the Nambu indices leaves only the
product of the anomalous propagator $F$ and the variation
of the conjugate gap matrix,
\begin{equation}
 \tr_N(\mathcal G\,\delta\Sigma)
 =F\delta D^\dagger .
\end{equation}

For spatially inhomogeneous condensates it is convenient
to introduce the mixed coordinate--momentum representation
of the anomalous propagator,
\begin{equation}
 F(\bm r,\bm k,\ii\omega_n)
 =\int\dd^3s\,e^{-\ii\bm k\cdot\bm s}
 F\left(\bm r+\frac{\bm s}{2},
        \bm r-\frac{\bm s}{2},\ii\omega_n\right),
\end{equation}
where $\bm r$ and $\bm s$ are the center-of-mass and
relative coordinates of the neutron pair, respectively.
The remaining trace over spatial coordinates and spin
indices in Eq.~\eqref{eq:variation_fermion} can then be
written as
\begin{align}
 \delta\Omega_{\rm f}
 &=\frac{T}{2}\sum_n\int\dd^3r
 \int_{\rm shell}\frac{\dd^3k}{(2\pi)^3}
 \tr_s\left[
 F(\bm r,\bm k,\ii\omega_n)
 \delta D^\dagger(\bm r,\hat{\bm k})
 \right].
\end{align}
Adding the variation of the first term on the right-hand
side of Eq.~\eqref{eq:action}, we obtain
\begin{align}
 \delta\Omega
 &=\sum_{i=S,P}\int\dd^3r\,
 \delta\Delta_i^*(\bm r)
 \biggl\{
 \frac{\Delta_i(\bm r)}{g_i(\bm r)}
 +T\sum_n
 \int_{\rm shell}\frac{\dd^3k}{(2\pi)^3}
 \frac12\tr_s\left[
 \Gamma_i^\dagger(\hat{\bm k})
 F(\bm r,\bm k,\ii\omega_n)
 \right]\biggr\}.
\end{align}
Since the variations $\delta\Delta_i^*(\bm r)$ are
arbitrary and independent, the stationarity condition
$\delta\Omega/\delta\Delta_i^*(\bm r)=0$ yields the
coupled gap equations
\begin{equation}
 \Delta_i(\bm r)=
 -g_i(\bm r)T\sum_n
 \int_{\rm shell}\frac{\dd^3k}{(2\pi)^3}
 \frac12\tr_s\left[
 \Gamma_i^\dagger(\hat{\bm k})
 F(\bm r,\bm k,\ii\omega_n)
 \right],
 \qquad i=S,P.
 \label{eq:gapeq}
\end{equation}
The momentum integration is restricted to the pairing
shell around the Fermi surface.

In the region where both condensates coexist, the anomalous propagator depends
on both $\psi$ and $a$. Consequently, the two projections
of Eq.~\eqref{eq:gapeq} constitute a system of coupled
nonlinear equations for the two order parameters.

We consider a planar interface centerd at $x=0$,
with the singlet and triplet superfluids occupying
the regions $x<0$ and $x>0$, respectively.
We choose two reference points $x_L<0$ and $x_R>0$
sufficiently far from the interface that the
respective condensates have reached their bulk
states. Our aim is to determine the neutron current
across the interface for a prescribed phase difference
\begin{equation}
 \Phi=\theta_P(x_R)-\theta_S(x_L).
\end{equation}
In the presence of a supercurrent, this phase
difference includes the phase variation in the
bulk superfluids as well as that across the
transition region.

Let $\Omega_{\rm eq}(\Phi)$ denote the thermodynamic potential
obtained by minimizing the functional with respect to both complex
order parameters at fixed boundary phases $\theta_S(x_L)$ and
$\theta_P(x_R)$.  Owing to global $U(1)$ gauge invariance, the
resulting thermodynamic potential depends only on their difference
$\Phi$.  Then, the neutron-number current across the interface is
given by
\begin{equation}
 I_n=\frac{2}{\hbar}
 \frac{\partial\Omega_{\rm eq}}{\partial\Phi}
 \label{eq:current}
\end{equation}
and for a planar interface of area $\mathcal A$, the current density
is $j_n=I_n/\mathcal A$.  Each Cooper pair carries two neutrons, so
the Cooper-pair current $I_{\rm pair}=I_n/2$. Since the coupled gap equations are nonlinear,
several stationary solutions may exist for the
same boundary phase difference $\Phi$. These
solutions may differ in the spatial distributions
of the amplitudes and phases of the two condensates.
The equilibrium state corresponds to the solution
with the lowest thermodynamic potential. As $\Phi$
varies, the equilibrium state may change from one
solution to another, resulting in a discontinuous
change of the neutron current.

\section{Quasiparticle spectra and symmetry of the Josephson current}
\label{sec:sym}
The excitation energies are determined by the poles
of the Green function \eqref{eq:ginv} after analytic
continuation $\ii\omega_n\to E+\ii0^+$. We first
consider the excitation spectra of the homogeneous
phases on either side of the interface and then
the case in which the two condensates coexist.

\subsection{Isotropic singlet pairing}
In the low-density phase, $a=0$ and, therefore,
$DD^\dagger=|\psi|^2\one$. Both spin projections
have the same positive excitation energy
\begin{equation}
 E_S(\bm k)=\sqrt{\xi_{\bm k}^2+|\psi|^2}.
\end{equation}
The minimum excitation energy is attained at the
Fermi surface and is equal to $|\psi|$, independent
of the direction of $\bm k$.

\subsection{Anisotropic triplet pairing}
In the high-density phase $\psi=0$, the reality of $Q$ and the Pauli matrix algebra give
$(\bm\sigma\cdot Q\hat{\bm k})^2=q^2\one$, with $
\bm{q}(\hat{\bm{k}})=Q\hat{\bm{k}},$
$
q(\hat{\bm{k}})=|\bm{q}(\hat{\bm{k}})|.$
The two spin states remain degenerate and have energy
\begin{equation}
 E_P(\bm k)=\sqrt{\xi_{\bm k}^2+|a|^2q^2(\hat{\bm k})}.
\end{equation}
Assuming the uniaxial nematic  state, with real unit vector \(\bm
u\) defining the nematic axis, we find
\begin{equation}
 Q_{ij}=\frac{3u_i u_j-\delta_{ij}}{\sqrt{2}},\qquad
 q^2=|Q\hat{\bm k}|^2=\frac{1+3(\hat{\bm k}\cdot\bm u)^2}{2}.
 \label{eq:Q}
\end{equation}
We assume that the nematic axis is fixed in the bulk triplet phase and
that the length scale on which the tensor orientation can relax is
large compared with the pairing overlap region. The tensor $Q$ is
therefore kept fixed throughout the interface, and only the amplitudes
and phases of the two condensates vary.  The triplet gap varies from
$|a|/\sqrt{2}$, which is the value perpendicular to $\bm u$, to
$\sqrt{2}|a|$, the value along it. This state has no nodes for
$a\ne0$.

\subsection{Coexistence of singlet and triplet pairing}
In the quasiclassical approximation, we consider
quasiparticle propagation along a fixed momentum direction
$\hat{\bm{k}}$, neglecting normal-state reflection and
refraction at the interface. Since $Q$ is independent
of $x$, the spin operator $\bm{\sigma}\cdot Q\hat{\bm{k}}$
can be diagonalized by an $x$-independent unitary
transformation \(R(\hat{\bm{k}})\) such that
\[
R^\dagger(\bm{\sigma}\cdot Q\hat{\bm{k}})R
=q\sigma_z.
\]
The normal-state Hamiltonian, being proportional to the unit matrix in
spin space, remains diagonal under this transformation,
$R^\dagger h_0 R=\mathcal H_0=\xi_{\bm{k}}\mathbf{1}$.  The same spin
rotation thus diagonalizes the pairing term throughout the overlap
region without generating derivatives of $R$.  The gap matrix in the
transformed Nambu basis therefore becomes diagonal in spin space:
\[
R^\dagger D(x,\hat{\bm{k}})R
=
\begin{pmatrix}
\psi(x)+a(x)q & 0\\
0 & \psi(x)-a(x)q
\end{pmatrix}.
\]
The original \(4\times4\) BdG space thus separates into two
independent \(2\times2\) Nambu sectors.  The two resulting scalar
pairing blocks can be combined in a single expression
$
 D_{\pm}(x)=\psi(x)\pm q a(x),
$
where \(q\) is even under momentum reversal, while the
direction of \(Q\hat{\bm k}\) is odd. The homogeneous
quasiparticle spectrum in the two sectors is
\begin{equation}
E_\pm^2(\bm k) = \xi_{\bm k}^2+|D_{\pm}(x)|^2=\xi_{\bm k}^2+|\psi\pm qa|^2.
 \label{eq:mixspectrum}
\end{equation}
We next introduce the amplitudes and phases of the condensates $\psi=|\psi|e^{\ii\theta_S}$ and
$a=|a|e^{\ii\theta_P}$ to rewrite Eq.~\eqref{eq:mixspectrum} as
\[
E_\pm^2(\bm k)=
\xi_{\bm k}^2+|\psi|^2+q^2|a|^2
\pm2q|\psi||a|\cos\phi, \qquad \phi=\theta_P-\theta_S.
\]
The splitting of the two branches is then determined by
\begin{equation}
 E_+^2-E_-^2=4q|\psi||a|\cos\phi.
\end{equation}
For nonzero amplitudes the magnitude of the splitting is maximal at
$\phi=0$ and $\pi$, whereas the two branches are degenerate at
$\phi=\pm\pi/2$. A change of the relative phase by $\pi$ interchanges
the two branches. These dispersion relations refer to locally homogeneous
matter. The calculation of the quasiparticle spectrum
of the entire junction requires accounting for the spatial
derivatives in the BdG Hamiltonian.

\subsection{Symmetry of the current--phase relation}
For each direction the two spin sectors have identical normal
operators. Under $a(x)\to-a(x)$ their pairing fields obey
$ D_\pm[\psi,-a]=D_\mp[\psi,a] $ at every $x$.  This interchanges
the two full spatial operators. Their combined trace in
Eq.~\eqref{eq:action} as well as both interaction terms are unchanged. The
transformation maps every admissible configuration at $\Phi$ to one at
$\Phi+\pi$ with the same grand potential. Its inverse is the same
transformation, so the two constrained minima agree.  Under the
assumptions of the present model we therefore have
\begin{equation}
 \Omega_{\rm eq}(\Phi+\pi)=\Omega_{\rm eq}(\Phi).
 \label{eq:pi}
\end{equation}
Time-reversal symmetry, in the absence of other time-odd
fields, implies $\Omega_{\rm eq}(-\Phi)=\Omega_{\rm eq}(\Phi)$.
It follows from Eq.~\eqref{eq:current} that the neutron-number
current has the harmonic expansion
\begin{equation}
 I_n(\Phi)=\sum_{m\geq1}I^{(2m)}\sin(2m\Phi),
 \label{eq:CPR}
\end{equation}
where the superscript labels the harmonic.
Thus, {\it all odd Josephson harmonics vanish within the
present model}. In particular, the conventional first
harmonic proportional to $\sin\Phi$ is absent.
The leading symmetry-allowed contribution is the second
harmonic, proportional to $\sin(2\Phi)$.

% [v3] NEW PARAGRAPH (reflection-symmetry argument) -- please verify.
The interchange of the two spin sectors is the quasiclassical form of
a reflection symmetry, so that the selection rule does not depend on
the assumption of straight trajectories. Let $\bm m$ be a unit vector
perpendicular to both the interface normal and the nematic axis
$\bm u$, and let $\mathsf M$ denote the reflection in the plane normal
to $\bm m$, $\mathsf M\hat{\bm k}=\hat{\bm k}-2\bm m(\bm m\cdot\hat{\bm k})$.
On the spin, which is an axial vector, the reflection acts as a rotation
by $\pi$ about $\bm m$, $U=-\ii\,\bm\sigma\cdot\bm m$, for which
$U\bm\sigma U^\dagger=-\mathsf M\bm\sigma$ and
$U(\ii\sigma_y)U^{T}=\ii\sigma_y$. The gap matrix \eqref{eq:tensorgap}
with $A_{ij}=aQ_{ij}$ therefore transforms as
\begin{equation}
 \hat\Delta(\hat{\bm k},x)\to
 U\hat\Delta(\mathsf M\hat{\bm k},x)U^{T}
 =\left[\psi\one-a\,\bm\sigma\cdot
 (\mathsf M Q\mathsf M)\hat{\bm k}\right]\ii\sigma_y .
 \label{eq:mirror}
\end{equation}
Since $\mathsf M\bm u=\bm u$, the tensor \eqref{eq:Q} satisfies
$\mathsf M Q\mathsf M=Q$, and the reflection is equivalent to
$a\to-a$ at fixed $\psi$. A planar interface between isotropic normal
phases and the pairing interaction \eqref{eq:kernel} are invariant
under $\mathsf M$. Hence $\Omega[\psi,a]=\Omega[\psi,-a]$ for the full
functional \eqref{eq:action}, and Eq.~\eqref{eq:pi} holds also in the
presence of normal reflection and refraction of the quasiparticles by
the spatial variation of $k_F$ and $v_F$. Odd harmonics become
possible only when this reflection symmetry is broken, for example by
a magnetic field which is not directed along $\bm m$, by a texture of
the tensor $Q$, or by scattering from a disordered interface.

\section{Self-consistent theory of the continuous interface}
\label{sec:gl}

Next, we turn to the problem of computing the Josephson current.  To
make the problem tractable and to establish a connection to
Ref.~\cite{Sedrakian2025}, we first derive the GL functional
from the grand potential \eqref{eq:action} following
the standard Gor'kov~\cite{Gorkov1959} expansion in the gaps and their
gradients. This procedure is carried out in the presence of two
condensates represented by two complex fields {\it on the same spatial
  domain}. The coupling between the singlet and triplet condensates
in the overlap region determines their
equilibrium relative phase and governs the conversion
of the neutron supercurrent between the two pairing
channels. We derive the corresponding current--phase
relation and identify the conditions under which it
admits a simple analytical form.

\subsection{Local terms of the Ginzburg--Landau functional}
\label{sec:local}

We assume weak coupling and a common local Fermi surface with density
of states \(N(0)\) per spin. The temperature is taken close enough to
the relevant critical temperatures $T_{c,i}$, $i=S,P$. We can therefore
expand the thermodynamic potential density assuming homogeneous matter
in powers of the two order parameters,
\begin{equation}
 \frac{\Omega}{V}
 =\frac{\Omega_N}{V}
 +\sum_{m=1}^{\infty}f_{2m}
 =\frac{\Omega_N}{V}+f_2+f_4+f_6+\cdots,
 \label{eq:GL_expansion}
\end{equation}
where $f_{2m}$ denotes a homogeneous polynomial of degree
$2m$ in the complex fields $\psi$, $a$ and their
conjugates. The absence of odd powers follows from the
invariance of the thermodynamic potential under the
global $U(1)$ transformation $\psi\to e^{2\ii\chi}\psi$ and
$ a\to e^{2\ii\chi}a$.

We retain terms up to fourth order in the order parameters.
Starting with Eq.~\eqref{eq:uniformlog}, we employ the
expansion
\begin{equation}
 \tr\ln(\one+Y)
 =\sum_{m=1}^{\infty}\frac{(-1)^{m+1}}{m}\tr Y^m,
 \qquad
 Y=\frac{DD^\dagger}{\omega_n^2+\epsilon^2}.
\end{equation}
Since $DD^\dagger$ is quadratic in the order parameters,
the first two terms of this expansion yield the quadratic
and quartic contributions to the thermodynamic potential
density,
\begin{align}
 f_2&=\frac{|\psi|^2}{g_S}+\frac{|a|^2}{g_P}
 -\frac{N(0)T}{2}\sum_n\int\dd\epsilon\,
       \frac{\avg{\tr DD^\dagger}}{\omega_n^2+\epsilon^2},
       \label{eq:log2}\\
 f_4&=\frac{N(0)T}{4}\sum_n\int\dd\epsilon\,
       \frac{\avg{\tr[(DD^\dagger)^2]}}
            {(\omega_n^2+\epsilon^2)^2}.
       \label{eq:log4}
\end{align}
To evaluate the spin traces, we recall the Pauli matrix
identity
$
 (\bm\sigma\cdot\bm a)(\bm\sigma\cdot\bm b)
 =(\bm a\cdot\bm b)\one
 +\ii\bm\sigma\cdot(\bm a\times\bm b).
$ Since the tensor $Q$ is real, we have
$(\bm\sigma\cdot Q\hat{\bm k})^2=q^2\one$,
where $q^2=|Q\hat{\bm k}|^2$. Consequently,
\begin{equation}
 DD^\dagger=(|\psi|^2+q^2|a|^2)\one
 +2\operatorname{Re}(\psi^*a)
 \bm\sigma\cdot Q\hat{\bm k}.
 \label{eq:DDdagger}
\end{equation}
Using $\tr\one=2$ and $\tr\sigma_i=0$, we obtain
\begin{align}
 \frac12\tr(DD^\dagger)
 &=|\psi|^2+q^2|a|^2,
 \label{eq:trace2}\\
 \frac12\tr[(DD^\dagger)^2]
 &=(|\psi|^2+q^2|a|^2)^2
 +4q^2[\operatorname{Re}(\psi^*a)]^2.
 \label{eq:trace4}
\end{align}
The angular averages required below are
$\avg{q^2}=1$ and
$ \avg{q^4}=6/5$.
The first equality follows from the normalization
$\tr Q^2=3$. For the uniaxial nematic state specified
by Eq.~\eqref{eq:Q}, the second equality follows from
\begin{equation*}
 \avg{q^4}
 =\frac12\int_{-1}^{1}\dd z\,
 \left(\frac{1+3z^2}{2}\right)^2
 =\frac65,
 \qquad z=\hat{\bm k}\cdot\bm u.
\end{equation*}

Consider first the quadratic contribution.
Substituting Eq.~\eqref{eq:trace2} into
Eq.~\eqref{eq:log2} and performing the angular
integration, we find
\begin{equation}
 f_2=\alpha_S|\psi|^2+\alpha_P|a|^2,
 \label{eq:f2}
\end{equation}
where
\begin{equation}
 \alpha_i=\frac{1}{g_i}
 -N(0)T\sum_n\int_{-\Lambda}^{\Lambda}
 \frac{\dd\epsilon}{\omega_n^2+\epsilon^2},
 \qquad i=S,P,
 \label{eq:alpha_bare}
\end{equation}
and $\Lambda$ is a common energy cutoff for the two
pairing channels. Performing the Matsubara summation
and using the evenness of the integrand, we obtain
\begin{equation}
 \alpha_i=\frac{1}{g_i}
 -N(0)\int_0^\Lambda\frac{\dd\epsilon}{\epsilon}
 \tanh\frac{\epsilon}{2T}.
 \label{eq:alpha_cutoff}
\end{equation}
The coupling constants can be eliminated in favour of the critical
temperatures using the linearized gap equation at $T=T_{c,i}$
\begin{equation}
 \frac{1}{g_i(x)}
 =N(0)\int_0^\Lambda\frac{\dd\epsilon}{\epsilon}
 \tanh\frac{\epsilon}{2T_{c,i}(x)}.
 \label{eq:tc}
\end{equation}
Substituting Eq.~\eqref{eq:tc} into
Eq.~\eqref{eq:alpha_cutoff} and taking the
weak-coupling limit $\Lambda\gg T,T_{c,i}$, we find
\begin{align}
 \alpha_i(x)=N(0)\int_0^\infty\frac{\dd\epsilon}{\epsilon}
 \left[
 \tanh\frac{\epsilon}{2T_{c,i}(x)}
 -\tanh\frac{\epsilon}{2T}
 \right]=N(0)\ln\frac{T}{T_{c,i}(x)}.
 \label{eq:alpha}
\end{align}
The spatial dependence of the quadratic coefficients thus is
controlled by the local critical temperatures across the interface.

We observe that the quadratic contribution
\eqref{eq:f2} contains no bilinear coupling between
the singlet and triplet order parameters. Such a
coupling vanishes due to the zero spin trace
\begin{equation}
 \tr(\Gamma_S^\dagger\Gamma_P)
 =\tr(\bm\sigma\cdot Q\hat{\bm k})=0.
\end{equation}
We next evaluate the quartic contribution
\eqref{eq:log4}. The energy integral is convergent,
so that the cutoff can be extended to infinity
in the weak-coupling limit.

The quartic contribution to the thermodynamic
potential density can be written as
\begin{equation}
 f_4=\frac{\beta}{2}
 \avg{\frac12\tr_s[(DD^\dagger)^2]},
 \label{eq:loop}
\end{equation}
where the coefficient $\beta$ is given by
\begin{equation}
\begin{aligned}
 \beta
 &=N(0)T\sum_{n\in\mathbb Z}
 \int_{-\infty}^{\infty}
 \frac{\dd\epsilon}{(\omega_n^2+\epsilon^2)^2}
 =\frac{\pi N(0)T}{2}
 \sum_{n\in\mathbb Z}\frac{1}{|\omega_n|^3}
 =\frac{N(0)}{\pi^2T^2}
 \sum_{n=0}^{\infty}\frac{1}{(2n+1)^3}
 =\frac{7\zeta(3)N(0)}{8\pi^2T^2},
\end{aligned}
 \label{eq:beta}
\end{equation}
and $\zeta$ is the Riemann zeta function.
Substituting Eq.~\eqref{eq:trace4} into
Eq.~\eqref{eq:loop} and using the angular averages
quoted after Eq.~\eqref{eq:trace4} we find
\begin{align}
 f_4=\frac{\beta}{2}\biggl\{
 &|\psi|^4+\frac65|a|^4
 +2|\psi|^2|a|^2
 +4[\operatorname{Re}(\psi^*a)]^2
 \biggr\}.
\end{align}
Finally, employing the identity
$
 4[\operatorname{Re}(\psi^*a)]^2
 =\psi^{*2}a^2+\psi^2a^{*2}
 +2|\psi|^2|a|^2,
$
we arrive at the quartic contribution in the form
\begin{equation}
 f_4=\frac{\beta}{2}|\psi|^4
 +\frac{3\beta}{5}|a|^4+ f_{SP},\qquad
f_{SP}  =  2\beta|\psi|^2|a|^2 +\frac{\beta}{2}(\psi^{*2}a^2+\psi^2a^{*2}).
 \label{eq:f4}
\end{equation}
The first two terms in $f_4$ describe the self-interactions
of the singlet and triplet condensates, respectively,
while $f_{SP}$ describes their mutual interaction.
Introducing the relative phase of the two condensates,
$\phi=\arg a-\arg\psi$, we can write
\begin{equation}
 f_{SP}=\beta|\psi|^2|a|^2[2+\cos(2\phi)].
 \label{eq:cross}
\end{equation}
The first term in Eq.~\eqref{eq:cross} describes the phase-independent
coupling between the amplitudes of the two condensates, whereas the
second term depends on their relative phase and gives rise to the
second Josephson harmonic in the GL theory. Equations~\eqref{eq:f2} and \eqref{eq:f4} give the local part
of the functional.

\subsection{Coexistence in homogeneous matter}
\label{sec:localmin}

Before considering spatial variations of the order
parameters, we examine the coexistence of the two
condensates in homogeneous matter in the absence of
superflow. In particular, we determine their equilibrium
relative phase and the conditions under which they
can coexist.

The equilibrium state is obtained by minimizing
the thermodynamic potential density
$f_{\rm loc}=f_2+f_4$ given by
Eqs.~\eqref{eq:f2} and \eqref{eq:f4}.
Writing the complex order parameters in terms of
their amplitudes and phases,
$ \psi=s e^{\ii\theta_S}$ and $ a=p e^{\ii\theta_P}$,
where $s=|\psi|$ and $p=|a|$, we obtain
\begin{equation}
 f_{\rm loc}=\alpha_Ss^2+\alpha_Pp^2
 +\frac{\beta}{2}s^4+\frac{3\beta}{5}p^4
 +\beta s^2p^2[2+\cos(2\phi)],
 \label{eq:localpotential}
\end{equation}
which, owing to global $U(1)$ gauge invariance, depends on the
phases only through $\phi$.

For nonvanishing amplitudes, variation with respect
to the relative phase gives
\begin{align}
 \frac{\partial f_{\rm loc}}{\partial\phi}
 &=-2\beta s^2p^2\sin(2\phi)=0,\\
 \frac{\partial^2 f_{\rm loc}}{\partial\phi^2}
 &=-4\beta s^2p^2\cos(2\phi).
 \label{eq:phasecurvature}
\end{align}
Since $\beta>0$, the thermodynamic potential
has two degenerate minima at $\phi=\pm\pi/2$
modulo $2\pi$, whereas $\phi=0$ and $\pi$
correspond to maxima with respect to the relative
phase. The two minima are related by time reversal.
Consequently, a state in which both condensates
coexist spontaneously breaks time-reversal symmetry,
in agreement with Ref.~\cite{Yasui2020}.

At either of the phase minima, the thermodynamic
potential density reduces to
\begin{equation}
 f_{\rm loc}=\alpha_Ss^2+\alpha_Pp^2
 +\frac{\beta}{2}s^4+\frac{3\beta}{5}p^4
 +\beta s^2p^2.
 \label{eq:lockedpotential}
\end{equation}
Minimization with respect to the amplitudes of
the two condensates yields
\begin{align}
 \frac{\partial f_{\rm loc}}{\partial s}
 &=2s\left[\alpha_S+\beta(s^2+p^2)\right]=0,
 \label{eq:uniformS}\\
 \frac{\partial f_{\rm loc}}{\partial p}
 &=2p\left[\alpha_P+\beta
 \left(s^2+\frac65p^2\right)\right]=0.
 \label{eq:uniformP}
\end{align}
For $s,p\neq0$, the simultaneous solution of these
equations gives
\begin{equation}
 s^2=\frac{5\alpha_P-6\alpha_S}{\beta},
 \qquad
 p^2=\frac{5(\alpha_S-\alpha_P)}{\beta}.
 \label{eq:coexist}
\end{equation}
To establish the stability of this solution, we
evaluate the Hessian of the thermodynamic potential
density with respect to the two amplitudes at the
stationary point. Using Eqs.~\eqref{eq:uniformS}
and \eqref{eq:uniformP}, we obtain
\begin{equation}
 H=
 \begin{pmatrix}
 \partial_s^2 f_{\rm loc} &
 \partial_s\partial_p f_{\rm loc}\\
 \partial_p\partial_s f_{\rm loc} &
 \partial_p^2 f_{\rm loc}
 \end{pmatrix}
 =4\beta
 \begin{pmatrix}
 s^2&sp\\
 sp&\frac65p^2
 \end{pmatrix},
\end{equation}
with
\begin{equation}
 \det H=\frac{16}{5}\beta^2s^2p^2>0.
\end{equation}
Since both diagonal elements and the determinant
of the Hessian are positive, the coexistence
solution corresponds to a minimum whenever both
squared amplitudes in Eq.~\eqref{eq:coexist}
are positive. Thus, for $\alpha_S,\alpha_P<0$,
the two condensates coexist in the interval
\begin{equation}
 |\alpha_S|<|\alpha_P|<\frac65|\alpha_S|.
 \label{eq:coexistence_interval}
\end{equation}

Outside this interval, minimization of
Eq.~\eqref{eq:lockedpotential} yields a pure
singlet state for $|\alpha_P|\leq|\alpha_S|$
and a pure triplet state for
$|\alpha_P|\geq6|\alpha_S|/5$, provided both
quadratic coefficients are negative.
The corresponding equilibrium amplitudes are
\begin{align}
 s^2&=-\frac{\alpha_S}{\beta},\qquad p=0,
 \qquad \text{(singlet phase)},\\
 p^2&=-\frac{5\alpha_P}{6\beta},\qquad s=0,
 \qquad \text{(triplet phase)}.
\end{align}
If both quadratic coefficients are nonnegative,
the equilibrium state is normal.

We conclude that the coexistence of the two
condensates in homogeneous matter is restricted
to a relatively narrow range of the quadratic
coefficients. In particular, attractive pairing
interactions in both channels and temperatures
below both critical temperatures do not necessarily
imply coexistence. At an interface, however, the
proximity effect allows either condensate to
penetrate a region in which it would be absent
in homogeneous equilibrium. To determine the
extent of this overlap, we must account for the
energy cost of spatial variations of the order
parameters.

\subsection{Pair susceptibility and gradient terms}
\label{sec:pairgrad}

To derive the gradient terms of the GL functional,
we return to the thermodynamic potential
\eqref{eq:action} and retain its quadratic contribution
for spatially varying pairing fields. Expanding the
logarithm to second order in the pairing self-energy,
we obtain
\begin{equation}
 \Omega^{(2)}
 =\int\dd^3r\,\sum_{i=S,P}
 \frac{|\Delta_i(\bm r)|^2}{g_i}
 +\frac{T}{4}\sum_n
 \Tr(\mathcal G_0\Sigma\mathcal G_0\Sigma).
 \label{eq:unexpandedbubble}
\end{equation}
The term linear in $\Sigma$ vanishes upon taking
the trace over the Nambu indices.

Using the diagonal form of the normal-state propagator
$\mathcal G_0=\operatorname{diag}(G_0,\bar G_0)$,
we find
\begin{equation}
 (\mathcal G_0\Sigma)^2=
 \begin{pmatrix}
 G_0D\bar G_0D^\dagger&0\\
 0&\bar G_0D^\dagger G_0D
 \end{pmatrix}.
\end{equation}
The two diagonal blocks give identical contributions
by virtue of the cyclic property of the trace.
Consequently, Eq.~\eqref{eq:unexpandedbubble} reduces to
\begin{equation}
 \Omega^{(2)}
 =\int\dd^3r\,\sum_{i=S,P}
 \frac{|\Delta_i(\bm r)|^2}{g_i}
 +\frac{T}{2}\sum_n
 \Tr_{\bm r,s}\left(G_0D\bar G_0D^\dagger\right),
 \label{eq:quadratic_coordinate}
\end{equation}
where $\Tr_{\bm r,s}$ denotes the trace over the
spatial and spin degrees of freedom.

To evaluate the remaining trace, we first consider
a homogeneous normal state, for which the normal
propagators are diagonal in momentum space.
Introducing the Fourier representation of the
pairing fields,
\begin{equation}
 \Delta_i(\bm r)=\int_{\bm K}
 e^{\ii\bm K\cdot\bm r}\Delta_i(\bm K),
 \qquad
 \int_{\bm K}\equiv\int\frac{\dd^3K}{(2\pi)^3},
\end{equation}
we write the corresponding Fourier components of
the pairing matrix as
\begin{equation}
 D_{\bm K}(\hat{\bm k})
 =\sum_{i=S,P}\Delta_i(\bm K)
 \Gamma_i(\hat{\bm k}).
\end{equation}
The translational invariance of the normal state
implies that different Fourier components of the
pairing fields decouple at quadratic order.
Equation~\eqref{eq:quadratic_coordinate} then becomes
\begin{align}
 \Omega^{(2)}
 &=\int_{\bm K}\sum_{i=S,P}
 \frac{|\Delta_i(\bm K)|^2}{g_i}
 +\frac{T}{2}\sum_n
 \int_{\bm K}\int_{\rm shell}
 \frac{\dd^3k}{(2\pi)^3}\,
 \tr_s\left[D_{\bm K}(\hat{\bm k})
 D_{\bm K}^\dagger(\hat{\bm k})\right]\nonumber\\
 &\qquad{}\times G_0(\bm k+\bm K/2,\ii\omega_n)
 \bar G_0(\bm k-\bm K/2,\ii\omega_n),
 \label{eq:quadratic_momentum}
\end{align}
where $\hbar(\bm K/2\pm\bm k)$ are the momenta
of the two neutrons forming a Cooper pair, with
$\bm K$ and $\bm k$ denoting their center-of-mass
and relative wave vectors, respectively.

Substituting the explicit form of the pairing
matrix into Eq.~\eqref{eq:quadratic_momentum} and
collecting the terms bilinear in the pairing
fields, we obtain
\begin{equation}
 \Omega^{(2)}
 =\int_{\bm K}\sum_{ij}
 \Delta_i^*(\bm K)
 \left(\frac{\delta_{ij}}{g_i}-\Pi_{ij}(\bm K)\right)
 \Delta_j(\bm K),
 \label{eq:quadratic_kernel}
\end{equation}
where we have introduced the static particle--particle
polarization tensor
\begin{align}
 \Pi_{ij}(\bm K)
 &=T\sum_n\int_{\rm shell}
 \frac{\dd^3k}{(2\pi)^3}\,
 W_{ij}(\hat{\bm k})
 G_0(\bm k+\bm K/2,\ii\omega_n)
 G_0(-\bm k+\bm K/2,-\ii\omega_n),
 \label{eq:pairpolar}
\end{align}
with the spin-angular factors
\begin{equation}
 W_{ij}(\hat{\bm k})
 =\frac12\tr_s
 [\Gamma_i^\dagger(\hat{\bm k})
 \Gamma_j(\hat{\bm k})],
 \qquad
 (W_{ij})=
 \begin{pmatrix}
 1&0\\
 0&q^2
 \end{pmatrix}.
 \label{eq:vertexweights}
\end{equation}
To evaluate the polarization tensor
\eqref{eq:pairpolar}, we employ the same weak-coupling
approximation as in the calculation of the local
contributions to the GL functional. Linearizing the
quasiparticle dispersion in the vicinity of the Fermi
surface, we obtain
$\xi_{\bm k+\bm K/2}\simeq\xi_{\bm k}+\varpi,$
$ \xi_{-\bm k+\bm K/2}\simeq\xi_{\bm k}-\varpi,$ where
$ \varpi=(\hbar/2)\bm v_F\cdot\bm K$. The opposite signs of the
energy shifts follow from inversion symmetry.
We neglect the curvature of the quasiparticle
dispersion and the energy dependence of the density
of states within the pairing shell. In this
approximation, a common quadratic shift of the two
quasiparticle energies can be absorbed into the
integration variable $\xi_{\bm k}$, up to corrections
associated with the finite energy cutoff.

Substituting the normal state propagators,  the polarization tensor takes the form
\begin{equation}
 \Pi_{ij}(\bm K)
 =N(0)T\sum_n\int_{-\Lambda}^{\Lambda}
 \dd\xi_{\bm k}\,
 \avg{\frac{W_{ij}(\hat{\bm k})}
 {\xi_{\bm k}^2+(\omega_n+\ii \varpi)^2}}.
 \label{eq:polar_energy}
\end{equation}
In the limit $\bm K=0$, we recover the quadratic
contribution to the thermodynamic potential density
derived in Sec.~\ref{sec:local}. Indeed, using
$\avg{W_{ij}}=\delta_{ij}$, we obtain
\begin{equation}
 \delta_{ij}g_i^{-1}-\Pi_{ij}(\bm 0)
 =\alpha_i\delta_{ij}.
\end{equation}
The momentum-dependent part of the polarization
tensor is ultraviolet convergent. We may therefore
extend the limits of the energy integration to
infinity after subtracting the zero-momentum
contribution. Combining the contributions from
positive and negative Matsubara frequencies,
which are complex conjugates of each other,
we find
\begin{align}
 \frac{\Pi_{ij}(\bm K)-\Pi_{ij}(\bm 0)}{2N(0)T}
 &=\sum_{\omega_n>0}
 \avg{W_{ij}\operatorname{Re}
 \int_{-\infty}^{\infty}\dd\xi_{\bm k}
 \left[
 \frac{1}{\xi_{\bm k}^2+(\omega_n+\ii \varpi)^2}
 -\frac{1}{\xi_{\bm k}^2+\omega_n^2}
 \right]}
 \nonumber\\
 &=\pi \sum_{\omega_n>0}
 \avg{W_{ij}
 \left[
 \operatorname{Re}\frac{1}{\omega_n+\ii \varpi }
 -\frac{1}{\omega_n}
 \right]}
    =-\pi \sum_{\omega_n>0}
 \avg{\frac{W_{ij}\varpi ^2}
 {\omega_n(\omega_n^2+\varpi ^2)}}.
 \label{eq:pairbubble}
\end{align}

For slowly varying order parameters,
$\hbar v_F|\bm K|\ll 2\pi T$, we expand
Eq.~\eqref{eq:pairbubble} to second order in
$\bm K$. Substituting the explicit expression for
$\varpi$, we obtain
\begin{equation}
 \Pi_{ij}(\bm K)-\Pi_{ij}(\bm 0)
 =-\frac{\pi N(0)T\hbar^2}{2}
 \sum_{\omega_n>0}
 \frac{\avg{W_{ij}v_{F,m}v_{F,l}}}{\omega_n^3}
 K_mK_l+O(|\bm K|^4),
 \label{eq:polar_expansion}
\end{equation}
where summation over repeated Cartesian indices
$m,l$ is implied. The kernel of Eq.~\eqref{eq:quadratic_kernel}
 can therefore be written as
\begin{equation}
\left(\frac{\delta_{ij}}{g_i}-\Pi_{ij}(\bm K)\right)
 =\alpha_i\delta_{ij}
 +K_{ij}^{ml}K_mK_l+O(|\bm K|^4),
 \label{eq:kernel_expansion}
\end{equation}
where
\begin{align}
 K_{ij}^{ml}
=-\frac12
 \left.\frac{\partial^2\Pi_{ij}}
 {\partial K_m\partial K_l}\right|_{\bm K=0}
=\frac{\pi N(0)T\hbar^2}{2}
 \sum_{\omega_n>0}
 \frac{\avg{W_{ij}v_{F,m}v_{F,l}}}{\omega_n^3}
 =\frac{\beta\hbar^2}{2}
 \avg{W_{ij}v_{F,m}v_{F,l}}.
 \label{eq:Ktensor}
\end{align}
and we have used the result of the Matsubara
summation in Eq.~\eqref{eq:beta}.
Transforming back to coordinate space and using
the identity
\begin{equation}
 \int_{\bm K}\Delta_i^*(\bm K)
 K_mK_l\Delta_j(\bm K)
 =\int\dd^3r\,
 (\partial_m\Delta_i)^*(\partial_l\Delta_j),
\end{equation}
we obtain the gradient contribution to the
thermodynamic potential density
\begin{equation}
 f_{\rm grad}
 =\sum_{ij}K_{ij}^{ml}
 (\partial_m\Delta_i)^*(\partial_l\Delta_j).
 \label{eq:gradient_density}
\end{equation}
In the GL expansion near the critical temperature,
the order parameters and spatial derivatives are
of the same order in the expansion parameter when
expressed in microscopic units. Consequently,
$f_{\rm grad}$ and $f_4$ contribute at the same
order. Terms containing gradients of the order
parameters at quartic order and terms containing
fourth-order spatial derivatives at quadratic
order can be neglected at the present level of
approximation.

It remains to evaluate the angular averages in
Eq.~\eqref{eq:Ktensor}. For a spherical Fermi
surface, we have
\begin{align}
 \avg{\hat k_m\hat k_l}
 =\frac{\delta_{ml}}{3},\quad
 \avg{\hat k_m\hat k_l\hat k_r\hat k_t}
=\frac{1}{15}
 \left(\delta_{ml}\delta_{rt}
 +\delta_{mr}\delta_{lt}
 +\delta_{mt}\delta_{lr}\right).
\end{align}
Recalling that for the uniaxial nematic phase
$q^2=[1+3(\hat{\bm k}\cdot\bm u)^2]/2$,
we obtain
\begin{align}
 \avg{\hat k_m\hat k_l q^2}
 =\frac12\avg{\hat k_m\hat k_l}
 +\frac32 u_r u_t
 \avg{\hat k_m\hat k_l\hat k_r\hat k_t}
  =\frac{4\delta_{ml}+3u_m u_l}{15}.
\end{align}
Substituting these results into
Eq.~\eqref{eq:Ktensor}, we find
\begin{align}
 K_{SS}^{ml}
 =\frac{\beta\hbar^2v_F^2}{6}\delta_{ml},\quad
 K_{PP}^{ml}
=\frac{\beta\hbar^2v_F^2}{30}
 (4\delta_{ml}+3u_m u_l),\quad
 K_{SP}^{ml}=K_{PS}^{ml}=0.
\end{align}
Thus, the singlet and triplet order parameters
remain decoupled at quadratic order even in the
presence of spatial gradients.

For the planar geometry considered in this work,
the order parameters depend only on the coordinate
$x$ normal to the interface. The gradient
contribution \eqref{eq:gradient_density} then
reduces to
\begin{equation}
 f_{\rm grad}
 =K_S|\partial_x\psi|^2
 +K_P|\partial_x a|^2,
 \label{eq:gradplanar}
\end{equation}
where
\begin{align}
 K_S=K_{SS}^{xx}
 =\frac{\beta\hbar^2v_F^2}{6},\qquad
 K_P=K_{PP}^{xx}=\left(\frac{4+3 \cos ^2 \vartheta}{5}\right) K_S.
 \label{eq:grad}
\end{align}
Here $\vartheta$ is the angle between the nematic
axis $\bm u$ and the interface normal. The gradient
coefficients $K_S$ and $K_P$ characterize the energy
cost of spatial variations of the singlet and
triplet order parameters, respectively. While the
singlet coefficient is isotropic, the triplet
coefficient depends on the orientation of the
nematic axis. In particular, $K_P=7K_S/5$ for an
axis along the interface normal and $K_P=4K_S/5$
for an axis in the interface plane. We adopt the
former orientation in the numerical calculations.

\subsection{Variation of the functional and coupled Ginzburg--Landau equations}
\label{sec:variationGL}

We now restore the spatial dependence of the pairing
strengths through $\alpha_i(x)$ in Eq.~\eqref{eq:alpha}.
For a planar interface of area $\mathcal A$, the GL
functional per unit area is given by
\begin{equation}
 \F\equiv\frac{\Omega_{\rm GL}-\Omega_N}{\mathcal A}
 =\int_{x_L}^{x_R}\dd x\,f,
 \label{eq:GL}
\end{equation}
where the thermodynamic potential density relative
to the normal state is
\begin{equation}
 f=f_{\rm grad}+f_{\rm loc}
 =K_S|\psi'|^2+K_P|a'|^2+f_{\rm loc}(\psi,a;x).
 \label{eq:GLdensity}
\end{equation}
Here primes denote derivatives with respect to $x$ and $f_{\rm loc}$
is given by Eq.~\eqref{eq:localpotential}.  The boundaries $x_L$ and
$x_R$ lie in the singlet and triplet bulk regions, respectively. In
general, the gradient coefficients $K_S$ and $K_P$ may depend on
position through the local Fermi velocity and density of states. We
assume them to be constant in the numerical calculations.

We again vary $\Delta_i^*$ at fixed $\Delta_i$. The new feature
relative to Sec.~\ref{sec:localmin} is the dependence on
$(\Delta_i^*)'$. The variation of the corresponding gradient term
is
\begin{align}
 \int_{x_L}^{x_R}\dd x\,K_i\Delta_i'(\delta\Delta_i^*)'
 &=\left[K_i\Delta_i'\delta\Delta_i^*\right]_{x_L}^{x_R}
 -\int_{x_L}^{x_R}\dd x\,(K_i\Delta_i')'\delta\Delta_i^* .
 \label{eq:byPartsGL}
\end{align}
For variations that vanish at the endpoints, stationarity in the
interior thus requires
\begin{equation}
 \frac{\delta {\cal F}}{\delta\Delta_i^*(x)}
 =\frac{\partial f_{\rm loc}}{\partial\Delta_i^*}
 -\frac{\dd}{\dd x}\left(K_i\frac{\dd\Delta_i}{\dd x}\right)=0,
 \qquad i=S,P.
 \label{eq:GLELgeneral}
\end{equation}
Evaluating the derivatives of the local thermodynamic potential
density with respect to the complex conjugates of the order parameters
in Eq.~\eqref{eq:localpotential}, we obtain
the coupled GL equations
\begin{align}
 -(K_S\psi')'+\alpha_S\psi+\beta|\psi|^2\psi
       +2\beta|a|^2\psi+\beta a^2\psi^* &=0,
 \label{eq:ELS}\\
 -(K_Pa')'+\alpha_Pa+\tfrac65\beta|a|^2a
       +2\beta|\psi|^2a+\beta\psi^2a^* &=0.
 \label{eq:ELP}
\end{align}
These two complex differential equations determine the spatial
dependence of the amplitudes and phases of the two condensates
throughout the interface.  The gradient terms account for the
proximity effect, allowing each condensate to penetrate into regions
where it would be absent in homogeneous equilibrium.  The next two
terms in each equation are those of the conventional GL theory for the
respective uncoupled condensates.  The last two terms in each equation
arise from the mixed contribution $f_{SP}$ to the thermodynamic
potential density. The terms proportional to $|a|^2\psi$ and
$|\psi|^2a$ describe the mutual suppression of the condensate
amplitudes, whereas the terms proportional to $a^2\psi^*$ and
$\psi^2a^*$ couple their phases. The latter
terms are responsible for the conversion of the supercurrent between
the singlet and triplet pairing channels.

To separate the equations governing the amplitudes
and phases of the condensates, we return to the
amplitude--phase representation of the order
parameters introduced in Sec.~\ref{sec:localmin}.
Using
\begin{equation}
 \psi'=e^{\ii\theta_S}(s'+\ii s\theta_S'),
 \qquad
 a'=e^{\ii\theta_P}(p'+\ii p\theta_P'),
\end{equation}
we obtain for the gradient contribution to the
thermodynamic potential density
\begin{equation}
 f_{\rm grad}=K_S[(s')^2+s^2(\theta_S')^2]
              +K_P[(p')^2+p^2(\theta_P')^2].
 \label{eq:polargrad}
\end{equation}
Variation of the GL functional \eqref{eq:GL}
with respect to $s$ and $p$ at fixed phases yields
\begin{align}
 -(K_Ss')'+K_Ss(\theta_S')^2+\alpha_Ss
        +\beta s^3+\beta sp^2[2+\cos(2\phi)] &= 0
 \label{eq:ampS}\\
 -(K_Pp')'+K_Pp(\theta_P')^2+\alpha_Pp
        +\tfrac65\beta p^3+\beta ps^2[2+\cos(2\phi)] &=0.
 \label{eq:ampEL}
\end{align}
The same equations can be obtained by multiplying
Eqs.~\eqref{eq:ELS} and \eqref{eq:ELP} by
$e^{-\ii\theta_S}$ and $e^{-\ii\theta_P}$,
respectively, and taking their real parts.
The terms proportional to the squares of the
phase gradients describe the suppression of the
condensate amplitudes by superflow. In addition,
the amplitudes depend on the relative phase
through the mixed quartic interaction. The equations
governing the phases follow from the imaginary
parts of the same equations and will be discussed
in the following subsection.

We now consider the boundary conditions associated
with the variational problem. Combining the surface
term in Eq.~\eqref{eq:byPartsGL} with its complex
conjugate and expressing the variations in terms
of the amplitudes and phases, we obtain
\begin{align}
 \left.\delta\F\right|_{\rm ends}
 =\big[2K_Ss'\delta s+2K_Pp'\delta p
 +2K_Ss^2\theta_S'\delta\theta_S
  +2K_Pp^2\theta_P'\delta\theta_P
 \big]_{x_L}^{x_R}.
 \label{eq:GLsurface}
\end{align}
Since the boundaries $x_L$ and $x_R$ lie in the
bulk singlet and triplet superfluids, respectively,
we impose
\begin{equation}
 a(x_L)=0,\qquad \psi(x_R)=0.
\end{equation}
The corresponding variations $\delta a(x_L)$
and $\delta\psi(x_R)$ therefore vanish.

For prescribed boundary phases, the amplitudes
of the bulk condensates may either be fixed at
their bulk values or allowed to adjust to the
imposed superflow. In the former case,
$\delta s(x_L)=\delta p(x_R)=0$. In the latter
case, the stationarity of the GL functional with
respect to arbitrary variations of the boundary
amplitudes requires
\begin{equation}
 s'(x_L)=0,\qquad p'(x_R)=0.
 \label{eq:naturalBC}
\end{equation}
Note that spatially uniform amplitudes are compatible
with finite phase gradients and hence with a nonzero
supercurrent in the bulk.
These conditions express the spatial uniformity
of the condensate amplitudes sufficiently far
from the interface. The remaining terms in
Eq.~\eqref{eq:GLsurface}, which involve variations
of the boundary phases, establish the connection
between the thermodynamic potential and the
Josephson current.

\subsection{Neutron current and its transfer between the pairing channels}
\label{sec:currents}

Varying the local relative phase $\phi(x)$
at fixed boundary phases determines how the current is transferred
between the channels. Varying the imposed phase difference
$\Phi$ determines the total neutron
flux through the interface. For any point $x$ in the overlap region,
continuous choices of the two phases give
\begin{equation}
 \Phi=\int_{x_L}^{x}\dd z\,\theta_S'(z)
       +\phi(x)+\int_x^{x_R}\dd z\,\theta_P'(z).
 \label{eq:splitPhase}
\end{equation}
The two integrals account for the spatial variation
of the phases of the singlet and triplet condensates
between the point $x$ and their respective boundaries.
Thus, the imposed phase difference $\Phi$ includes
the phase changes associated with superflow in the
bulk regions. For a given $\Phi$, the spatial
dependence of the relative phase $\phi(x)$ is
determined by solving the coupled GL equations.

Under a global neutron phase rotation by $\chi$, both pair phases
change by $2\chi$. To extract the Noether current we allow the
infinitesimal parameter to depend on $x$. The relative phase is
unchanged, and the first variation comes entirely from
Eq.~\eqref{eq:polargrad},
\begin{equation}
 \delta_\chi\F=4\int_{x_L}^{x_R}\dd x\,
 (K_Ss^2\theta_S'+K_Pp^2\theta_P')\chi'
 \equiv\hbar\int_{x_L}^{x_R}\dd x\,j_n\chi'.
 \label{eq:commonphase}
\end{equation}
Thus the neutron-number current density and its two contributions
are
\begin{equation}
 j_n=j_S+j_P,\qquad
 j_S=\frac{2}{\hbar}\frac{\partial f}{\partial\theta_S'}
     =\frac{4K_S}{\hbar}s^2\theta_S',\qquad
 j_P=\frac{2}{\hbar}\frac{\partial f}{\partial\theta_P'}
     =\frac{4K_P}{\hbar}p^2\theta_P'.
 \label{eq:curr}
\end{equation}
The two factors of two arise from the neutron number of a pair and
the differentiation of the squared phase gradient, respectively.
Integration by parts in Eq.~\eqref{eq:commonphase} for arbitrary
$\chi$ of compact support gives $\partial_x j_n=0$. The expressions
$j_S=(4K_S/\hbar)\operatorname{Im}(\psi^*\psi')$ and
$j_P=(4K_P/\hbar)\operatorname{Im}(a^*a')$ remain well defined
even at zeros of the fields.

To vary the relative phase directly, take $\theta=\theta_S$ and
$\phi=\theta_P-\theta_S$ as independent variables in the overlap.
Then $\theta_P'=\theta'+\phi'$, and the terms depending on the
phases are
\begin{equation}
 f_{\rm phase}=K_Ss^2(\theta')^2
 +K_Pp^2(\theta'+\phi')^2+\beta s^2p^2\cos(2\phi).
 \label{eq:phasefunctional}
\end{equation}
The variable $\theta$ is cyclic and
$\partial f_{\rm phase}/\partial\theta'=\hbar j_n/2$.
At fixed $\theta,s,p$ the first variation in $\phi$ gives
\begin{align}
 \delta_\phi\F
 &=\int\dd x\,\left[
 2K_Pp^2(\theta'+\phi')(\delta\phi)'
 +\frac{\partial f_{SP}}{\partial\phi}\delta\phi\right]
 =\left[\frac{\hbar}{2}j_P\delta\phi\right]_{\rm ends}
 +\int\dd x\,\left[
 \frac{\partial f_{SP}}{\partial\phi}
 -\frac{\hbar}{2}\partial_x j_P\right]\delta\phi .
 \label{eq:relvariation}
\end{align}
Here the variation can be confined to any interval inside the
overlap. For variations vanishing at its ends, the Euler--Lagrange
equation is
\begin{equation}
 \frac{\delta\F}{\delta\phi(x)} = 0
 =-2\beta s^2p^2\sin(2\phi)-\frac{\hbar}{2}\partial_x j_P .
 \label{eq:relativeEL}
\end{equation}
This equation explains why minimizing $f_{SP}$ separately at
each $x$ would give an incorrect description of transport.
In homogeneous matter the gradient contribution vanishes and one
recovers the phase-locking condition of Sec.~\ref{sec:localmin}.
In a flowing state the derivative of the local coupling energy
can be balanced by the spatial change of the triplet current.

Define the local rate of transfer of neutron number into the
triplet channel per unit volume by
\begin{equation}
 {\cal S}_{P}(x)\equiv\frac{2}{\hbar}
 \frac{\partial f_{SP}}{\partial\phi}
 =-\frac{4\beta}{\hbar}s^2p^2\sin(2\phi).
 \label{eq:localtransfer}
\end{equation}
Because $\partial_{\theta_S}f_{SP}=-\partial_\phi f_{SP}$,
the singlet channel has the opposite source. The two phase
equations are therefore
\begin{equation}
 \partial_x j_S=-{\cal S}_{P},\qquad
 \partial_x j_P={\cal S}_{P},\qquad
 \partial_x(j_S+j_P)=0 .
 \label{eq:conserve}
\end{equation}
These equations describe the transfer of neutron current between the
singlet and triplet condensates in the region where they
coexist. Since both condensates are formed by the same neutrons, their
individual currents are not conserved, and only their sum is. The same balance equations can be obtained directly by
multiplying Eqs.~\eqref{eq:ELS} and \eqref{eq:ELP} by $\psi^*$ and
$a^*$, respectively, and taking their imaginary parts.

\subsection{Josephson relation for the continuous interface}
\label{sec:JosephsonGL}

We now show that the conserved current of the previous subsection is
proportional to the derivative of the stationary grand potential per unit area with respect to the
boundary phase difference.  Consider a (differentiable) family of
stationary solutions at fixed $T$ and chemical potential, and denote
the value of the functional on that family by $\F_{\rm
  st}(\Phi)$. Changing $\Phi$ generally changes both amplitudes and
both phases throughout the junction.  All interior terms in the first
variation vanish by the GL equations. The amplitude terms in
Eq.~\eqref{eq:GLsurface} vanish for either of the boundary conditions
discussed above, provided any prescribed amplitudes are independent of
$\Phi$. Therefore,
\begin{align}
 \delta\F_{\rm st}
 &=\frac{\hbar}{2}\left[
 j_P(x_R)\delta\theta_P(x_R)-j_S(x_L)\delta\theta_S(x_L)\right]
=\frac{\hbar}{2}j_n\,\delta\Phi .
 \label{eq:boundaryJosephson}
\end{align}
In the last equality we used $j_P(x_L)=j_S(x_R)=0$ and conservation
of the total current. The Josephson current density $j_J$ through
the junction is thus the conserved neutron-number current density.
On a smooth equilibrium branch Eq.~\eqref{eq:boundaryJosephson}
reproduces Eq.~\eqref{eq:current},
\begin{equation}
 j_J(\Phi)=j_n(\Phi)=\frac{I_n(\Phi)}{\mathcal A}
 =\frac{2}{\hbar\mathcal A}
 \frac{\partial\Omega_{\rm eq}}{\partial\Phi}.
 \label{eq:JosephsonGL}
\end{equation}
On an individual metastable branch the corresponding derivative
is $(2/\hbar)\dd\F_{\rm st}/\dd\Phi$.

We can compute the same flux without differentiating a family of
solutions. Integrating the triplet balance equation across the
junction gives $j_P(x_R)-j_P(x_L)=j_n$. Thus, for each stationary
solution with pure singlet and triplet bulk regions at the two ends,
\begin{equation}
 j_n=\int_{x_L}^{x_R}\dd x\,{\cal S}_{P}(x)
 =-\frac{4\beta}{\hbar}\int_{x_L}^{x_R}\dd x\,
 s^2(x)p^2(x)\sin[2\phi(x)] .
 \label{eq:conversion}
\end{equation}
Stationarity with respect to the local phase in
Eq.~\eqref{eq:relativeEL} is compatible with a finite derivative
with respect to the imposed boundary phase difference.

\subsection{Relative-phase equation and Josephson current}
\label{sec:CPRanalytic}

Equations~\eqref{eq:JosephsonGL} and \eqref{eq:conversion}
determine the Josephson current once the spatial profiles
of the amplitudes and phases of both condensates are known.
Our aim is now to derive an explicit relation between the
current $j_n$ and the imposed phase difference $\Phi$.
To this end, we separate the contributions of the two phase
gradients to the total neutron current and express them
in terms of the conserved current $j_n$ and the gradient
of the relative phase $\phi'=\theta_P'-\theta_S'$.
In the region where both condensates coexist ($s,p>0$),
we introduce the phase stiffnesses
\begin{equation}
 \varrho_S=K_Ss^2,\qquad \varrho_P=K_Pp^2,
 \label{eq:stiffdef}
\end{equation}
which determine the energy cost of spatial variations
of their respective phases. The total phase stiffness
is $\varrho=\varrho_S+\varrho_P$. We further define the relative
phase stiffness and the fractional contribution of the
triplet condensate to the total phase stiffness by
\begin{equation}
 \varrho_{\rm rel}=\frac{\varrho_S\varrho_P}{\varrho},
 \qquad r=\frac{\varrho_P}{\varrho},
\end{equation}
respectively.
We next write the conserved current of Eq.~\eqref{eq:curr} as
$J\equiv\hbar j_n/4=\varrho_S\theta_S'+\varrho_P\theta_P'$. Together with
the definition of $\phi'$ this gives
\begin{equation}
 \theta_S'=\frac{J}{\varrho}-r\phi',\qquad
 \theta_P'=\frac{J}{\varrho}+(1-r)\phi'.
 \label{eq:thetasplit}
\end{equation}
Substitution into the phase part of Eq.~\eqref{eq:polargrad} gives
the exact decomposition
\begin{equation}
 \varrho_S(\theta_S')^2+\varrho_P(\theta_P')^2
 =\frac{J^2}{\varrho}+\varrho_{\rm rel}(\phi')^2 ,
 \label{eq:stiffsplit}
\end{equation}
since the terms linear in $\phi'$ cancel. The first term is the
kinetic energy of the common flow which carries the current. The
second is the energy of the counterflow of the two condensates. The
fraction $r$ of the total stiffness carried by the triplet condensate
rises from zero in the singlet bulk to unity in the triplet bulk.
The triplet part of the current is
\begin{equation}
 \frac{\hbar}{4}j_P=\varrho_P\theta_P'=rJ+\varrho_{\rm rel}\phi'.
 \label{eq:jPsplit}
\end{equation}
Where $\phi'=0$ each channel carries the share of the current given
by its share of the stiffness.

Substituting Eq.~\eqref{eq:jPsplit} into the triplet balance law in
Eq.~\eqref{eq:conserve}, with the source \eqref{eq:localtransfer},
we obtain
\begin{equation}
 (\varrho_{\rm rel}\phi')'+\beta s^2p^2\sin(2\phi)=-Jr' .
 \label{eq:phiSG}
\end{equation}
We measure the relative phase from its locked value,
$\phi=\pi/2+\eta$, so that $\sin(2\phi)=-\sin(2\eta)$ and
\begin{equation}
 (\varrho_{\rm rel}\eta')'-\beta s^2p^2\sin(2\eta)=-Jr' .
 \label{eq:etaSG}
\end{equation}
For given amplitude profiles this is a closed equation for $\eta(x)$.
The first term is the stiffness
against a spatial variation of the relative phase. The second is the
restoring force of the mixed quartic energy, which locks $\eta$ at
zero. The right-hand side is a source proportional to the current. It
acts where the triplet share $r$ of the stiffness changes, because
there the current has to change its carrier. A current therefore
necessarily distorts the relative phase in the overlap.
Equation~\eqref{eq:etaSG} is of the sine-Gordon type,
with $2\eta$ playing the role of the phase difference.

Integrating Eq.~\eqref{eq:etaSG} over the junction, and using that
$\varrho_{\rm rel}$ vanishes at both ends while $r$ changes from zero to
unity, we recover Eq.~\eqref{eq:conversion} in the form
\begin{equation}
 J=\beta\int_{x_L}^{x_R}\dd x\,s^2p^2\sin(2\eta).
 \label{eq:Jeta}
\end{equation}
Linearizing Eq.~\eqref{eq:etaSG} in a region of uniform amplitudes
gives $\eta''=\eta/\ell_{\rm conv}^2$, with
\begin{equation}
 \ell_{\rm conv}^2=\frac{\varrho_{\rm rel}}{2\beta s^2p^2}
 =\frac{K_SK_P}{2\beta(K_Ss^2+K_Pp^2)} .
 \label{eq:ellJ}
\end{equation}
This is the length over which a deviation of the relative phase from its equilibrium value
relaxes.

Let $d$ be the width of the region that dominates
the integral in Eq.~\eqref{eq:Jeta}. If
$d\ll\ell_{\rm conv}$, the relative phase varies
only weakly across this region, so that
$\eta(x)\simeq\eta_J$. The entire overlap region
can then be characterized by a single relative
phase $\phi_J=\pi/2+\eta_J$. We refer to this
approximation as the localized-junction approximation.
We further assume that the condensate amplitudes
retain their zero-current profiles. Under these
two assumptions, Eq.~\eqref{eq:Jeta} gives
\begin{equation}
 j_n\simeq j_2\sin(2\eta_J)=-j_2\sin(2\phi_J),\qquad
 j_2=\frac{4\beta}{\hbar}\int_{x_L}^{x_R}\dd x\,s_0^2(x)p_0^2(x),
 \qquad \phi_J=\frac{\pi}{2}+\eta_J ,
 \label{eq:localizedJ}
\end{equation}
where $s_0,p_0$ are the amplitudes at zero current. The replacement of
$s,p$ by $s_0,p_0$ is justified to leading order because the amplitude
equations \eqref{eq:ampS} and \eqref{eq:ampEL} contain the phases only
through $(\theta_i')^2$ and $\cos(2\phi)=-1+2\eta^2+O(\eta^4)$. The
corrections to the amplitudes are thus of second order in the current
near equilibrium. This argument justifies the use of the zero-current
amplitudes in linear response. At finite phase bias, however,
neglecting the changes in the condensate amplitudes induced by the
current constitutes an additional approximation. Within this
approximation, the maximum current occurs at $\eta_J=\pi/4$ and equals
$j_2$. More generally, $j_2$ defines a characteristic current scale
determined by the equilibrium overlap of the two condensates. We
compare it with the maximum stationary current obtained from the
self-consistent numerical solutions in Sec.~\ref{sec:num}.

The same result follows from the energy at fixed amplitudes. For a uniform relative phase
in the overlap the mixed term \eqref{eq:cross} contributes the
phase-dependent energy per unit area
\begin{equation}
 E_J(\phi_J)=\beta\cos(2\phi_J)\int_{x_L}^{x_R}\dd x\,s_0^2p_0^2
 =\frac{\hbar j_2}{4}\cos(2\phi_J),\qquad
 j_n=\frac{2}{\hbar}\frac{\dd E_J}{\dd\phi_J}.
 \label{eq:EJ}
\end{equation}
This should be compared with the energy $-(\hbar j_c/2)\cos\phi_J$ of
a conventional junction, for which the same derivative gives
$j_c\sin\phi_J$. Here the period is halved and the minima lie at
$\phi_J=\pm\pi/2$.

Outside the overlap only one condensate is present and its
phase gradient is $J/\varrho_i$. Equation~\eqref{eq:splitPhase} then
gives, to leading order in the current,
\begin{equation}
 \Phi=\phi_J+\frac{\hbar j_n}{4}
 \left(\frac{L_S}{\varrho_S^\infty}+\frac{L_P}{\varrho_P^\infty}\right),
 \qquad
 \varrho_S^\infty=\frac{K_S|\alpha_S|}{\beta},\qquad
 \varrho_P^\infty=\frac{5K_P|\alpha_P|}{6\beta},
 \label{eq:PhiphiJ}
\end{equation}
where $L_S$ and $L_P$ are the lengths of the singlet and triplet bulk
regions between the junction and the boundaries, and the bulk
stiffnesses are evaluated with the asymptotic values of the quadratic
coefficients. Combining Eqs.~\eqref{eq:localizedJ} and
\eqref{eq:PhiphiJ} we obtain the current--phase relation in
parametric form,
\begin{equation}
 j_n=j_2\sin(2\eta_J),\qquad
 \Phi-\frac{\pi}{2}=\eta_J+\Lambda\sin(2\eta_J),\qquad
 \Lambda=\frac{\hbar j_2}{4}
 \left(\frac{L_S}{\varrho_S^\infty}+\frac{L_P}{\varrho_P^\infty}\right).
 \label{eq:implicitCPR}
\end{equation}
From Eq.~\eqref{eq:implicitCPR}, we obtain
$\dd\Phi/\dd\eta_J=1+2\Lambda\cos(2\eta_J)$.
For $\Lambda>1/2$, this derivative vanishes at
$\cos(2\eta_J)=-1/(2\Lambda)$, i.e., beyond the
current maximum. At this point, $\Phi$ reaches
a maximum as a function of $\eta_J$, and the
current--phase relation $j_n(\Phi)$ becomes
multivalued.

With Eq.~\eqref{eq:ellJ} the condition $d\ll\ell_{\rm conv}$ reads
\begin{equation}
 \frac{2\beta(K_Ss^2+K_Pp^2)}{K_SK_P}\,d^2\ll1
 \label{eq:lumpedcond}
\end{equation}
in the region which dominates the overlap integral. Small amplitudes
favour this inequality at fixed $d$. An example is a layer, thick
compared with the coherence length, in which both quadratic
coefficients are positive, so that each condensate enters it only as a
decaying tail. If instead the amplitudes in the overlap are comparable
with their bulk values and $d$ is of the order of the GL coherence
length, the left-hand side of Eq.~\eqref{eq:lumpedcond} is of order
unity. Then $\eta$ varies across the overlap, and Eq.~\eqref{eq:etaSG}
must be solved together with the amplitude equations \eqref{eq:ampS}
and \eqref{eq:ampEL}. In this case Eq.~\eqref{eq:localizedJ} gives the
scale of the current without fixing its numerical coefficient. The
corrections cannot generate odd harmonics, because the transformation
$a(x)\to-a(x)$ leaves the complete GL functional invariant. The
equilibrium relation has the form \eqref{eq:CPR}. For a localized
overlap region, assuming that the condensate amplitudes retain their
zero-current profiles and that the phase difference accumulated in the
bulk is negligible, we obtain $I^{(2)}\simeq-\mathcal A j_2$, where
$j_2$ is defined in Eq.~\eqref{eq:localizedJ}.  Changes in the
condensate amplitudes and spatial variations of the relative phase can
modify this coefficient, generate higher even harmonics and shift the
current maximum.

\section{Numerical solution for model pairing profiles}
\label{sec:num}

Two questions remain open after the analysis of Sec.~\ref{sec:gl}. The first
is the value of the overlap integral which determines $j_2$
in Eq.~\eqref{eq:localizedJ}. The second is the current--phase relation
when the condition \eqref{eq:lumpedcond} for a localized
overlap is not satisfied. Both require the solution of the coupled GL
equations \eqref{eq:ELS} and \eqref{eq:ELP}. In this section we solve
them for two families of profiles of the quadratic coefficients. We
determine the zero-current structure of the interface, its response to
a small current, the stationary branches up to their maximum current,
and the stability of these branches.

\subsection{Dimensionless equations and pairing profiles}
\label{sec:dimless}

To cast the GL equations in dimensionless form, we
introduce a reference value $\alpha_0>0$ for the
magnitude of the quadratic coefficients in the GL
functional and measure lengths and gaps in units of
\begin{equation}
 \xi_S=\left(\frac{K_S}{\alpha_0}\right)^{1/2},
 \qquad
 \Delta_0=\left(\frac{\alpha_0}{\beta}\right)^{1/2},
 \label{eq:units}
\end{equation}
respectively. These quantities correspond to the GL
coherence length and the bulk gap of a singlet
condensate with $\alpha_S=-\alpha_0$.
In the following numerical analysis, we employ the
dimensionless coordinate and order parameters
\begin{equation}
 X=\frac{x}{\xi_S},\qquad
 S=\frac{\psi}{\Delta_0},\qquad
 P=\frac{a}{\Delta_0}.
\end{equation}
Throughout the numerical calculations, we fix the
nematic axis along the interface normal,
$\vartheta=0$, which gives $\kappa=7/5$ according
to Eq.~\eqref{eq:grad}.

Measuring the energy per unit area in units of
\(\alpha_0\Delta_0^2\xi_S\), the functional \eqref{eq:GL} becomes
\begin{align}
 \tilde\F&=\int_{-L}^L\dd X\,[|S'|^2+\kappa|P'|^2+V(S,P)],\\
 V&=A_S|S|^2+A_P|P|^2+\tfrac12|S|^4+\tfrac35|P|^4
 +2|S|^2|P|^2+\operatorname{Re}(S^{*2}P^2),
 \label{eq:dimV}
\end{align}
where \(A_i=\alpha_i/\alpha_0\), primes denote derivatives with respect
to \(X\) in this section, and \(L\) is the half-length of the
computational domain in units of \(\xi_S\). The GL equations
\eqref{eq:ELS} and \eqref{eq:ELP} take the form
\begin{align}
 S''&=A_S S+|S|^2S+2|P|^2S+P^2S^*,\label{eq:dimELS}\\
 \kappa P''&=A_P P+\tfrac65|P|^2P+2|S|^2P+S^2P^*.
 \label{eq:dimELP}
\end{align}
The only parameters are the ratio \(\kappa=K_P/K_S\) of the gradient
coefficients and those contained in the profiles \(A_i(X)\). The
neutron current is measured in units of
\begin{equation}
 j_0=\frac{4K_S\Delta_0^2}{\hbar\xi_S}
    =\frac{4\sqrt{K_S}\,\alpha_0^{3/2}}{\hbar\beta},
 \label{eq:currentunit}
\end{equation}
so that Eqs.~\eqref{eq:curr} and \eqref{eq:conversion} give the
dimensionless current
\begin{equation}
 \J=\frac{j_n}{j_0}
 =\operatorname{Im}(S^*S'+\kappa P^*P')
 =-\int_{-L}^{L}\dd X\,\operatorname{Im}(S^{*2}P^2).
 \label{eq:dimJ}
\end{equation}
The second form is the local Noether current. The third is the
integrated transfer between the channels and holds for the pure
endpoint conditions \(P(-L)=S(L)=0\). Their agreement can be used as a
test of the numerical solution.

The temperature dependence of the current unit follows
from the weak-coupling expressions for the GL coefficients.
Identifying $\alpha_0=N(0)\tau$, where
$\tau=1-T/T_c\ll1$, and using
Eqs.~\eqref{eq:beta} and \eqref{eq:grad}, we obtain
\begin{equation}
 j_0=\frac{8\pi}{\sqrt{21\zeta(3)}}\,
 N(0)v_FT_c\,\tau^{3/2}
 \simeq0.25\,\frac{k_F^2T_c}{\hbar}\,\tau^{3/2},
 \label{eq:j0phys}
\end{equation}
where we have used
$N(0)v_F=k_F^2/(2\pi^2\hbar)$.
Thus, for fixed dimensionless model parameters, the
Josephson current vanishes as $(1-T/T_c)^{3/2}$
on approaching the critical temperature.

The quantities introduced in Sec.~\ref{sec:CPRanalytic} have simple
dimensionless counterparts. The stiffnesses in units of
\(K_S\Delta_0^2\) are \(\tilde\varrho_S=|S|^2\) and
\(\tilde\varrho_P=\kappa|P|^2\), with
\(\tilde\varrho=\tilde\varrho_S+\tilde\varrho_P\) and
\(r=\tilde\varrho_P/\tilde\varrho\). The conversion length \eqref{eq:ellJ}
and the overlap current scale \eqref{eq:localizedJ} become
\begin{equation}
 \frac{\ell_{\rm conv}}{\xi_S}
 =\left[\frac{\kappa}{2(|S|^2+\kappa|P|^2)}\right]^{1/2},\qquad
 \J_2=\frac{j_2}{j_0}=\int_{-L}^{L}\dd X\,|S_0|^2|P_0|^2 ,
 \label{eq:dimJ2}
\end{equation}
where \(S_0\) and \(P_0\) are the zero-current order parameters.
We take
\begin{align}
 A_S&=\tanh(X/W)-b\operatorname{sech}^2(X/W),\notag\\
 A_P&=-\tanh(X/W)-b\operatorname{sech}^2(X/W),
 \label{eq:profiles}
\end{align}
with \(W=w/\xi_S\). The singlet coefficient is negative on the left
and the triplet coefficient on the right, with
\(A_S(-\infty)=A_P(+\infty)=-1\) and
\(A_S(+\infty)=A_P(-\infty)=+1\). The two bulk condensates thus have
the same quadratic coefficient \(-\alpha_0\). According to
Eq.~\eqref{eq:alpha} this corresponds to equal ratios \(T/T_{c}\) in
the two bulk phases. From left to right $T_{c,S}$ decreases overall
and $T_{c,P}$ increases. For $b>1/2$ the profiles are nonmonotonic.
The minima of $A_S$ and $A_P$ occur at $\tanh(X/W)=-1/(2b)$ and
$+1/(2b)$, respectively.

The parameter \(b\) controls the pairing in the transition layer,
since \(A_S(0)=A_P(0)=-b\). We compare two cases. For \(b=0\) both
coefficients vanish at the center, that is, both local critical
temperatures are equal to \(T\) there, and near the center
\(A_S\simeq X/W\simeq-A_P\). For \(b=0.75\) both coefficients are
negative for \(|\tanh(X/W)|<[(1+4b^2)^{1/2}-1]/(2b)\), that is, for
\(|X|<0.60\,W\), so that the temperature lies below both local
critical temperatures in a layer whose width grows with \(W\).

Negative coefficients do not by themselves imply an overlap of the
condensates. According to Sec.~\ref{sec:localmin} the uniform minimum
contains both condensates only if \(-A_S<-A_P<-(6/5)A_S \). For the
profiles \eqref{eq:profiles} this condition reads
\begin{equation}
 0<\tanh(X/W)<\frac{b}{11}\operatorname{sech}^2(X/W).
 \label{eq:sliver}
\end{equation}
For \(b=0\) it is satisfied nowhere, and for \(b=0.75\) only for
\(0<X<0.068\,W\). Everywhere else the uniform minimum at the local
values of the coefficients is a single condensate or the normal
state. The overlap found below extends over several coherence lengths
and is therefore maintained mainly by the gradient terms, which allow
each condensate to penetrate into the region of the other.

Since the dimensionless width $W$ is measured in units
of the GL coherence length, values $W<1$ are
compatible with the gradient expansion sufficiently
close to $T_c$. Indeed, as $T\to T_c$, the GL
coherence length $\xi_S$ diverges, whereas the
microscopic pairing length $\hbar v_F/(\pi T_c)$
remains finite. The validity of the gradient expansion
requires that the pairing strengths and the order
parameters vary slowly on microscopic length scales.
For the interface width this implies
\begin{equation}
 \max\left(k_F^{-1},\frac{\hbar v_F}{\pi T_c}\right)
 \ll w=W\xi_S .
 \label{eq:validwidth}
\end{equation}
Our results for $W=0.1$ therefore apply sufficiently
close to $T_c$ for this condition to be satisfied.

To provide a reference scale for the Josephson current,
we determine the maximum current that each condensate
can sustain in homogeneous matter. Far from the interface,
the order parameters take the form
$S=S_\infty e^{\ii\nu_S X}$ and
$P=P_\infty e^{\ii\nu_P X}$ in their respective bulk
regions, where $\nu_S$ and $\nu_P$ are the dimensionless
phase gradients. Substitution into
Eqs.~\eqref{eq:dimELS} and \eqref{eq:dimELP} gives
\begin{align}
 |S_\infty|^2&=1-\nu_S^2,&
 \J&=\nu_S(1-\nu_S^2),\nonumber\\
 |P_\infty|^2&=\frac56(1-\kappa\nu_P^2),&
 \J&=\frac56\kappa\nu_P(1-\kappa\nu_P^2).
 \label{eq:bulk}
\end{align}
Maximizing the currents with respect to the corresponding
phase gradients yields the bulk depairing currents
\begin{equation}
 \J_{\mathrm{dep},S}=\frac{2}{3\sqrt3}\simeq0.3849,
 \qquad
 \J_{\mathrm{dep},P}=\frac{5\sqrt\kappa}{9\sqrt3}
 \simeq0.3795,
 \label{eq:depair}
\end{equation}
where we have used $\kappa=7/5$. Since the same current
flows through both bulk regions, the smaller of the two
depairing currents sets an upper bound on the stationary
Josephson current. We therefore express the maximum
Josephson currents obtained below as fractions of
$\J_{\mathrm{dep},P}$.

When the boundaries lie far from the interface, the bulk flow can
account for most of the imposed phase difference. To isolate the contribution of the interface
we use Eq.~\eqref{eq:splitPhase} at \(x=0\) together with
Eq.~\eqref{eq:thetasplit}. Define
\begin{equation}
 \delta=\Phi-\frac{\pi}{2}=\theta_P(L)-\theta_S(-L)-\frac{\pi}{2}
\end{equation}
on the branch connected to the zero-current state with
\(\phi=+\pi/2\), and let \(\eta(X)=\phi(X)-\pi/2\) as before. In
dimensionless form \(\theta_S'=\J/\tilde\varrho-r\eta'\) and
\(\theta_P'=\J/\tilde\varrho+(1-r)\eta'\). Integrating the terms
containing \(\eta'\) by parts, and using \(r(-L)=0\) and \(r(L)=1\),
we obtain
\begin{equation}
 \delta=\J\int_{-L}^{L}\frac{\dd X}{\tilde\varrho(X)}
 +\int_{-L}^{L}\dd X\,r'(X)\,\eta(X).
 \label{eq:deltaexact}
\end{equation}
This relation is exact for every stationary solution with pure
endpoints. Together with the current in the form \eqref{eq:Jeta},
\(\J=\int\dd X\,|S|^2|P|^2\sin(2\eta)\), it is the counterpart of the
localized-junction relation~\eqref{eq:implicitCPR} for a distributed interface.
The first term of Eq.~\eqref{eq:deltaexact} is the phase
difference accumulated by the common flow of the two condensates.
The second is a weighted average of the deviation $\eta(X)$.
The weight $r'$ integrates to unity and is concentrated where the
relative contributions of the two condensates to the stiffness change.

We define the phase excess of the interface and its linear compliance
by
\begin{equation}
 \delta_{\rm int}=\delta-L(\nu_S+\nu_P),\qquad
 R_{\rm int}=\left.\frac{\dd\delta_{\rm int}}{\dd\J}\right|_{\J=0}.
 \label{eq:excess}
\end{equation}
The subtracted term is the phase which two uniform bulk condensates
would accumulate if they met at a sharp step at \(X=0\). For small
current it equals \(\J L[1+6/(5\kappa)]\). With
\(\nu_S=\J/\tilde\varrho_S^\infty\) and
\(\nu_P=\J/\tilde\varrho_P^\infty\), where
\(\tilde\varrho_S^\infty=|S_\infty|^2\) and
\(\tilde\varrho_P^\infty=\kappa|P_\infty|^2\),
Eq.~\eqref{eq:deltaexact} gives
\begin{equation}
 \delta_{\rm int}=\J\left[
 \int_{-L}^{0}\dd X\left(\frac{1}{\tilde\varrho}
        -\frac{1}{\tilde\varrho_S^\infty}\right)
 +\int_{0}^{L}\dd X\left(\frac{1}{\tilde\varrho}
        -\frac{1}{\tilde\varrho_P^\infty}\right)\right]
 +\int_{-L}^{L}\dd X\,r'\eta .
 \label{eq:deltaint}
\end{equation}
The integrands in the bracket vanish in the bulk, so that
\(\delta_{\rm int}\) does not depend on \(L\) once the boundaries lie
outside the transition. The first contribution to the phase excess reflects the
change in stiffness relative to the bulk values. For positive
current it is positive where the condensates are suppressed
and can be negative where they overlap strongly. The second
contribution arises from the deviation of the relative phase
from its equilibrium value during current transfer.

The compliance \(R_{\rm int}\) is an equilibrium
quantity which relates a phase to a supercurrent and involves no
dissipation. It plays the role of the inductance of the junction.
The excess depends on the choice of the dividing surface
because the two bulk gradients differ. If the step of the reference
state is placed at \(X_0\) instead of the origin, \(\delta_{\rm int}\)
changes by \(X_0(\nu_P-\nu_S)\) and \(R_{\rm int}\) by
\(X_0[6/(5\kappa)-1]=-X_0/7\) for \(\kappa=7/5\). We use \(X_0=0\),
where the two quadratic coefficients are equal.

To first order in the current the amplitudes keep their zero-current
values, as shown after Eq.~\eqref{eq:localizedJ}, and
Eq.~\eqref{eq:etaSG} reduces to a linear equation on the zero-current
profiles,
\begin{equation}
 (\tilde\varrho_{\rm rel}\eta')'-2|S_0|^2|P_0|^2\eta=-\J r',
 \qquad \tilde\varrho_{\rm rel}=\tilde\varrho_S\tilde\varrho_P/\tilde\varrho .
 \label{eq:phaseconv}
\end{equation}
Its solution inserted in Eq.~\eqref{eq:deltaint} gives the compliance.
If \(\eta\) is approximated by a constant \(\eta_J\) in the overlap,
Eq.~\eqref{eq:Jeta} gives \(\eta_J=\J/(2\J_2)\), and since \(r'\)
integrates to unity,
\begin{equation}
 R_{\rm int}\simeq R_\varrho+\frac{1}{2\J_2},\qquad
 R_\varrho=\int_{-L}^{0}\dd X\left(\frac{1}{\tilde\varrho_0}-1\right)
 +\int_{0}^{L}\dd X\left(\frac{1}{\tilde\varrho_0}
       -\frac{6}{5\kappa}\right),
 \label{eq:Rlumped}
\end{equation}
where \(\tilde\varrho_0=|S_0|^2+\kappa|P_0|^2\). This expression contains
only the zero-current profiles. We compare it with the numerical
compliance below.

\subsection{Numerical solutions: zero-current profiles and linear compliance}
\label{sec:zerocurrent}

We write Eqs.~\eqref{eq:dimELS} and \eqref{eq:dimELP} as a first-order
system for eight real functions and solve the boundary-value problem
by adaptive collocation with relative tolerance of $10^{-8}$ on the
residual. For the zero-current state and the linear response the fields
at the two ends are fixed at their bulk values at rest, \(S(-L)=1\),
\(P(-L)=0\), \(S(L)=0\) and
\(P(L)=\sqrt{5/6}\,\exp[\ii(\pi/2+\delta)]\). The error introduced by
the use of the moduli at rest is of second order in the current. The
derivative in Eq.~\eqref{eq:excess} is estimated from the solution at
\(\delta=0.05\) with \(L=\max(30,5W)\).

\begin{figure}[htbp]
\centering
\includegraphics[width=0.94\linewidth]{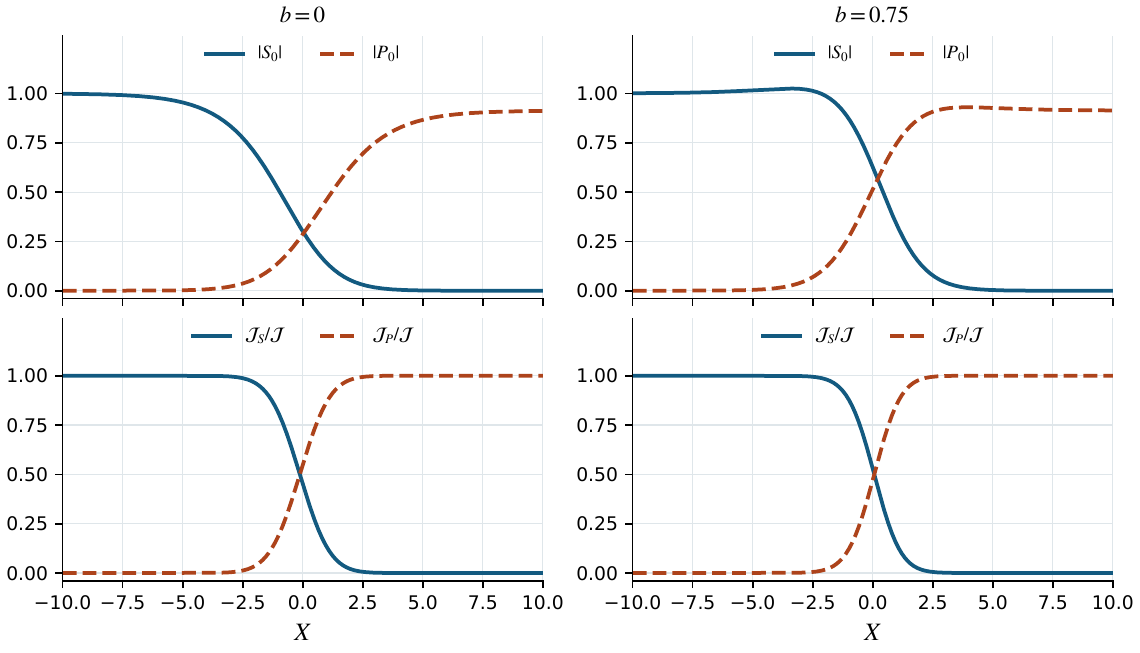}
\caption{Representative self-consistent GL solutions for \(W=3\).
Upper panels: gap amplitudes at zero current. Lower panels: the
singlet and triplet parts of the neutron current at
\(\eta(0)=\phi(0)-\pi/2=0.4\), normalized by the conserved total
current. The normal-state propagation has no tunnelling barrier in
either example. The conversion takes place over the overlap region.}
\label{fig:profiles}
\end{figure}

At zero current the relative phase is \(\pi/2\) wherever both fields
are nonzero, as required by Sec.~\ref{sec:localmin}. The upper panels
of Fig.~\ref{fig:profiles} show the amplitudes for \(W=3\). In both
cases each condensate extends into the region of the other over a few
coherence lengths. For \(b=0\) both amplitudes are strongly reduced at
the center. For \(b=0.75\) they remain a substantial fraction of their
bulk values throughout the transition, and the triplet amplitude
slightly exceeds its bulk value on the triplet side.

\begin{table}[htbp]
\centering
\caption{Properties of the interface for the profiles
\eqref{eq:profiles} with $\kappa=7/5$. Columns 3--6 give the
zero-current amplitudes at the center, the compliance
\eqref{eq:excess} estimated at \(\delta=0.05\), and the overlap
integral \(\J_2\) of Eq.~\eqref{eq:dimJ2}. \(\J_{\rm max}\) is the
largest current found on the stationary branch, compared in the last
two columns with \(\J_2\) and with the triplet depairing current
\(\J_{\mathrm{dep},P}=0.3795\).}
\small
\label{tab:gl}
\begin{tabular}{rr rrrr rrr}\toprule
\(W\)&\(b\)&\(|S_0(0)|\)&\(|P_0(0)|\)&\(R_{\rm int}\)&\(\J_2\)
&\(\J_{\rm max}\)&\(\J_{\rm max}/\J_2\)&\(\J_{\rm max}/\J_{\mathrm{dep},P}\)\\\midrule
0.1&0&0.447&0.399&12.09&0.0550&0.03809&0.69&0.100\\
1&0&0.385&0.355&17.83&0.0392&0.02704&0.69&0.071\\
3&0&0.301&0.285&37.98&0.0204&0.01396&0.68&0.037\\
6&0&0.247&0.236&72.99&0.0115&0.00784&0.68&0.021\\
12&0&0.198&0.191&149.41&0.00606&0.00413&0.68&0.011\\
24&0&0.158&0.152&313.76&0.00310&0.00211&0.68&0.006\\
1&0.75&0.588&0.496&4.47&0.154&0.09205&0.60&0.243\\
3&0.75&0.628&0.516&2.57&0.254&0.12905&0.51&0.340\\
6&0.75&0.645&0.510&1.72&0.327&0.14642&0.45&0.386\\
12&0.75&0.669&0.493&0.763&0.421&0.1629&0.39&0.429\\\bottomrule
\end{tabular}
\end{table}

As seen in Table~\ref{tab:gl} the two profiles respond to
an increase of the width in opposite ways. For \(b=0\) the amplitudes
at the center decrease and the compliance grows roughly in proportion
to \(W\). For \(b=0.75\) the amplitudes at the center are nearly
independent of \(W\), the overlap integral increases, and the
compliance decreases. Although the pairing symmetries on the two
sides differ, the interface with \(b=0.75\) is stiffer by more than
an order of magnitude at \(W=3\) and 6.

For the widths in Table~\ref{tab:gl}, Eq.~\eqref{eq:Rlumped} gives
$R_{\rm int}\simeq 11.70$, 17.25, 36.79, 70.81, 145.23 and 305.54
for $b=0$, and 4.43, 2.55, 1.70 and 0.756 for $b=0.75$, in order of
increasing width. The deviations from the numerical values in the
table are about $3\%$ and at most $1\%$, respectively. Over the full
width scan in Fig.~\ref{fig:width} the largest deviation is $3.3\%$
to two significant figures.
The linear response of the interface is thus described by
Eq.~\eqref{eq:Rlumped} in both regimes, even though the overlap is
not narrow compared with the conversion length. For \(b=0\) the
stiffness term $R_\varrho$ contributes about $22$--$47\%$ of the estimate.
For $b=0.75$ the conversion term dominates, and $R_\varrho$ decreases
with increasing width, becoming negative at $W=12$.

The numerical accuracy was tested for \(W=1\), \(b=0\). The current
is constant over the domain to better than \(10^{-12}\) and agrees
with the integrated conversion term in Eq.~\eqref{eq:dimJ} to nine
digits. The compliance evaluated at \(\delta=0.05\), which is the
value given in Table~\ref{tab:gl}, differs from its extrapolation to
zero bias by a relative amount of about \(10^{-4}\), and the
extrapolated value changes by less than \(10^{-5}\) when \(L\) is
varied between 12 and 40.

\subsection{Numerical solutions: current-carrying branches}
\label{sec:branches}

At finite current the bulk amplitudes must be free to adjust
according to Eq.~\eqref{eq:bulk}. We therefore replace the fixed
moduli by the natural conditions of Sec.~\ref{sec:variationGL}. At
the left end \(P=0\), \(S\) is real, which fixes the overall phase,
and \(\operatorname{Re}S'=0\). At the right end \(S=0\) and
\(\operatorname{Re}(P^*P')=0\), which is the condition \(\partial_X|P|=0\). One
further condition selects the solution on the branch. It can be the
phase of \(P\) at the right end, which fixes \(\delta\). This choice
fails where the branch turns back in \(\delta\). According to
Eq.~\eqref{eq:implicitCPR} this happens for \(\Lambda>1/2\), where in
the present units \(\Lambda=\J_2L[1+6/(5\kappa)]\) for bulk regions
of equal length \(L\). This criterion applies to the localized approximation. To follow the full solutions through a possible turn, we
use the deviation of the relative phase from its equilibrium value at the midpoint,
\begin{equation}
 \eta\equiv\eta(0)=\phi(0)-\frac{\pi}{2},
\end{equation}
as the continuation parameter. It increases monotonically along the
branch. The equations are solved on the two half-domains with
continuity of the four real field components and of their
derivatives at \(X=0\). We start from the zero-current solution
and increase \(\eta\) in steps of 0.025 with a tolerance of
\(2\times10^{-8}\). For \(W=6\), \(b=0.75\), where the total phase
changes rapidly with \(\eta\), steps of about 0.005 are required.
Continuation in the endpoint phase, with a tolerance of
\(2\times10^{-7}\), was used as an independent check on the rising
part of the branch.

The lower panels of Fig.~\ref{fig:profiles} show the two parts of the
current at \(\eta=0.4\). The singlet current is converted into the
triplet current within the overlap region, and their sum is constant.
In all solutions the local current agrees with the integral of the
conversion term in Eq.~\eqref{eq:dimJ} to \(10^{-8}\) or better.

\begin{figure}[htbp]
\centering
\includegraphics[width=.96\linewidth]{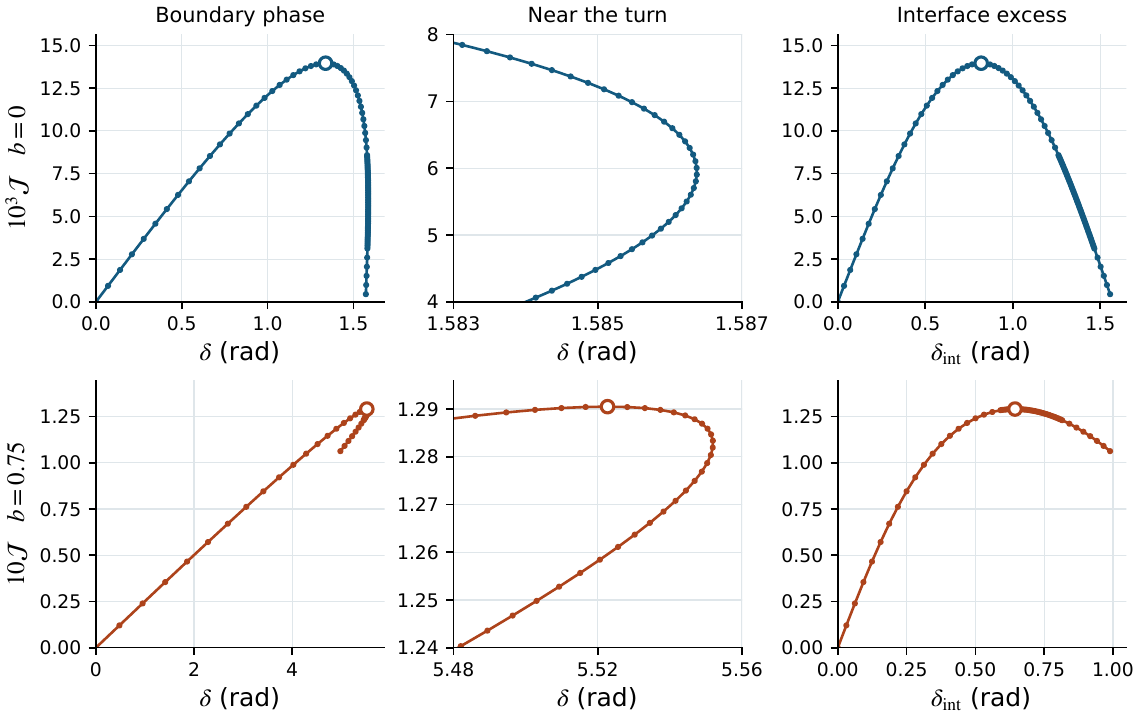}
\caption{Stationary current for $W=3$ and $L=20$ as a function
of the imposed phase difference $\delta$ (left panels)
and the phase excess of the interface $\delta_{\rm int}$
(right panels). The middle panels show an enlarged
view of the turning points in $\delta$. Open circles
indicate the maximum sampled currents. Lines connect
successive stationary solutions. Note the different
current scales in the two rows.}
\label{fig:phase}
\end{figure}
Figure~\ref{fig:phase} shows the same solutions as functions of the
two phase variables. For $b=0$ the largest current is
$\J_{\rm max}=0.01396$, reached at $\eta=0.65$, where $\delta=1.338$
and $\delta_{\rm int}=0.819$. For $b=0.75$ it is
$\J_{\rm max}=0.12905$, reached at $\eta=0.520$, where $\delta=5.523$
and $\delta_{\rm int}=0.644$. The flow in the bulk thus accounts for
about $39\%$ and $88\%$ of the boundary phase difference at the
respective maxima. The larger value in the second case reflects the
larger current. In terms of Eq.~\eqref{eq:implicitCPR} the two
examples have $\Lambda\simeq0.76$ and $9.4$, respectively.
In both cases the branch turns back in $\delta$ beyond the current
maximum, as shown in the middle panels, while the current remains a
single-valued function of $\eta(0)$.

The current--phase relation \eqref{eq:localizedJ} for a localized
junction would give the maximum $\J_2$ at
$\eta_J=\pi/4\simeq0.785$. The self-consistent maxima are smaller,
$0.68\,\J_2$ and $0.51\,\J_2$ in the two examples, and are reached at
a smaller distortion at the midpoint. Two effects which are absent
from the localized-junction approximation are responsible. The distortion $\eta(X)$
is not uniform over the overlap, and the amplitudes are reduced by the
flow and by the distortion itself through the terms proportional to
$(\theta_i')^2$ and to $\eta^2$ in Eqs.~\eqref{eq:ampS} and
\eqref{eq:ampEL}. These terms are of second order in the current and
do not affect the compliance, which explains why
Eq.~\eqref{eq:Rlumped} is accurate while Eq.~\eqref{eq:localizedJ}
overestimates the maximum current.

The curves in Fig.~\ref{fig:phase} follow individual stationary
solutions. They are not the equilibrium relation \eqref{eq:CPR}. To
construct the latter one would have to compare the grand potentials
of all stationary solutions with the same boundary phases and select
the lowest, as discussed at the end of Sec.~\ref{sec:micro}.

\begin{figure}[htbp]
\centering
\includegraphics[width=0.94\linewidth]{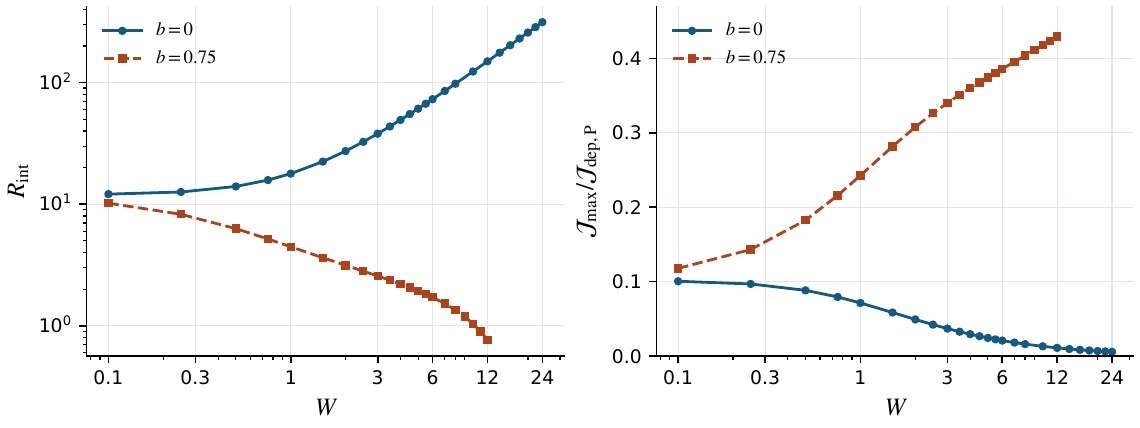}
\caption{Interface compliance (left) and maximum current in units
of the triplet depairing current (right) as functions
of the interface width $W$ for $b=0$ and $0.75$.
Symbols represent numerical solutions and lines
connect them. }
\label{fig:width}
\end{figure}

The last three columns of Table~\ref{tab:gl} and
Fig.~\ref{fig:width} show the dependence of the maximum current on
the width of the transition. The two profiles again behave in
opposite ways. For \(b=0\) the maximum current decreases with increasing width, from
\(10\%\) of the depairing current at \(W=0.1\) to \(0.6\%\) at
\(W=24\). For \(W\ge3\) it is approximately inversely proportional to
\(W\). The ratio \(\J_{\rm max}/\J_2\) remains between 0.68 and 0.69
over the whole range. The overlap integral of the equilibrium
amplitudes thus accounts for the dependence on the width, and the
estimate based on Eq.~\eqref{eq:localizedJ}
exceeds the maximum current by a constant factor of
about 1.5. Since the normal-state transmission is unity, the
reduction of the current is entirely an effect of the reduced pairing
in the transition layer. We return to the origin of the \(1/W\) law
in Sec.~\ref{sec:interpret}.

For \(b=0.75\) the maximum current increases with the width, from
\(24\%\) of the depairing current at \(W=1\) to \(43\%\) at \(W=12\).
The overlap integral increases faster and exceeds \(\J_{\mathrm{dep},P}\)
at \(W=12\), so that the ratio \(\J_{\rm max}/\J_2\) falls from 0.60
to 0.39. In this regime the interface is not the only element which
limits the current, and the reduction of the amplitudes by the flow
becomes important.

The maxima are insensitive to the size of the domain and to the
continuation variable. For \(W=6\), \(b=0.75\) the continuations in
\(\eta\) and in the endpoint phase, with \(L=30\) and \(L=40\), give
values of \(\J_{\rm max}\) which agree to five significant figures.
For Fig.~\ref{fig:width} the width was sampled more densely, with
\(L=\max(30,5W)\).

\subsection{Energetic stability of the stationary solutions}
\label{sec:stability}

We examine the second variation of the functional about
the stationary solutions within the one-dimensional model
at fixed $Q$.
The stability depends on what is held fixed. If the current is
prescribed, the appropriate functional is the Legendre transform of
\(\tilde\F\) with respect to the boundary phase difference,
\begin{equation}
 \mathcal F_{\rm cur}=\tilde\F-2\J\,\Phi .
 \label{eq:legendre}
\end{equation}
The factor of two follows from Eq.~\eqref{eq:boundaryJosephson},
which in the present units reads
\(\delta\tilde\F=2\J\,\delta\Phi\) for a stationary solution. The
stationary points of \(\mathcal F_{\rm cur}\) at fixed \(\J\) are the solutions
of the GL equations which carry this current. In the space of
perturbations the phase at the left end is fixed as a choice of
gauge, the absent field at each end remains zero, and the phase at
the right end and the two surviving moduli are free.

In terms of the real vectors
\(\bm S_R=(\operatorname{Re}S,\operatorname{Im}S)\) and
\(\bm P_R=(\operatorname{Re}P,\operatorname{Im}P)\) the potential
\eqref{eq:dimV} is
\begin{equation}
 V=A_S |S|^2+A_P |P|^2+\tfrac12 |S|^4+\tfrac35 |P|^4
 +|S|^2|P|^2+2(\bm S_R\cdot\bm P_R)^2,
\end{equation}
since \(\operatorname{Re}(S^{*2}P^2)
=2(\bm S_R\cdot\bm P_R)^2-|S|^2|P|^2\). The blocks of its Hessian are
\begin{align}
 V_{SS}&=(2A_S+2|S|^2+2|P|^2)\one+
 4\bm S_R\bm S_R^T+4\bm P_R\bm P_R^T,\\
 V_{PP}&=(2A_P+\tfrac{12}{5}|P|^2+2|S|^2)\one+
 \tfrac{24}{5}\bm P_R\bm P_R^T+4\bm S_R\bm S_R^T,\\
 V_{SP}&=4[\bm S_R\bm P_R^T+\bm P_R\bm S_R^T+
 (\bm S_R\cdot\bm P_R)\one],\qquad V_{PS}=V_{SP}^T .
\end{align}
The gradient terms contribute
\(-2\,\operatorname{diag}(1,1,\kappa,\kappa)\,\partial_X^2\). The
term \(-2\J\Phi\) in Eq.~\eqref{eq:legendre} is not quadratic in
the fields and contributes at the right end, where \(P=u+\ii v\) and
\(\theta_P=\arg P\),
\begin{equation}
 -\frac{2\J}{(u^2+v^2)^2}
 \begin{pmatrix}2uv&v^2-u^2\\v^2-u^2&-2uv\end{pmatrix}.
 \label{eq:bhess}
\end{equation}

We discretize the quadratic form with piecewise linear fields for the
gradient energy and with trapezoidal weights for the potential and
for the norm. The resulting generalized symmetric eigenvalue problem
is solved on meshes with spacings 0.10 and 0.05, and the sign of the
lowest eigenvalue is verified independently from the inertia of the
block-tridiagonal matrix. A positive lowest eigenvalue means that the
solution is a local minimum of \(\mathcal F_{\rm cur}\) with respect to
these one-dimensional perturbations.

\begin{figure}[htbp]
\centering
\includegraphics[width=0.94\linewidth]{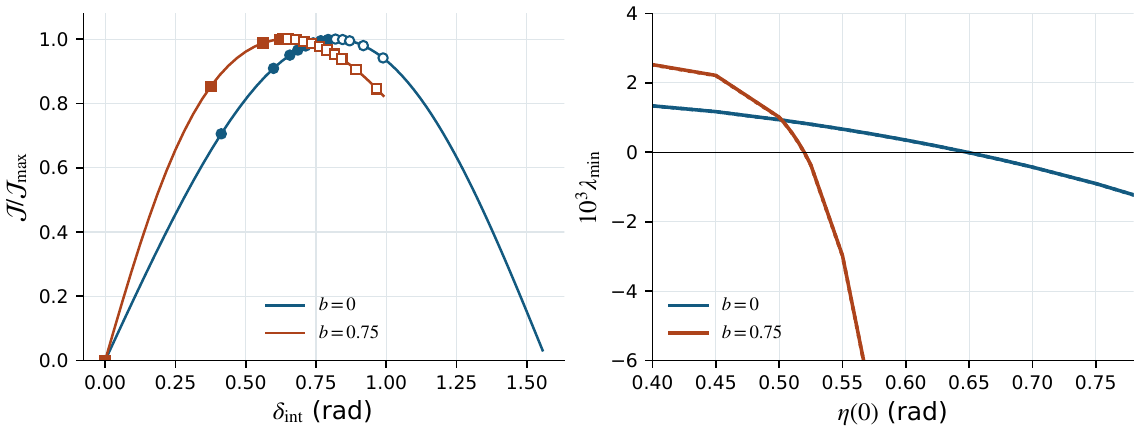}
\caption{
Left: stationary branches for $W=3$, with the
current normalized by its largest sampled value.
Filled and open symbols indicate positive and negative
values of the lowest eigenvalue of the Hessian at fixed
current, respectively. Right: the lowest eigenvalue as
a function of the relative phase deviation $\eta(0)$
at the interface center. The results for mesh spacings
of $0.05$ and $0.10$ are practically indistinguishable
on the scale of the figure.
}
\label{fig:stable}
\end{figure}
Figure~\ref{fig:stable} shows that the lowest eigenvalue is positive
on the rising part of the branch and changes sign at the current
maximum. For \(W=3\), \(b=0\) the change of sign lies between
\(\eta=0.625\) and 0.650, and for \(W=3\), \(b=0.75\) between
\(\eta=0.515\) and 0.520. In both intervals the current is within
\(0.2\%\) of its maximum. The same is found for \(W=6\), \(b=0.75\),
and the two mesh spacings give the same signs. The Hessian was
evaluated for these three branches only. For them the maximum
stationary current coincides with the loss of local stability at
fixed current.

The coincidence of the change of sign with the current maximum has a
general origin. Let \(\bm y_\eta\) denote the solutions along a
branch. Differentiating the stationarity condition of
\(\tilde\F-2\J(\eta)\Phi\) with respect to \(\eta\) gives
\begin{equation}
 \mathcal H_{\J}\,\partial_\eta\bm y_\eta
      =2\frac{\dd\J}{\dd\eta}\,\mathrm{grad}\,\Phi ,
 \label{eq:turning}
\end{equation}
where \(\mathcal H_\J\) is the Hessian of \(\mathcal F_{\rm cur}\). At a
maximum of the current the right-hand side vanishes, and the tangent
to the branch is a zero mode of \(\mathcal H_\J\). If instead both
boundary phases are held fixed, the relevant functional is
\(\tilde\F\) and the admissible perturbations satisfy
\(\delta\Phi=0\). The tangent to the branch is then admissible only
where \(\dd\Phi/\dd\eta=0\), that is, where the branch turns back
in the boundary phase difference. In this ensemble a zero mode
therefore appears at the turning point in the phase and not at the
current maximum. Equation~\eqref{eq:implicitCPR} shows the
same structure. The current is maximal at \(\eta_J=\pi/4\), whereas
the phase turns back at \(\cos(2\eta_J)=-1/(2\Lambda)\), which lies
beyond the maximum and exists only for \(\Lambda>1/2\).

Since another mode could become unstable at a smaller bias, we also
evaluated the lowest eigenvalue at fixed boundary phases for $W=3$
and $L=20$, restricting $\delta\bm P_R(L)$ to the direction of
$\bm P_R(L)$. It is positive at the current maximum and remains
positive beyond it. It changes sign between $\eta=1.275$ and $1.300$
for $b=0$, and between $\eta=0.550$ and $0.575$ for $b=0.75$. These
intervals contain the turns in the boundary phase shown in
Fig.~\ref{fig:phase}.

\section{Discussion}
\label{sec:discussion}

\subsection{Transition layer without pairing}
\label{sec:interpret}

For \(b=0\) the maximum current decreases as \(1/W\). This behaviour
follows from a scaling property of the GL equations. For \(W\gg1\)
the fields vary near the center on a scale which is small compared
with \(W\), and the profiles can be linearized, \(A_S\simeq X/W\) and
\(A_P\simeq-X/W\). The substitution
\begin{equation}
 X=W^{1/3}Y,\qquad
 S=W^{-1/3}\mathcal S(Y),\qquad P=W^{-1/3}\mathcal P(Y)
 \label{eq:scale}
\end{equation}
gives the same power \(W^{-1}\) to the gradient, quadratic and cubic
terms of Eqs.~\eqref{eq:dimELS} and \eqref{eq:dimELP}, and removes
\(W\) from them. With primes now denoting derivatives with respect to
\(Y\),
\begin{align}
 \mathcal S''&=Y\mathcal S+|\mathcal S|^2\mathcal S+
           2|\mathcal P|^2\mathcal S+\mathcal P^2\mathcal S^*,\quad
 \kappa\mathcal P''=-Y\mathcal P+\tfrac65|\mathcal P|^2\mathcal P+
           2|\mathcal S|^2\mathcal P+\mathcal S^2\mathcal P^*, \notag\\
 W\J&=\operatorname{Im}(\mathcal S^*\mathcal S'
                     +\kappa\mathcal P^*\mathcal P').
 \label{eq:inner}
\end{align}
Far from the center the solution approaches the local uniform minimum,
\(|\mathcal S|^2\to-Y\) for \(Y\to-\infty\) and
\(|\mathcal P|^2\to5Y/6\) for \(Y\to+\infty\). These are matching
conditions to the slowly varying outer solution. The first correction
from the expansion of \(\tanh(X/W)\) is of relative order \(W^{-4/3}\)
at fixed \(Y\).

The set of equations \eqref{eq:inner} contains \(\kappa\) as a single
parameter. The amplitudes at the center
decrease as \(W^{-1/3}\), and the width of the region in which the
condensates overlap grows as \(W^{1/3}\).  In physical units this
width is \(\xi_S^{2/3}w^{1/3}\), which is small compared with the
width \(w\) of the profiles.  The current at a given distortion of the
relative phase, and hence its maximum, is proportional to \(1/W\), and
so is the overlap integral \(\J_2\).  The contribution of the inner region to the phase
excess at a given distortion is independent of \(W\), which gives a
compliance proportional to \(W\). The outer regions add a logarithm.
There the stiffness follows the local coefficient,
\(\tilde\varrho\propto|\tanh(X/W)|\), and recovers its bulk value
only on the scale \(W\). The stiffness integrals in
Eq.~\eqref{eq:deltaint}, cut off at \(|X|\sim W^{1/3}\), then give
\(R_\varrho\simeq\tfrac23[1+6/(5\kappa)]\,W\ln W\) to logarithmic
accuracy. The compliance therefore grows as \(W\ln W\) for very
broad interfaces, although the term linear in \(W\) dominates for the
widths in Table~\ref{tab:gl}.  Finally, the conversion length
\eqref{eq:dimJ2} grows as the inverse amplitude, that is, as
\(W^{1/3}\), in the same way as the width of the overlap. Their ratio
is a number of order unity which does not depend on \(W\). The
condition \eqref{eq:lumpedcond} is therefore never satisfied in this
regime, however weak the pairing at the center, but the estimate based
on Eq.~\eqref{eq:localizedJ}
has the correct dependence on the width.

The numerical results support these scalings. Between \(W=3\)
and \(W=6\) the singlet amplitude at the center decreases by the
factor 0.82, to be compared with \(2^{-1/3}=0.79\), and the
compliance increases by the factor 1.92. The products
\(W\J_{\rm max}\) for \(W=3\), 6, 12 and 24 are 0.0419, 0.0470,
0.0495 and 0.0506, and the products \(W\J_2\) are 0.061, 0.069, 0.073
and 0.074. Both sequences approach constants, and their ratio is 0.68
throughout. Extrapolation with the leading correction proportional to
\(W^{-4/3}\) gives
\begin{equation}
 \J_{\rm max}\simeq\frac{0.051}{W}\qquad(b=0,\ W\gg1).
 \label{eq:Jmaxscaling}
\end{equation}
The extrapolated coefficient characterizes the inner problem \eqref{eq:inner}
for the chosen stiffness ratio $\kappa=7/5$.

In physical units Eqs.~\eqref{eq:Jmaxscaling},
\eqref{eq:currentunit} and \eqref{eq:grad} give
\begin{equation}
 j_{\rm max}\simeq0.21\,\frac{K_S\alpha_0}{\hbar\beta w}
 =0.034\,\hbar v_F^2\,\frac{\alpha_0}{w}.
 \label{eq:jmaxphys}
\end{equation}
For these profiles the leading dependence on the width enters through \(\alpha_0/w\), which is the slope
\(|\dd\alpha_i/\dd x|\) of the two quadratic coefficients at the
point where they vanish. By Eq.~\eqref{eq:alpha} this slope is
\(N(0)\,|\dd\ln T_{c,i}/\dd x|\). This result applies in the
broad-interface regime $w\gg\xi_S$. At fixed physical width $w$,
the divergence of $\xi_S=\sqrt{K_S/\alpha_0}$ as $\alpha_0\to0$
eventually invalidates this inequality. Equation~\eqref{eq:jmaxphys}
therefore gives the dependence on the local slope in this regime.
Equation~\eqref{eq:jmaxphys} assumes that the two coefficients vanish
at the same point with opposite slopes of equal magnitude, as in
Eq.~\eqref{eq:profiles}.

\subsection{Transition layer with pairing}
\label{sec:persistent}

For \(b=0.75\) the amplitudes are not small. Both quadratic coefficients
are negative in a layer of width \(1.2\,W\), the amplitudes at the
center stay close to 0.6 and 0.5 for the widths in Table~\ref{tab:gl}, and the conversion
length at the center is about one coherence length. The current is
converted over a region two to four times longer than this, in which
both stiffnesses are comparable with their bulk values. The term
$R_\varrho$ of Eq.~\eqref{eq:Rlumped} measures the integrated excess
of the inverse total stiffness over its piecewise bulk reference.
For $W=12$ it is $-0.432$, although the stiffness at the center
remains below both bulk values. Regions of enhanced stiffness away
from the center contribute to the integral. The conversion term
$1/(2\J_2)$ also decreases as the overlap grows. Together these
effects explain the decrease of the compliance in Table~\ref{tab:gl}.

In this regime the description of the interface as a junction loses
its meaning in two respects. First, the phase excess of the interface
is a small part of the boundary phase difference, \(12\%\) at the
current maximum in the example of Fig.~\ref{fig:phase}. The current is
carried through the transition as an ordinary superflow of two
overlapping condensates, with a gradual change of the carrier.
Secondly, the overlap integral \(\J_2\) is no longer small compared
with the depairing current and exceeds it at \(W=12\). The maximum
current is then determined together by the conversion and by the
reduction of the amplitudes by the flow, and \(\J_{\rm max}/\J_2\)
decreases with the width.

The maximum current cannot exceed \(\J_{\mathrm{dep},P}\). For
\(W\to\infty\) the fields follow the local uniform minimum, and the
conversion takes place in the layer \eqref{eq:sliver}, whose width
also grows in proportion to \(W\). One then expects the maximum
current to approach a finite fraction of the depairing current. The
present results, which reach \(43\%\) at \(W=12\) and are still
increasing, do not determine this limit.

The two profiles differ only in the pairing strength within the
transition layer. They have the same normal-state transmission, the
same bulk phases and the same selection rule \eqref{eq:CPR}, and
their maximum currents at \(W=12\) differ by a factor of forty. The
strength of the pairing in the transition layer, and not the change
of the pairing symmetry, determines whether the interface is a weak
link.

\subsection{Relation to the neutron-star Josephson mechanism}
\label{sec:NS}

In Ref.~\cite{Sedrakian2025} the two condensates were described by
scalar fields coupled at a sharp interface by a phenomenological
pair-transfer term. The present calculation changes this picture in
two respects. First, the selection rule excludes the first harmonic.
For a localized overlap with approximately fixed amplitudes we find
$j_n\simeq-j_2\sin(2\phi_J)$, where the relative phase $\phi_J$ in
the overlap region coincides with $\Phi$ when the phase accumulated
in the bulk is negligible. Secondly, the magnitude of the current is
not tied to a small transfer amplitude. The suppression by the factor
$(|t|/\Delta)^2$ found in Appendix~\ref{app:tunnel} is a property of
weak tunnelling, whereas a perfectly transmitting sharp contact with
equal gaps carries, at zero temperature, half the maximum response
of a singlet--singlet contact (Appendix~\ref{sec:rigid}). For a
continuous interface the current transfer can be concentrated in a
narrow region or distributed over an extended layer in which both
condensates carry superflow, depending on the pairing profile.

The absence of the first Josephson harmonic also has
implications for the time-dependent Josephson effect
considered in Ref.~\cite{Sedrakian2025}. In the quasistatic limit, if the motion of neutron vortices induces a phase
difference varying linearly with time,
$\Phi(t)=\Phi_0+\omega t$, the leading contribution
to the Josephson current oscillates at the angular
frequency $2\omega$, twice that predicted by a
conventional sinusoidal current--phase relation.
A quantitative assessment of this effect requires
a time-dependent treatment of the neutron condensates
and their coupling to the proton superconductor
through entrainment, which is beyond the scope
of the present work.

\section{Conclusions}
\label{sec:conclusions}
We have studied the transfer of a neutron supercurrent
between a $\Sgap$ and a $\Pgap$ condensate across a
continuous interface, neglecting normal reflection
of neutrons at the interface. We find that
for a fixed real triplet tensor and spin-independent propagation
along each momentum direction, the reversal of the sign of the
triplet field interchanges the two spin sectors of the quasiparticle
problem. The equilibrium grand potential is consequently
$\pi$-periodic in the boundary phase difference, and the current
contains only even harmonics [Eq.~\eqref{eq:CPR}]. This selection
rule does not rely on an expansion in a tunnelling amplitude or in
the gaps. It is protected by the reflection symmetry in the plane
which contains the interface normal and the nematic axis, and
therefore holds for the full microscopic functional. It can be lifted
by perturbations which break this symmetry, such as a magnetic field,
a texture of the triplet tensor or a disordered interface.

Near the pairing transitions the two condensates are not coupled at
quadratic order, either in the local or in the gradient terms of the
GL functional. The mixed quartic term locks their relative phase at
$\pm\pi/2$ in the absence of flow, and a distortion of the relative
phase transfers current between the channels while the total neutron
current is conserved. The relative phase obeys an equation of the
sine-Gordon type [Eq.~\eqref{eq:etaSG}], driven by the current where
the carrier changes. For an overlap narrow compared with the
conversion length \eqref{eq:ellJ} this gives
$j_n=-j_2\sin(2\phi_J)$, where $j_2$ is the overlap integral of the
equilibrium amplitudes [Eq.~\eqref{eq:localizedJ}].

The numerical solutions show to what extent these relations hold when
the overlap is not narrow. The compliance of the interface at small
current is reproduced by the analytic estimate \eqref{eq:Rlumped}
within about $3\%$. The maximum current is smaller than $j_2$, because
the distortion of the relative phase is not uniform and the
amplitudes are reduced by the flow. When both quadratic coefficients
vanish at the center of the transition, the maximum current is close
to $0.68\,j_2$ and decreases as $0.051\,j_0\,\xi_S/w$ for a broad
interface. It then depends only on the slope of the quadratic
coefficients at the point where they vanish
[Eq.~\eqref{eq:jmaxphys}]. When the pairing persists in the transition
layer, the maximum current increases with the width and reaches $43\%$
of the smaller bulk depairing current at $W=12$. The current is then
converted gradually within an ordinary superflow. In the three cases
tested, the maximum stationary current coincides with the loss of
local stability at fixed current.

The two regimes have the same normal-state transmission and obey the
same selection rule. The magnitude of the current is determined by
the pairing in the transition layer, that is, by the density
dependence of the two critical temperatures across the transition.
This information is therefore required for any quantitative
application to neutron stars. Such an application also needs the
extension of the theory to temperatures well below the critical
temperatures, for which the quasiclassical equations are given in
Appendix~\ref{app:qc}, the relaxation of the triplet tensor near the
interface, and the dynamics of the phase in the presence of vortices
and of the entrained proton component.

\vspace{6pt}

\funding{A.~S. acknowledges support from the Polish National Science
Centre (NCN) under Grant No.~2023/51/B/ST9/02798.}

\vspace{6pt}\noindent{\fontsize{9}{9}\selectfont\textbf{Data Availability
Statement:} The numerical data underlying the figures, the plotting
scripts and the code for the interface calculations are available from
the author upon reasonable request.\par}

\conflictsofinterest{The author declares no conflicts of interest.}

\clearpage

\appendix
\appendixtitles{yes}
\appendixsections{multiple}

\section{Weak tunnelling between separate reservoirs}
\label{app:tunnel}

In this appendix we examine the Josephson effect between
singlet and triplet condensates in the weak-tunnelling
limit. Our aim is to establish the consequences of the
different spin symmetries of the two condensates for
the magnitude and phase dependence of the Josephson
current. We consider two otherwise independent reservoirs
separated by a barrier or coupled through a small orbital
overlap. The transfer of neutrons between the reservoirs
is described by the Hamiltonian
\begin{equation}
 H_T=\sum_{\bm k\bm p,\alpha\beta}
 \left[c^\dagger_{S\bm k\alpha}
 t_{\alpha\beta}(\bm k,\bm p)c_{P\bm p\beta}
 +\text{h.c.}\right].
 \label{eq:ht}
\end{equation}
Here the labels $S$ and $P$ denote the singlet and
triplet reservoirs, respectively, and
$t_{\alpha\beta}(\bm k,\bm p)$ is the single-particle
transfer matrix. We initially retain its full spin and
momentum dependence and assume that the pairing gaps
in the two reservoirs remain unchanged by tunnelling.

In the time-reversed hole representation introduced in
Sec.~\ref{sec:BdG_action}, the transfer matrix from
reservoir $P$ to reservoir $S$ in Nambu space is
\begin{equation}
 {\cal V}_{\bm k\bm p}=
 \begin{pmatrix}
 t(\bm k,\bm p)&0\\
 0&-\sigma_y t^*(-\bm k,-\bm p)\sigma_y
 \end{pmatrix}.
\end{equation}
The minus sign in the hole block follows from the
negative transpose of the normal one-body Hamiltonian
in the hole sector. Denoting the Nambu Green functions
of the uncoupled reservoirs by ${\cal G}_S$ and
${\cal G}_P$, we write the inverse Green function of
the coupled system as
\begin{equation}
 {\cal G}^{-1}=
 \begin{pmatrix}
 {\cal G}_S^{-1}&-{\cal V}\\
 -{\cal V}^\dagger&{\cal G}_P^{-1}
 \end{pmatrix}.
\end{equation}
Taking the Schur complement of the $P$ block gives
\begin{equation}
 \frac{\det {\cal G}^{-1}}
 {\det {\cal G}_S^{-1}\det {\cal G}_P^{-1}}
 =\det(1-M),
 \qquad
 M={\cal G}_S{\cal V}{\cal G}_P{\cal V}^\dagger,
\end{equation}
where the matrix products include summations over
intermediate orbital and spin states.

The change in the thermodynamic potential due to
tunnelling at fixed pairing gaps is
\begin{equation}
 \delta\Omega=-\frac{T}{2}\sum_n\Tr\ln(1-M)
 =\sum_{m=1}^{\infty}\delta\Omega^{(2m)}.
\end{equation}
Since $M$ is quadratic in the transfer matrix, the
second- and fourth-order contributions are
\begin{align}
 \delta\Omega^{(2)}&=\frac{T}{2}\sum_n\Tr M,\\
 \delta\Omega^{(4)}&=\frac{T}{4}\sum_n\Tr M^2.
\end{align}

To evaluate the phase-dependent contribution at second
order, it is convenient to return temporarily to the
original particle--hole basis, in which the hole
transfer block is $-t^*(-\bm k,-\bm p)$. We denote
the upper off-diagonal block of the uncoupled Green
function in this basis by $F_i$, where $i=S,P$.
For the homogeneous unitary pairing states considered
here, the lower off-diagonal block is $F_i^\dagger$
at the same Matsubara frequency.

Multiplication of the Nambu matrices produces two
products of normal propagators, which are independent
of the relative phase, and two products of anomalous
propagators, which are complex conjugates after taking
the trace. The phase-dependent contribution is thus
\begin{align}
 \delta\Omega^{(2)}_\Phi
 &=-T\sum_{n,\bm k,\bm p}
 \operatorname{Re}{\cal A}_{\bm k\bm p,n},\\
 {\cal A}_{\bm k\bm p,n}
 &=\tr_s\left[
 F_S^\dagger(\bm k,\ii\omega_n)
 t(\bm k,\bm p)
 F_P(\bm p,\ii\omega_n)
 t^T(-\bm k,-\bm p)\right].
 \label{eq:transfertrace}
\end{align}
Introducing $B_i=\omega_n^2+E_i^2$, where $E_i$
are the quasiparticle excitation energies in the
respective reservoirs, we have
\begin{equation}
 F_S=-\frac{\psi\ii\sigma_y}{B_S},
 \qquad
 F_P=-\frac{a(\bm\sigma\cdot Q\hat{\bm p})
 \ii\sigma_y}{B_P}.
\end{equation}
For spin-independent tunnelling,
$t_{\alpha\beta}=t\delta_{\alpha\beta}$, the spin
trace in Eq.~\eqref{eq:transfertrace} reduces to
\begin{equation}
 \tr_s\left[(\ii\sigma_y)^\dagger
 (\bm\sigma\cdot Q\hat{\bm p})\ii\sigma_y\right]
 =\tr_s(\bm\sigma\cdot Q\hat{\bm p})=0.
\end{equation}
The cancellation occurs for each pair of momenta,
independently of the orbital structure of the transfer
matrix. Consequently, spin-independent tunnelling
between singlet and triplet condensates does not
generate a Josephson current to second order in the
transfer amplitude. This result reflects the
orthogonality of the singlet and triplet spin states.
Spin-dependent tunnelling that rotates the spins of
the two transferred neutrons differently can lift
this restriction.

At fourth order, the terms in $\Tr M^2$ containing
two anomalous propagators from each reservoir can
generate phase factors $e^{\pm 2\ii\Phi}$, whereas
terms containing a single triplet anomalous propagator
have a vanishing spin trace for spin-independent
tunnelling. The second Josephson harmonic is therefore
allowed at fourth order. Its coefficient, however,
need not be positive or even nonvanishing for an
arbitrary momentum dependence of the transfer matrix.
The exact $\pi$ periodicity of the thermodynamic
potential for propagation along conserved trajectories
was established in Sec.~\ref{sec:sym}.

To obtain an analytical expression for the leading
nonvanishing Josephson current, we specialize to a
single pair of matched spin-degenerate orbitals, one
in each reservoir, with their time-reversed partners
understood. We assume a real, spin-independent transfer
amplitude $t$ and introduce the notation
\begin{equation}
 d=q|a|,\qquad
 E_S^2=\epsilon_S^2+|\psi|^2,\qquad
 E_P^2=\epsilon_P^2+d^2,
\end{equation}
where $\epsilon_S$ and $\epsilon_P$ are the
single-particle energies of the two orbitals measured
relative to their respective chemical potentials.
In the time-reversed hole representation, the transfer
matrix and the uncoupled Green functions take the form
\begin{equation}
 {\cal V}=t\tau_3,\qquad
 {\cal G}_i=-\frac{\ii\omega_n+H_i}{B_i},
\end{equation}
where $\tau_3$ is the third Pauli matrix in Nambu
space and $H_i$ is the BdG Hamiltonian of reservoir
$i$.

We choose the phase of the singlet condensate to be
zero and diagonalize the spin operator
$\bm\sigma\cdot Q\hat{\bm p}$. The pairing gaps in
the two resulting spin sectors are
\begin{equation}
 D_S=|\psi|,\qquad
 D_{P,\lambda}=\lambda d e^{\ii\Phi},
 \qquad \lambda=\pm1.
\end{equation}
For each spin sector we define
$M_\lambda={\cal G}_S{\cal V}
{\cal G}_{P,\lambda}{\cal V}^\dagger$.
Taking the trace over the two-dimensional Nambu
space gives
\begin{equation}
 \tr_N M_\lambda=
 \frac{2|t|^2}{B_SB_P}
 \left[-\omega_n^2+\epsilon_S\epsilon_P
 -\lambda|\psi|d\cos\Phi\right].
 \label{eq:trM}
\end{equation}
The determinant
$\det M_\lambda=|t|^4/(B_SB_P)$ is independent of
the relative phase. The phase-dependent terms in
Eq.~\eqref{eq:trM} cancel upon summation over
$\lambda=\pm1$, in agreement with the general
second-order result derived above.

To evaluate the fourth-order contribution, we use
the identity
\begin{equation}
 \tr_N M_\lambda^2
 =(\tr_N M_\lambda)^2-2\det M_\lambda .
\end{equation}
The terms linear in $\cos\Phi$ again cancel upon
summation over the two spin sectors, whereas those
proportional to $\cos^2\Phi$ add. Using
$\cos^2\Phi=(1+\cos2\Phi)/2$, we obtain
\begin{equation}
 \delta\Omega_\Phi^{(4)}=C_2\cos(2\Phi),
 \qquad
 C_2=T\sum_{n\in\mathbb Z}
 \frac{|t|^4|\psi|^2d^2}
 {(\omega_n^2+E_S^2)^2(\omega_n^2+E_P^2)^2}.
 \label{eq:t4}
\end{equation}
The coefficient $C_2$ is positive because it
originates from the square of the phase-dependent
part of the Nambu trace. The thermodynamic potential
therefore has minima at $\Phi=\pm\pi/2$, in agreement
with the GL theory. Differentiating with respect to
the relative phase, we obtain the leading contribution
to the Josephson current,
\begin{equation}
 I_n(\Phi)=\frac{2}{\hbar}
 \frac{\partial\delta\Omega_\Phi^{(4)}}{\partial\Phi}
 =-\frac{4C_2}{\hbar}\sin(2\Phi).
 \label{eq:t4current}
\end{equation}
The second harmonic describes the correlated transfer
of two Cooper pairs between the reservoirs.

For comparison, the phase-dependent contribution to
the thermodynamic potential of two singlet reservoirs
with the same gap magnitudes and single-particle
energies is, to second order in $t$,
\begin{equation}
 \delta\Omega_{SS,\Phi}^{(2)}
 =-2T\sum_{n\in\mathbb Z}
 \frac{|t|^2|\psi|d}{B_SB_P}\cos\Phi .
 \label{eq:ss2}
\end{equation}
To quantify the suppression of the Josephson current
in the singlet--triplet junction relative to the
singlet--singlet junction, we consider the
zero-temperature limit, in which the Matsubara
sums are replaced by frequency integrals. The
integral required for the evaluation of $C_2$ is
\begin{equation}
 \int_{-\infty}^{\infty}\frac{\dd\omega}{2\pi}
 \frac{1}{(\omega^2+A^2)^2(\omega^2+B^2)^2}
 =\frac{A^2+3AB+B^2}{4A^3B^3(A+B)^3}.
 \label{eq:tint}
\end{equation}
For two orbitals at their respective Fermi surfaces,
$\epsilon_S=\epsilon_P=0$, and equal gap magnitudes,
$|\psi|=d=\Delta$, we obtain
\begin{equation}
 \delta\Omega_{SP,\Phi}^{(4)}
 =\frac{5|t|^4}{32\Delta^3}\cos(2\Phi),
 \qquad
 \delta\Omega_{SS,\Phi}^{(2)}
 =-\frac{|t|^2}{2\Delta}\cos\Phi .
\end{equation}
The corresponding critical currents and their ratio
are
\begin{equation}
 I_{c,SP}=\frac{5|t|^4}{8\hbar\Delta^3},
 \qquad
 I_{c,SS}=\frac{|t|^2}{\hbar\Delta},
 \qquad
 \frac{I_{c,SP}}{I_{c,SS}}
 =\frac{5|t|^2}{8\Delta^2}.
 \label{eq:weakratio}
\end{equation}

The suppression by the factor $(|t|/\Delta)^2$ in
Eq.~\eqref{eq:weakratio} is a property of weak tunnelling,
$|t|\ll\Delta$, and its numerical prefactor is specific to the
discrete model considered here. The absence of the first harmonic,
by contrast, does not require a small transfer amplitude.

\section{Josephson response of a transparent interface with prescribed pairing fields}
\label{sec:rigid}

In Appendix~\ref{app:tunnel} we found that the transfer of
two Cooper pairs gives rise to a second Josephson harmonic
whose amplitude is of fourth order in the tunnelling matrix
element. Here we show that the absence of the first harmonic does
not imply a small Josephson current when neutrons cross the interface
without normal reflection. We first
consider a sharp transition between the singlet and triplet
condensates. We then allow the condensates to overlap over
a finite distance and examine how the width of this region
affects the phase dependence of the thermodynamic potential.

In both calculations we prescribe the spatial profiles of the
pairing amplitudes and vary the phase $\Phi$ of the triplet
condensate relative to the singlet condensate. We calculate
the response per spin-degenerate transverse channel,
\begin{equation}
 {\cal I}_{\rm imp}(\Phi)=\frac{2}{\hbar}
 \frac{\partial\Omega}{\partial\Phi},
 \label{eq:impresponse}
\end{equation}
where $\Omega$ is the thermodynamic potential for the
prescribed fields. To determine the maximum stationary
current through a continuous interface, one must also allow
the amplitudes and phases to adjust self-consistently,
as in the main text.

We assume a spin-independent normal Hamiltonian, equal Fermi
velocities on the two sides and perfect transmission in the
normal state. A neutron with Fermi velocity $v_F\hat{\bm k}$
then crosses the interface without changing its direction.
For a fixed real tensor $Q$, the eigenvectors of
$\bm\sigma\cdot Q\hat{\bm k}$ are independent of $x$.
In this basis the two spin sectors have effective gaps
\begin{equation}
 D_\lambda(x)=\psi(x)+\lambda q\,a(x),\qquad
 q=|Q\hat{\bm k}|,\qquad \lambda=\pm1.
\end{equation}
We choose $\psi(x)$ to be real and nonnegative and set
$a(x)=|a(x)|e^{\ii\Phi}$. The sign of the triplet
contribution is equivalent to a shift of the relative
phase by $\pi$ in one of the two sectors,
\begin{equation}
 \phi_+=\Phi,\qquad \phi_-=\Phi+\pi .
\end{equation}
Increasing $\Phi$ by $\pi$ interchanges the sectors and
leaves their combined thermodynamic potential unchanged.
This argument applies to both profiles considered below.

For excitation energies and gaps small compared with the
Fermi energy, we factor the rapidly oscillating plane wave
at the Fermi momentum out of the BdG wave function.
Neglecting second derivatives of the remaining envelope
gives the Andreev Hamiltonian~\cite{Andreev1964}
\begin{equation}
 H_{A,\lambda}=-\ii\hbar v_x\tau_3\partial_x
       +\operatorname{Re}D_\lambda\tau_1
       -\operatorname{Im}D_\lambda\tau_2,
 \qquad v_x=v_F\hat k_x ,
 \label{eq:andreev}
\end{equation}
where the $\tau_i$ are Pauli matrices in Nambu space.

\subsection{Sharp transition between the condensates}
\label{app:sharp}

We first take the width of the transition region to be
negligible compared with the Andreev coherence lengths
on either side. The step occurs in the pairing field,
while the normal Hamiltonian remains uniform. We write
\begin{equation}
 D_\lambda(x)=
 \begin{cases}
 \Delta_S,&x<0,\\
 d\,e^{\ii\phi_\lambda},&x>0,
 \end{cases}
 \qquad d=q\Delta_P ,
\end{equation}
where $\Delta_S$ and $\Delta_P$ are the bulk magnitudes
of $\psi$ and $a$, respectively.

To determine the phase dependence of the spectrum, we
match the decaying solutions of the Andreev equation at
$x=0$. For $v_x>0$ and $\omega_n>0$ define
\begin{align}
 \Omega_{S,n}&=\sqrt{\omega_n^2+\Delta_S^2},&
 \Omega_{P,n}&=\sqrt{\omega_n^2+d^2},\nonumber\\
 \gamma_S&=\frac{\Delta_S}{\omega_n+\Omega_{S,n}},&
 \gamma_P&=\frac{d}{\omega_n+\Omega_{P,n}} .
\end{align}
At energy $\ii\omega_n$ the two decaying solutions are
proportional to
\begin{align}
 \Psi_L(x)&=
 \begin{pmatrix}-\ii\gamma_S\\1\end{pmatrix}
 e^{\Omega_{S,n}x/(\hbar v_x)},\qquad x<0,\nonumber\\
 \Psi_R(x)&=
 \begin{pmatrix}1\\-\ii\gamma_P e^{-\ii\phi_\lambda}\end{pmatrix}
 e^{-\Omega_{P,n}x/(\hbar v_x)},\qquad x>0.
\end{align}
Continuity at $x=0$ gives the matching factor
$1+\gamma_S\gamma_P e^{-\ii\phi_\lambda}$.
The reversed trajectory gives its complex conjugate
when the spin sectors are labelled by their eigenvalues
along each trajectory. Multiplying the two factors gives
\begin{equation}
 1+2\gamma_S\gamma_P\cos\phi_\lambda+\gamma_S^2\gamma_P^2
 =\frac{2\gamma_S\gamma_P}{\Delta_S d}
 [\omega_n^2+\Omega_{S,n}\Omega_{P,n}
 +\Delta_S d\cos\phi_\lambda].
 \label{eq:andmatch}
\end{equation}
Dropping the phase-independent prefactor, we obtain the
spectral determinant
\begin{equation}
 Z_\lambda(\omega_n,\Phi)=C_n+\lambda\Delta_S d\cos\Phi,
 \qquad C_n=\omega_n^2+\Omega_{S,n}\Omega_{P,n}.
 \label{eq:stepdet}
\end{equation}
Analytic continuation $\ii\omega_n\to E+\ii0^+$ gives the
condition for a bound state with $|E|<\min(\Delta_S,d)$,
\begin{equation}
 -E^2+\sqrt{\Delta_S^2-E^2}\sqrt{d^2-E^2}
       +\Delta_S d\cos\phi_\lambda=0 .
 \label{eq:unequalABS}
\end{equation}

For unequal gaps the continuum can also contribute to the
phase response. We retain both contributions by evaluating
the thermodynamic potential directly at Matsubara frequencies.
The positive and negative frequencies give equal contributions,
cancelling the factor $1/2$ associated with Nambu doubling.
Since $Z_+Z_-=C_n^2-\Delta_S^2d^2\cos^2\Phi$, we find,
with $r_n=\Delta_S d/C_n$,
\begin{align}
 \Omega(\Phi)-\Omega(\pi/2)
 &=-T\sum_{\omega_n>0}\ln(1-r_n^2\cos^2\Phi),
 \label{eq:sharpOmega}\\
 {\cal I}_{\rm imp}(\Phi)&=-\frac{2T}{\hbar}\sum_{\omega_n>0}
 \frac{r_n^2\sin(2\Phi)}{1-r_n^2\cos^2\Phi}.
 \label{eq:sharpI}
\end{align}
The thermodynamic potential has minima at $\Phi=\pm\pi/2$
modulo $2\pi$, as in the weak-tunnelling model.

For equal trajectory gaps \(\Delta_S=d=\Delta\), the
positive Andreev energies are
\begin{equation}
 E_+=\Delta|\cos(\Phi/2)|,\qquad
 E_-=\Delta|\sin(\Phi/2)|.
 \label{eq:abs}
\end{equation}
Each sector has the spectrum of a perfectly transmitting short
contact~\cite{Beenakker1991}, with a relative shift of $\pi$ between
the sectors. Their thermodynamic potential is
\(-T\sum_{\lambda}\ln[2\cosh(E_\lambda/2T)]\).
The same result follows from Eq.~\eqref{eq:sharpOmega}
using the Matsubara product for the hyperbolic cosine,
up to phase-independent terms. At zero temperature and
\(0<\Phi<\pi\) one obtains
\begin{equation}
 I_{SP}(\Phi)=\frac{\Delta}{2\hbar}
 \left[\sin\frac{\Phi}{2}-\cos\frac{\Phi}{2}\right].
\end{equation}
Here $I_{SP}$ denotes ${\cal I}_{\rm imp}$ for the
singlet--triplet contact. Its limiting magnitude as $\Phi$
approaches either endpoint is $\Delta/(2\hbar)$, half the
maximum magnitude for a perfectly transmitting singlet--singlet
contact with the same gaps. At $T=0.1\Delta$ the respective
maxima are $0.286\Delta/\hbar$ and $0.885\Delta/\hbar$.

The relative weights of the allowed harmonics follow from
the zero-temperature thermodynamic potential,
\begin{equation}
 \Omega_{SP}(\Phi)=-\frac{\Delta}{2}
    (|\cos(\Phi/2)|+|\sin(\Phi/2)|).
\end{equation}
Its Fourier expansion and the resulting current are
\begin{align}
 \Omega_{SP}(\Phi)&=-\frac{2\Delta}{\pi}
    +\frac{4\Delta}{\pi}\sum_{m=1}^{\infty}
       \frac{\cos(2m\Phi)}{16m^2-1},\\
 I_{SP}(\Phi)&=-\frac{16\Delta}{\pi\hbar}
       \sum_{m=1}^{\infty}\frac{m\sin(2m\Phi)}{16m^2-1}.
 \label{eq:fourierballistic}
\end{align}
The coefficients follow by integrating on \(0<\Phi<\pi\).
This is the expansion \eqref{eq:CPR} with
\(I^{(2m)}=-16m\Delta/[\pi\hbar(16m^2-1)]\). The leading harmonic
has magnitude \(16\Delta/(15\pi\hbar)\), of order \(\Delta/\hbar\),
and the coefficients decrease only as \(1/m\).
This slow decrease reflects the discontinuities of the
zero-temperature current at the level crossings. At each
crossing the Fourier series gives the mean of the two
one-sided limits. Thermal occupation of the levels
smooths these discontinuities at finite temperature.

There is nevertheless thermal suppression of the phase
response for small prescribed gaps even at perfect
transmission. For \(\Delta_S,d\ll\pi T\),
\(r_n=\Delta_S d/(2\omega_n^2)+\cdots\). Expanding
Eq.~\eqref{eq:sharpOmega} gives
\begin{equation}
 \Omega_{SP}(\Phi)=\text{const.}
       +\frac{\Delta_S^2 d^2}{768T^3}\cos2\Phi+
       O(\Delta_i^6/T^5).
 \label{eq:thermalC}
\end{equation}
Here \(\sum_{n\ge0}\omega_n^{-4}=1/(96T^4)\).
For the corresponding two-singlet transparent trajectory
both spin sectors have the same phase, and the leading
term is \(-\Delta_S d\cos\Phi/(8T)\), using
\(\sum_{n\ge0}\omega_n^{-2}=1/(8T^2)\).
The maximum magnitudes of the prescribed phase responses, denoted by $I_c$, and their ratio are, to leading order,
\begin{equation}
 I_{c,SP}\simeq\frac{\Delta_S^2d^2}{192\hbar T^3},
 \quad I_{c,SS}\simeq\frac{\Delta_S d}{4\hbar T},
 \quad \frac{I_{c,SP}}{I_{c,SS}}\simeq\frac{\Delta_S d}{48T^2}.
 \label{eq:thermalratio}
\end{equation}
The suppression in
Eq.~\eqref{eq:thermalratio} is controlled by the gap
magnitudes relative to $T$, while that in
Eq.~\eqref{eq:weakratio} is controlled by the tunnelling
amplitude relative to the gap.

To account for the anisotropy of the uniaxial nematic
state, we average the response over transverse channels
at fixed $\Phi$. For a spherical Fermi surface the
transverse momentum measure gives
\begin{equation}
 \avg{{\cal I}_{\rm imp}}_{\rm ch}=
 \int_0^1 2\mu\,\dd\mu\int_0^{2\pi}\frac{\dd\chi}{2\pi}
 {\cal I}_{\rm imp}(\Phi;\mu,\chi),
 \label{eq:angular}
\end{equation}
where $\mu=|\hat k_x|$ and $\chi$ is the azimuthal angle
measured from the projection of the nematic axis onto
the interface. On the incident hemisphere,
\begin{equation}
 \hat{\bm k}\cdot\bm u=\mu\cos\vartheta+
 \sqrt{1-\mu^2}\cos\chi\sin\vartheta,\qquad
 q^2=\frac{1+3(\hat{\bm k}\cdot\bm u)^2}{2}.
\end{equation}
There are $k_F^2/(4\pi)$ transverse orbitals per unit
area, with both spin sectors already included in
Eq.~\eqref{eq:sharpI}. Table~\ref{tab:sharp} shows that
the maximum of the averaged response is largest for a
nematic axis normal to the interface. In this orientation
the largest gaps occur on the trajectories with the
greatest weight in the angular average.

\begin{table}[htbp]
\centering
\caption{Maximum magnitude of the channel-averaged response
in units of $\Delta_S/\hbar$ at $T=0.1\Delta_S$ for three
orientations of the nematic axis relative to the interface normal.}
\label{tab:sharp}
\begin{tabular}{c rrr}\toprule
\(\Delta_P/\Delta_S\)&\(0^\circ\)&\(45^\circ\)&\(90^\circ\)\\\midrule
0.5&0.162&0.145&0.131\\
1.0&0.304&0.282&0.263\\
2.0&0.460&0.438&0.419\\\bottomrule
\end{tabular}
\end{table}

\subsection{Continuous transition between the condensates}
\label{app:smooth}

To isolate the effect of the width $w$, we now keep the
two asymptotic gap magnitudes equal along a given trajectory,
$\Delta_S=d=\Delta$, and interpolate smoothly between them,
\begin{equation}
 D_\lambda(x)=\Delta[1-f(x)+f(x)e^{\ii\phi_\lambda}],
 \qquad f(x)=\frac{1+\tanh(x/w)}{2}.
\end{equation}
The singlet and triplet contributions coexist near $x=0$.
Removing the constant phase $\phi_\lambda/2$ in each sector
brings the gap to the form $c+\ii m\tanh(x/w)$, where
$c=\Delta\cos(\phi_\lambda/2)$ and
$m=\Delta\sin(\phi_\lambda/2)$. Suppressing the sector
index temporarily, we obtain
\begin{align}
 H_A&=-\ii\hbar v_x\tau_3\partial_x+c\tau_1-m\tanh(x/w)\tau_2,\\
 H_A^2&=-\hbar^2v_x^2\partial_x^2+\Delta^2+
 \left[\frac{\hbar v_x m}{w}\tau_1-m^2\right]\operatorname{sech}^2(x/w).
 \label{eq:and2}
\end{align}
The only Nambu matrix in $H_A^2$ is $\tau_1$. In its eigenbasis the operator
$\omega_n^2+H_A^2$ reduces to two scalar P\"oschl--Teller
operators. Introducing the dimensionless quantities
\begin{equation}
 y=\frac{x}{w},\qquad
 k=\frac{w\sqrt{\omega_n^2+\Delta^2}}{\hbar|v_x|},
 \qquad \ell_0=\frac{w|m|}{\hbar|v_x|},
\end{equation}
and dividing by $(\hbar|v_x|/w)^2$, we find
\begin{equation}
 {\cal L}_\ell=-\partial_y^2+k^2-
 \ell(\ell+1)\operatorname{sech}^2 y,
 \qquad \ell=\ell_0,\ \ell_0-1 .
\end{equation}
Changing the sign of $v_xm$ interchanges these two
operators and leaves their product unchanged.

We evaluate the determinant of each operator relative to
the free operator $-\partial_y^2+k^2$. With
$z=(1-\tanh y)/2$, the solution of \({\cal L}_\ell u=0\)
that approaches $e^{-ky}$ as $y\to+\infty$ is
\begin{equation}
 u_+(y)=e^{-ky}\,{}_2F_1(-\ell,\ell+1;k+1;z).
 \label{eq:ptsol}
\end{equation}
As $y\to-\infty$, the coefficient of the growing
exponential $e^{-ky}$ is obtained by setting $z=1$
in the hypergeometric function. This coefficient equals
the ratio of the Wronskians of the left- and right-decaying
solutions with and without the potential, and hence the
relative determinant,
\begin{equation}
 R(k,\ell)={}_2F_1(-\ell,\ell+1;k+1;1)
 =\frac{\Gamma(k)\Gamma(k+1)}
 {\Gamma(k-\ell)\Gamma(k+\ell+1)}.
 \label{eq:gamma}
\end{equation}
At positive Matsubara frequencies $k>\ell_0$, so that
all gamma-function arguments are positive.

Restoring the spin index, we obtain
\begin{equation}
 {\cal Z}_\lambda(\Phi)=
 R(k,\ell_{0,\lambda})R(k,\ell_{0,\lambda}-1),\qquad
 \ell_{0,\lambda}=\frac{w}{\xi_A}
 \left|\sin\frac{\phi_\lambda}{2}\right|,
 \qquad \xi_A=\frac{\hbar|v_x|}{\Delta}.
\end{equation}
Pairing the positive and negative Matsubara frequencies
gives $\det(\omega_n^2+H_A^2)$ for each direction, and
the two directions cancel the Nambu factor $1/2$.
The thermodynamic potential per transverse channel is
\begin{equation}
 \Omega(\Phi)-\Omega(\pi/2)=-T\sum_{\omega_n>0}
 \ln\frac{\mathcal Z_+(\Phi)\mathcal Z_-(\Phi)}
 {\mathcal Z_+(\pi/2)\mathcal Z_-(\pi/2)}.
 \label{eq:smooth}
\end{equation}
For $\ell_{0,\lambda}>0$ the lowest bound state of
$H_A^2$ has energy squared $c^2$ and an envelope
proportional to $\operatorname{sech}^{\ell_{0,\lambda}}(x/w)$.
Its energy magnitude is thus independent of $w$.
Equation~\eqref{eq:smooth} also accounts for additional
bound states and the continuum, both of which can affect
the width dependence of the response.

The connection with the sharp transition follows by
taking $w\to0$ at fixed $\ell_0/k$. Using
$\Gamma(z)\simeq1/z$ for small $z$, we obtain
\begin{equation}
 R(k,\ell_0)\to1-\ell_0/k,\qquad
 R(k,\ell_0-1)\to1+\ell_0/k .
\end{equation}
Consequently,
\begin{equation}
 {\cal Z}_\lambda\to
 1-\frac{\ell_{0,\lambda}^2}{k^2}
 =\frac{\omega_n^2+\Delta^2\cos^2(\phi_\lambda/2)}
 {\omega_n^2+\Delta^2}
 =\frac{Z_\lambda}{2(\omega_n^2+\Delta^2)} .
\end{equation}
The phase-independent denominator cancels in
Eq.~\eqref{eq:smooth}, yielding Eq.~\eqref{eq:sharpOmega}
for equal gaps.

For finite $w$ we differentiate Eq.~\eqref{eq:smooth}
using the digamma function $\Psi(z)=\dd\ln\Gamma(z)/\dd z$,
\begin{equation}
 \partial_\ell\ln R(k,\ell)=\Psi(k-\ell)-\Psi(k+\ell+1).
 \label{eq:ptder}
\end{equation}
Since $k$ is independent of $\Phi$, the response is
\begin{equation}
 {\cal I}_{\rm imp}(\Phi)=-\frac{2T}{\hbar}
 \sum_{\omega_n>0}\sum_{\lambda=\pm1}
 \frac{\partial\ell_{0,\lambda}}{\partial\Phi}
 \left.\frac{\partial}{\partial\ell}
 \ln[R(k,\ell)R(k,\ell-1)]\right|_{\ell=\ell_{0,\lambda}} .
 \label{eq:smoothresponse}
\end{equation}
For $0<\Phi<\pi$ the derivatives are
$(w/2\xi_A)\cos(\Phi/2)$ and $-(w/2\xi_A)\sin(\Phi/2)$
for the $+$ and $-$ sectors, respectively.

\begin{table}[htbp]
\centering
\caption{Maximum phase response and difference in the
thermodynamic potential per transverse channel at
$T=0.1\Delta$. The first row gives the sharp-interface limit.}
\label{tab:smooth}
\begin{tabular}{rrr}\toprule
$w/\xi_A$ & $\hbar\max_\Phi|{\cal I}_{\rm imp}|/\Delta$
& $[\Omega(0)-\Omega(\pi/2)]/\Delta$\\\midrule
0&0.2861&0.1380\\
0.1&0.2861&0.1380\\
0.25&0.2867&0.1383\\
0.5&0.2900&0.1402\\
1&0.3048&0.1486\\
2&0.3574&0.1776\\
4&0.5097&0.2574\\\bottomrule
\end{tabular}
\end{table}

Table~\ref{tab:smooth} shows that the response changes
little for $w\ll\xi_A$ and increases appreciably for
$w\gtrsim\xi_A$. Increasing $w$ enlarges the region in
which the two condensates coexist. A change in $\Phi$
then changes the coupling energy throughout a larger
volume. For a broad prescribed profile this energy
grows in proportion to the width of the overlap region.

The smooth profile illustrates why the derivative of the
thermodynamic potential requires particular care at a
continuous interface. Varying $\Phi$ in the prescribed
profile changes the relative phase at every point in the
overlap region. In a self-consistent stationary solution,
the first variation of the thermodynamic potential with
respect to the interior fields vanishes. Only the boundary
term survives, and its coefficient determines the conserved
neutron current through Eq.~\eqref{eq:JosephsonGL}.
The increase in the response with $w$ in
Table~\ref{tab:smooth} therefore measures the phase
dependence of the energy of the imposed profile. Whether
a wider interface can sustain a larger stationary current
depends on how the amplitudes and phases adjust to the
flow.

\section{Self-consistent quasiclassical theory beyond the GL regime}
\label{app:qc}

The GL expansion used in the main text is restricted to
temperatures near the critical temperatures of the two condensates.
At lower temperatures the gaps can become comparable to or larger
than $T$, and the expansion in powers of the gaps is no longer
justified. The quasiclassical approximation remains applicable
provided the gaps and $T$ are small compared with the Fermi energy
and the pairing fields vary slowly on the scale of $k_F^{-1}$.
It allows us to retain the full dependence of the propagators
on the gaps and their spatial profiles.

Our aim is to formulate the microscopic equations that determine
the neutron current for a given phase difference between the two
bulk regions. In Appendix~\ref{sec:rigid} we prescribed the pairing
fields to isolate the effect of the quasiparticle spectrum on the
phase response. Here we determine both fields from the anomalous
propagators. We show how this self-consistency ensures conservation
of the neutron current and how the GL current follows near the
critical temperatures.

\subsection{Quasiclassical transport equations}

We retain the spin-independent normal Hamiltonian, the fixed real
tensor $Q$ and the spherical Fermi surface of the interface model.
We take $v_F$ and the density of states per spin $N(0)$ to be
constant across the interface. The spatial dependence of the
pairing interactions enters through the local critical temperatures
$T_{c,S}(x)$ and $T_{c,P}(x)$.

For a neutron moving in the direction $\hat{\bm k}$, the spin
operator $\bm\sigma\cdot Q\hat{\bm k}$ has eigenvalues $\lambda q$.
In its eigenbasis the two effective gaps are
\begin{equation}
 D_\lambda(x,\hat{\bm k})=\psi(x)+\lambda q\,a(x),
 \qquad q=|Q\hat{\bm k}|,\qquad \lambda=\pm1 .
 \label{eq:qcsectors}
\end{equation}
Both $\psi$ and $a$ are complex functions of $x$. In particular,
their relative phase can vary throughout the overlap region.

Integrating the microscopic Green function over the single-particle
energy relative to the Fermi surface at fixed $\hat{\bm k}$ gives
a quasiclassical propagator for each spin sector. We use the
normalization
\begin{equation}
 \check g_\lambda=
 \begin{pmatrix}
 g_\lambda&\ii f_\lambda\\
 -\ii\bar f_\lambda&-g_\lambda
 \end{pmatrix},
 \qquad
 \check g_\lambda^2=\one,\qquad
 g_\lambda^2+f_\lambda\bar f_\lambda=1 ,
 \label{eq:qcnorm}
\end{equation}
where the unit matrix acts in Nambu space. The functions
$g_\lambda$, $f_\lambda$ and $\bar f_\lambda$ depend on $x$,
$\hat{\bm k}$ and the Matsubara frequency $\omega_n$.
The Eilenberger equation~\cite{Eilenberger1968} reads
\begin{equation}
 \hbar v_x\partial_x\check g_\lambda+
 [\check A_\lambda,\check g_\lambda]=0,\qquad
 \check A_\lambda=
 \begin{pmatrix}
 \omega_n&\ii D_\lambda\\
 -\ii D_\lambda^*&-\omega_n
 \end{pmatrix},
 \qquad v_x=v_F\hat k_x .
 \label{eq:qctransport}
\end{equation}
The two off-diagonal components determine the anomalous
propagators along the trajectory,
\begin{align}
 (\hbar v_x\partial_x+2\omega_n)f_\lambda
 &=2D_\lambda g_\lambda,\nonumber\\
 (-\hbar v_x\partial_x+2\omega_n)\bar f_\lambda
 &=2D_\lambda^*g_\lambda .
 \label{eq:qcanomalous}
\end{align}
The diagonal component relates the spatial variation of the
normal propagator to the pairing field,
\begin{equation}
 \hbar v_x\partial_x g_\lambda
 =D_\lambda^*f_\lambda-D_\lambda\bar f_\lambda .
 \label{eq:wardlocal}
\end{equation}
We use this equation below to establish current conservation.

\subsection{Boundary conditions in the presence of superflow}

A stationary current across the interface requires superflow
in both bulk regions. To specify the corresponding boundary
conditions, it is convenient to introduce two Riccati amplitudes
$\gamma_\lambda$ and $\bar\gamma_\lambda$~\cite{Eschrig2000}.
The representation
\begin{equation}
 \check g_\lambda=
 \frac{1}{1+\gamma_\lambda\bar\gamma_\lambda}
 \begin{pmatrix}
 1-\gamma_\lambda\bar\gamma_\lambda&2\ii\gamma_\lambda\\
 -2\ii\bar\gamma_\lambda&-1+\gamma_\lambda\bar\gamma_\lambda
 \end{pmatrix}
\end{equation}
satisfies Eq.~\eqref{eq:qcnorm} identically. Substitution into
Eq.~\eqref{eq:qctransport} yields
\begin{align}
 \hbar v_x\partial_x\gamma_\lambda
 &=D_\lambda-2\omega_n\gamma_\lambda
   -D_\lambda^*\gamma_\lambda^2,\nonumber\\
 -\hbar v_x\partial_x\bar\gamma_\lambda
 &=D_\lambda^*-2\omega_n\bar\gamma_\lambda
   -D_\lambda\bar\gamma_\lambda^2 .
 \label{eq:qcriccati}
\end{align}
For $\omega_n>0$ the stable direction of integration for
$\gamma_\lambda$ is along the Fermi velocity and that for
$\bar\gamma_\lambda$ is opposite to it. Thus for $v_x>0$
we specify $\gamma_\lambda$ in the singlet bulk on the left
and $\bar\gamma_\lambda$ in the triplet bulk on the right.
For $v_x<0$ the two starting points are interchanged.

Far from the interface the magnitude of the surviving condensate
is uniform and its phase gradient $k_\theta$ is constant.
Writing
\begin{equation}
 D_\lambda=D_{\lambda,0}e^{\ii k_\theta x},\qquad
 \gamma_\lambda=e^{\ii k_\theta x}\tilde\gamma_\lambda,\qquad
 \bar\gamma_\lambda=e^{-\ii k_\theta x}
 \tilde{\bar\gamma}_\lambda ,
\end{equation}
we obtain two algebraic equations for the constant amplitudes.
In both equations the phase gradient shifts the Matsubara
frequency to
\begin{equation}
 \tilde\omega_n=\omega_n+\frac{\ii\hbar v_x k_\theta}{2}.
\end{equation}
The solutions continuous at $D_{\lambda,0}=0$ for $\omega_n>0$
are
\begin{equation}
 \tilde\gamma_\lambda=
 \frac{D_{\lambda,0}}{\tilde\omega_n+\mathcal E_{\lambda n}},
 \qquad
 \tilde{\bar\gamma}_\lambda=
 \frac{D_{\lambda,0}^*}{\tilde\omega_n+\mathcal E_{\lambda n}},
 \qquad
 \mathcal E_{\lambda n}=
 \sqrt{\tilde\omega_n^2+|D_{\lambda,0}|^2}.
 \label{eq:qcflow}
\end{equation}
We choose the square root with positive real part.
The bulk propagators are therefore
\begin{equation}
 g_\lambda=\frac{\tilde\omega_n}{\mathcal E_{\lambda n}},
 \qquad f_\lambda=\frac{D_\lambda}{\mathcal E_{\lambda n}},
 \qquad \bar f_\lambda=\frac{D_\lambda^*}{\mathcal E_{\lambda n}} .
 \label{eq:qcbulk}
\end{equation}
The bulk gaps and phase gradients on the two sides must be
chosen to satisfy their respective bulk gap equations and
to carry the same neutron current. In general the two phase
gradients differ.

\subsection{Gap equations and neutron current}

The two spin sectors propagate independently for given $\psi$
and $a$, but both contribute to each gap equation. Projecting
the anomalous propagator onto the singlet and triplet vertices
gives
\begin{equation}
 f_S=\frac{f_++f_-}{2},\qquad
 f_P=q\,\frac{f_+-f_-}{2}.
 \label{eq:qcproj}
\end{equation}
The factor $q$ in the second expression comes from the
triplet vertex. We also introduce the spin average
$g_{\rm av}=(g_++g_-)/2$.

To reduce the Matsubara sums to positive frequencies, we
first examine how the propagators transform under reversal
of the direction of motion. Since $q$ is even in $\hat{\bm k}$,
$D_\lambda$ is unchanged at fixed $\lambda$ under this reversal.
The spin operator itself changes sign, so that the spin state
labelled $\lambda$ at $-\hat{\bm k}$ is the one labelled
$-\lambda$ at $\hat{\bm k}$. Suppressing the common coordinate
$x$, we find from Eqs.~\eqref{eq:qcanomalous}
and \eqref{eq:wardlocal} and the bulk boundary conditions
\begin{align}
 f_\lambda(-\hat{\bm k},-\omega_n)
 &=f_\lambda(\hat{\bm k},\omega_n),\nonumber\\
 \bar f_\lambda(-\hat{\bm k},-\omega_n)
 &=\bar f_\lambda(\hat{\bm k},\omega_n),\nonumber\\
 g_\lambda(-\hat{\bm k},-\omega_n)
 &=-g_\lambda(\hat{\bm k},\omega_n).
 \label{eq:qcsym1}
\end{align}
Since $v_x$ changes sign under reversal of $\hat{\bm k}$,
the angular averages $\avg{f_S}$, $\avg{f_P}$ and
$\avg{v_xg_{\rm av}}$ are all even in $\omega_n$.
This property of the averages is sufficient to restrict
the sums to positive frequencies. The anomalous propagators
on an individual trajectory need not be even in frequency.

Complex conjugation of the transport equations at fixed
direction gives
\begin{align}
 \bar f_\lambda(\hat{\bm k},-\omega_n)
 &=f_\lambda^*(\hat{\bm k},\omega_n),\nonumber\\
 g_\lambda(\hat{\bm k},-\omega_n)
 &=-g_\lambda^*(\hat{\bm k},\omega_n).
 \label{eq:qcsym2}
\end{align}
Combining Eqs.~\eqref{eq:qcsym1} and \eqref{eq:qcsym2},
we obtain at the same positive frequency
\begin{align}
 \bar f_\lambda(-\hat{\bm k},\omega_n)
 &=f_\lambda^*(\hat{\bm k},\omega_n),\nonumber\\
 g_\lambda(-\hat{\bm k},\omega_n)
 &=g_\lambda^*(\hat{\bm k},\omega_n).
 \label{eq:qcsym3}
\end{align}
Thus the real part of $g_\lambda$ is even in the direction
of motion and drops out of the angular average weighted by
$v_x$. Only its imaginary part contributes to the current.

For large positive $\omega_n$, Eq.~\eqref{eq:qcanomalous}
gives $f_\lambda\simeq D_\lambda/\omega_n$. It follows from
Eq.~\eqref{eq:qcproj} and $\avg{q^2}=1$ that the leading
terms in $\avg{f_S}$ and $\avg{f_P}$ are $\psi/\omega_n$
and $a/\omega_n$, respectively. Subtracting these terms
and eliminating the coupling constants in favour of the
local critical temperatures gives the convergent gap equations
\begin{equation}
 \begin{aligned}
 \psi(x)\ln\frac{T}{T_{c,S}(x)}
 &=2\pi T\sum_{\omega_n>0}
 \left[\avg{f_S}-\frac{\psi(x)}{\omega_n}\right],\\
 a(x)\ln\frac{T}{T_{c,P}(x)}
 &=2\pi T\sum_{\omega_n>0}
 \left[\avg{f_P}-\frac{a(x)}{\omega_n}\right].
 \end{aligned}
 \label{eq:qcgaps}
\end{equation}
With $N(0)$ defined per spin, the neutron-number current
density normal to the interface is
\begin{equation}
 j_n(x)=4\pi N(0)T\sum_{\omega_n>0}
 \avg{v_x\operatorname{Im}g_{\rm av}} .
 \label{eq:qcj}
\end{equation}

\subsection{Current conservation and the GL limit}

We can now show explicitly how the gap equations ensure
that the current is the same at every point across the
interface. By Eq.~\eqref{eq:qcsym3} and the evenness of
$D_\lambda$ in $\hat{\bm k}$,
$\avg{D_\lambda\bar f_\lambda}=
\avg{D_\lambda^*f_\lambda}^*$. Averaging the diagonal
transport equation~\eqref{eq:wardlocal} over directions
therefore gives
\begin{equation}
 \hbar\partial_x\avg{v_x\operatorname{Im}g_\lambda}
 =2\operatorname{Im}\avg{D_\lambda^*f_\lambda}.
\end{equation}
Using Eqs.~\eqref{eq:qcsectors} and \eqref{eq:qcproj}
to perform the spin average, we find
\begin{equation}
 \frac12\sum_{\lambda=\pm1}\avg{D_\lambda^*f_\lambda}
 =\psi^*\avg{f_S}+a^*\avg{f_P}.
\end{equation}
The spatial derivative of Eq.~\eqref{eq:qcj} thus becomes
\begin{equation}
 \hbar\,\partial_xj_n=8\pi N(0)T\sum_{\omega_n>0}
 \operatorname{Im}\left[\psi^*\avg{f_S}+a^*\avg{f_P}\right].
 \label{eq:qcdiv}
\end{equation}
Multiplying the two gap equations~\eqref{eq:qcgaps} by
$\psi^*$ and $a^*$, respectively, makes their left-hand
sides and subtraction terms real. Taking the imaginary
parts shows that each of the two frequency sums in
Eq.~\eqref{eq:qcdiv} vanishes separately. Hence
$\partial_xj_n=0$. For prescribed gaps these cancellations
are not guaranteed.

To make contact with the GL theory, we expand the propagators
for small gaps and slowly varying fields. For positive
frequencies $g_\lambda$ approaches unity in the normal state.
Iterating Eq.~\eqref{eq:qcanomalous} to first order in
the spatial derivatives and linear order in the gaps gives
\begin{align}
 f_\lambda&\simeq\frac{D_\lambda}{\omega_n}
 -\frac{\hbar v_x}{2\omega_n^2}\partial_xD_\lambda,
 \nonumber\\
 \bar f_\lambda&\simeq\frac{D_\lambda^*}{\omega_n}
 +\frac{\hbar v_x}{2\omega_n^2}\partial_xD_\lambda^* .
\end{align}
Using $g_\lambda\simeq1-f_\lambda\bar f_\lambda/2$
from Eq.~\eqref{eq:qcnorm}, we obtain
\begin{equation}
 \operatorname{Im}g_\lambda\simeq
 \frac{\hbar v_x}{2\omega_n^3}
 \operatorname{Im}(D_\lambda^*\partial_xD_\lambda).
\end{equation}
The terms linear in $\lambda$ cancel in the spin average.
With $\beta=\pi N(0)T\sum_{\omega_n>0}\omega_n^{-3}$
from Eq.~\eqref{eq:beta}, the current to leading order is
\begin{align}
 j_n&=2\beta\hbar\left[
 \avg{v_x^2}\operatorname{Im}(\psi^*\psi')
 +\avg{v_x^2q^2}\operatorname{Im}(a^*a')\right]\nonumber\\
 &=\frac{4}{\hbar}\left[
 K_S|\psi|^2\theta_S'+K_P|a|^2\theta_P'\right],
 \label{eq:qccheck}
\end{align}
where the primes denote derivatives with respect to $x$
and we have used Eq.~\eqref{eq:grad}. In particular, the
angular weight $q^2$ in the triplet contribution reproduces
the dependence of $K_P$ on the orientation of the nematic axis.

The quasiclassical equations thus give a conserved neutron
current throughout the overlap region and recover the GL
current of both condensates near the critical temperatures.
The interchange of the two spin sectors under $a\to-a$
also persists in the self-consistent equations. Under this
transformation $f_S$ and $g_{\rm av}$ remain unchanged,
whereas $f_P$ changes sign together with $a$. Consequently,
the equilibrium current remains $\pi$ periodic in the
imposed phase difference beyond the GL regime, under the
same assumptions on spin propagation and $Q$.
Determining the magnitude of the current at low temperatures
requires a numerical solution of the coupled transport and
gap equations with the bulk flow conditions derived above.
We leave this calculation for future work.

%\reftitle{References}
%\externalbibliography{yes}
%\bibliography{references}

\begin{thebibliography}{-------}
\providecommand{\natexlab}[1]{#1}

\bibitem[{Sedrakian} and {Clark}(2019)]{Sedrakian2019}
{Sedrakian}, A.; {Clark}, J.W.
\newblock {Superfluidity in nuclear systems and neutron stars}.
\newblock {\em European Physical Journal A} {\bf 2019}, {\em 55},~167.
\newblock
  doi:{\changeurlcolor{black}\href{https://doi.org/10.1140/epja/i2019-12863-6}{\detokenize{10.1140/epja/i2019-12863-6}}}.

\bibitem[{Haskell} and {Sedrakian}(2018)]{Haskell2018}
{Haskell}, B.; {Sedrakian}, A.
\newblock {Superfluidity and Superconductivity in Neutron Stars}.
\newblock  Astrophysics and Space Science Library; {Rezzolla}, L.;
  {Pizzochero}, P.; {Jones}, D.I.; {Rea}, N.; {Vida{\~n}a}, I., Eds.,  2018,
  Vol. 457, p. 401.
\newblock
  doi:{\changeurlcolor{black}\href{https://doi.org/10.1007/978-3-319-97616-7_8}{\detokenize{10.1007/978-3-319-97616-7_8}}}.

\bibitem[Link and Sedrakian(2026)]{Link2026}
Link, B.; Sedrakian, A.
\newblock {Superfluidity and Vortex Dynamics in Neutron Stars},  2026,
  \href{http://xxx.lanl.gov/abs/2609.01022}{{\normalfont [2609.01022]}}.
\newblock
  doi:{\changeurlcolor{black}\href{https://doi.org/10.48550/arXiv.2609.01022}{\detokenize{10.48550/arXiv.2609.01022}}}.

\bibitem[Sedrakian and Rau(2025)]{Sedrakian2025}
Sedrakian, A.; Rau, P.B.
\newblock Josephson currents in neutron stars.
\newblock {\em Physical Review D} {\bf 2025}, {\em 111},~023044.
\newblock
  doi:{\changeurlcolor{black}\href{https://doi.org/10.1103/physrevd.111.023044}{\detokenize{10.1103/physrevd.111.023044}}}.

\bibitem[{Allard} and {Chamel}(2021)]{Allard2021}
{Allard}, V.; {Chamel}, N.
\newblock {$^{1}$S$_{0}$ Pairing Gaps, Chemical Potentials and Entrainment
  Matrix in Superfluid Neutron-Star Cores for the Brussels{\textendash}Montreal
  Functionals}.
\newblock {\em Universe} {\bf 2021}, {\em 7},~470.
\newblock
  doi:{\changeurlcolor{black}\href{https://doi.org/10.3390/universe7120470}{\detokenize{10.3390/universe7120470}}}.

\bibitem[Andreev and Bashkin(1976)]{Andreev1976}
Andreev, A.F.; Bashkin, E.P.
\newblock Three-velocity hydrodynamics of superfluid solutions.
\newblock {\em Soviet Physics JETP} {\bf 1976}, {\em 42},~164--167.
\newblock [Zh. Eksp. Teor. Fiz. \textbf{69}, 319 (1975)].

\bibitem[Hasegawa(1998)]{Hasegawa1998}
Hasegawa, Y.
\newblock Josephson Current between Triplet and Singlet Superconductors.
\newblock {\em Journal of the Physical Society of Japan} {\bf 1998}, {\em
  67},~3699--3702.
\newblock
  doi:{\changeurlcolor{black}\href{https://doi.org/10.1143/jpsj.67.3699}{\detokenize{10.1143/jpsj.67.3699}}}.

\bibitem[Asano \em{et~al.}(2003)Asano, Tanaka, Sigrist, and
  Kashiwaya]{Asano2003}
Asano, Y.; Tanaka, Y.; Sigrist, M.; Kashiwaya, S.
\newblock Josephson current in S-wave-superconductor Sr$_2$RuO$_4$ junctions.
\newblock {\em Physical Review B} {\bf 2003}, {\em 67},~184505.
\newblock
  doi:{\changeurlcolor{black}\href{https://doi.org/10.1103/physrevb.67.184505}{\detokenize{10.1103/physrevb.67.184505}}}.

\bibitem[Lu and Yip(2009)]{Lu2009}
Lu, C.K.; Yip, S.
\newblock Spin current and spin accumulation near a Josephson junction between
  a singlet and triplet superconductor.
\newblock {\em Physical Review B} {\bf 2009}, {\em 80},~024504.
\newblock
  doi:{\changeurlcolor{black}\href{https://doi.org/10.1103/physrevb.80.024504}{\detokenize{10.1103/physrevb.80.024504}}}.

\bibitem[{Yasui} \em{et~al.}(2020){Yasui}, {Inotani}, and {Nitta}]{Yasui2020}
{Yasui}, S.; {Inotani}, D.; {Nitta}, M.
\newblock {Coexistence phase of $^1$S$_{0}$ and $^3$P$_{2}$ superfluids in
  neutron stars}.
\newblock {\em \prc} {\bf 2020}, {\em 101},~055806.
\newblock
  doi:{\changeurlcolor{black}\href{https://doi.org/10.1103/PhysRevC.101.055806}{\detokenize{10.1103/PhysRevC.101.055806}}}.

\bibitem[Ding \em{et~al.}(2016)Ding, Rios, Dussan, Dickhoff, Witte, Carbone,
  and Polls]{Ding2016}
Ding, D.; Rios, A.; Dussan, H.; Dickhoff, W.H.; Witte, S.J.; Carbone, A.;
  Polls, A.
\newblock Pairing in high-density neutron matter including short- and
  long-range correlations.
\newblock {\em Physical Review C} {\bf 2016}, {\em 94},~025802.
\newblock
  doi:{\changeurlcolor{black}\href{https://doi.org/10.1103/physrevc.94.025802}{\detokenize{10.1103/physrevc.94.025802}}}.

\bibitem[Drischler \em{et~al.}(2017)Drischler, Krüger, Hebeler, and
  Schwenk]{Drischler2017}
Drischler, C.; Krüger, T.; Hebeler, K.; Schwenk, A.
\newblock Pairing in neutron matter: New uncertainty estimates and three-body
  forces.
\newblock {\em Physical Review C} {\bf 2017}, {\em 95},~024302.
\newblock
  doi:{\changeurlcolor{black}\href{https://doi.org/10.1103/physrevc.95.024302}{\detokenize{10.1103/physrevc.95.024302}}}.

\bibitem[Urban and Ramanan(2020)]{Urban2020}
Urban, M.; Ramanan, S.
\newblock Neutron pairing with medium polarization beyond the Landau
  approximation.
\newblock {\em Physical Review C} {\bf 2020}, {\em 101},~035803.
\newblock
  doi:{\changeurlcolor{black}\href{https://doi.org/10.1103/physrevc.101.035803}{\detokenize{10.1103/physrevc.101.035803}}}.

\bibitem[Ramanan and Urban(2021)]{Ramanan2021}
Ramanan, S.; Urban, M.
\newblock Pairing in pure neutron matter.
\newblock {\em The European Physical Journal Special Topics} {\bf 2021}, {\em
  230},~567--577.
\newblock
  doi:{\changeurlcolor{black}\href{https://doi.org/10.1140/epjs/s11734-021-00008-0}{\detokenize{10.1140/epjs/s11734-021-00008-0}}}.

\bibitem[{Krotscheck} \em{et~al.}(2023){Krotscheck}, {Papakonstantinou}, and
  {Wang}]{Krotscheck2023}
{Krotscheck}, E.; {Papakonstantinou}, P.; {Wang}, J.
\newblock {Triplet Pairing in Neutron Matter}.
\newblock {\em \apj} {\bf 2023}, {\em 955},~76.
\newblock
  doi:{\changeurlcolor{black}\href{https://doi.org/10.3847/1538-4357/acee7c}{\detokenize{10.3847/1538-4357/acee7c}}}.

\bibitem[Krotscheck and Wang(2026)]{Krotscheck2026}
Krotscheck, E.; Wang, J.
\newblock Variational theory and parquet diagrams for nuclear systems: a
  comprehensive study of neutron matter.
\newblock {\em The European Physical Journal A} {\bf 2026}, {\em 62},~77.
\newblock
  doi:{\changeurlcolor{black}\href{https://doi.org/10.1140/epja/s10050-026-01825-4}{\detokenize{10.1140/epja/s10050-026-01825-4}}}.

\bibitem[Richardson(1972)]{Richardson1972}
Richardson, R.W.
\newblock Ginzburg-Landau Theory of Anisotropic Superfluid Neutron-Star Matter.
\newblock {\em Physical Review D} {\bf 1972}, {\em 5},~1883--1896.
\newblock
  doi:{\changeurlcolor{black}\href{https://doi.org/10.1103/physrevd.5.1883}{\detokenize{10.1103/physrevd.5.1883}}}.

\bibitem[Fujita and Tsuneto(1972)]{Fujita1972}
Fujita, T.; Tsuneto, T.
\newblock The Ginzburg-Landau Equation
  for\textsuperscript{3}P\textsubscript{2}Pairing: Superfluidity in Neutron
  Stars.
\newblock {\em Progress of Theoretical Physics} {\bf 1972}, {\em 48},~766--782.
\newblock
  doi:{\changeurlcolor{black}\href{https://doi.org/10.1143/ptp.48.766}{\detokenize{10.1143/ptp.48.766}}}.

\bibitem[Sauls and Serene(1978)]{Sauls1978}
Sauls, J.A.; Serene, J.W.
\newblock P 2 3 pairing near the transition temperature in neutron-star matter.
\newblock {\em Physical Review D} {\bf 1978}, {\em 17},~1524--1528.
\newblock
  doi:{\changeurlcolor{black}\href{https://doi.org/10.1103/physrevd.17.1524}{\detokenize{10.1103/physrevd.17.1524}}}.

\bibitem[Muzikar \em{et~al.}(1980)Muzikar, Sauls, and Serene]{Muzikar1980}
Muzikar, P.; Sauls, J.A.; Serene, J.W.
\newblock P 2 3 pairing in neutron-star matter: Magnetic field effects and
  vortices.
\newblock {\em Physical Review D} {\bf 1980}, {\em 21},~1494--1502.
\newblock
  doi:{\changeurlcolor{black}\href{https://doi.org/10.1103/physrevd.21.1494}{\detokenize{10.1103/physrevd.21.1494}}}.

\bibitem[Sauls \em{et~al.}(1982)Sauls, Stein, and Serene]{Sauls1982}
Sauls, J.A.; Stein, D.L.; Serene, J.W.
\newblock Magnetic vortices in a rotatingP23neutron superfluid.
\newblock {\em Physical Review D} {\bf 1982}, {\em 25},~967--975.
\newblock
  doi:{\changeurlcolor{black}\href{https://doi.org/10.1103/physrevd.25.967}{\detokenize{10.1103/physrevd.25.967}}}.

\bibitem[Vulovic and Sauls(1984)]{Vulovic1984}
Vulovic, V.Z.; Sauls, J.A.
\newblock Influence of strong-coupling corrections on the equilibrium phase
  forP23superfluid neutron-star matter.
\newblock {\em Physical Review D} {\bf 1984}, {\em 29},~2705--2711.
\newblock
  doi:{\changeurlcolor{black}\href{https://doi.org/10.1103/physrevd.29.2705}{\detokenize{10.1103/physrevd.29.2705}}}.

\bibitem[Alpar \em{et~al.}(1984)Alpar, Langer, and Sauls]{Alpar1984}
Alpar, M.A.; Langer, S.A.; Sauls, J.A.
\newblock Rapid postglitch spin-up of the superfluid core in pulsars.
\newblock {\em The Astrophysical Journal} {\bf 1984}, {\em 282},~533.
\newblock
  doi:{\changeurlcolor{black}\href{https://doi.org/10.1086/162232}{\detokenize{10.1086/162232}}}.

\bibitem[Sedrakian and Shahabasyan(1980)]{Sedrakian1980}
Sedrakian, D.M.; Shahabasyan, K.M.
\newblock On a Mechanism of Magnetic Field Generation in Pulsars.
\newblock {\em Astrofizika} {\bf 1980}, {\em 16},~727.

\bibitem[Sedrakyan and Shahabasyan(1991)]{Sedrakian1991}
Sedrakyan, D.M.; Shahabasyan, K.M.
\newblock Superfluidity and magnetic field of pulsars.
\newblock {\em Soviet Physics Uspekhi} {\bf 1991}, {\em 161},~3--40.

\bibitem[Masuda and Nitta(2016)]{Masuda2016}
Masuda, K.; Nitta, M.
\newblock Magnetic properties of quantized vortices in neutronP23superfluids in
  neutron stars.
\newblock {\em Physical Review C} {\bf 2016}, {\em 93},~035804.
\newblock
  doi:{\changeurlcolor{black}\href{https://doi.org/10.1103/physrevc.93.035804}{\detokenize{10.1103/physrevc.93.035804}}}.

\bibitem[Mizushima \em{et~al.}(2017)Mizushima, Masuda, and
  Nitta]{Mizushima2017}
Mizushima, T.; Masuda, K.; Nitta, M.
\newblock P23superfluids are topological.
\newblock {\em Physical Review B} {\bf 2017}, {\em 95},~140503.
\newblock
  doi:{\changeurlcolor{black}\href{https://doi.org/10.1103/physrevb.95.140503}{\detokenize{10.1103/physrevb.95.140503}}}.

\bibitem[Yasui \em{et~al.}(2019{\natexlab{a}})Yasui, Chatterjee, and
  Nitta]{Yasui2019a}
Yasui, S.; Chatterjee, C.; Nitta, M.
\newblock Phase structure of neutron P23 superfluids in strong magnetic fields
  in neutron stars.
\newblock {\em Physical Review C} {\bf 2019}, {\em 99},~035213.
\newblock
  doi:{\changeurlcolor{black}\href{https://doi.org/10.1103/physrevc.99.035213}{\detokenize{10.1103/physrevc.99.035213}}}.

\bibitem[Yasui \em{et~al.}(2019{\natexlab{b}})Yasui, Chatterjee, Kobayashi, and
  Nitta]{Yasui2019b}
Yasui, S.; Chatterjee, C.; Kobayashi, M.; Nitta, M.
\newblock Reexamining Ginzburg-Landau theory for neutron P23 superfluidity in
  neutron stars.
\newblock {\em Physical Review C} {\bf 2019}, {\em 100},~025204.
\newblock
  doi:{\changeurlcolor{black}\href{https://doi.org/10.1103/physrevc.100.025204}{\detokenize{10.1103/physrevc.100.025204}}}.

\bibitem[Masuda and Nitta(2020)]{Masuda2020}
Masuda, K.; Nitta, M.
\newblock Half-quantized non-Abelian vortices in neutron 3P2 superfluids inside
  magnetars.
\newblock {\em Progress of Theoretical and Experimental Physics} {\bf 2020},
  {\em 2020}.
\newblock
  doi:{\changeurlcolor{black}\href{https://doi.org/10.1093/ptep/ptz138}{\detokenize{10.1093/ptep/ptz138}}}.

\bibitem[Gor'kov(1959)]{Gorkov1959}
Gor'kov, L.P.
\newblock Microscopic Derivation of the {Ginzburg--Landau} Equations in the
  Theory of Superconductivity.
\newblock {\em Soviet Physics JETP} {\bf 1959}, {\em 9},~1364--1367.

\bibitem[Andreev(1964)]{Andreev1964}
Andreev, A.F.
\newblock The thermal conductivity of the intermediate state in
  superconductors.
\newblock {\em Soviet Physics JETP} {\bf 1964}, {\em 19},~1228--1231.

\bibitem[Beenakker and van Houten(1991)]{Beenakker1991}
Beenakker, C.W.J.; van Houten, H.
\newblock {Josephson} current through a superconducting quantum point contact
  shorter than the coher\ ence length.
\newblock {\em Physical Review Letters} {\bf 1991}, {\em 66},~3056--3059.
\newblock
  doi:{\changeurlcolor{black}\href{https://doi.org/10.1103/PhysRevLett.66.3056}{\detokenize{10.1103/PhysRevLett.66.3056}}}.

\bibitem[Eilenberger(1968)]{Eilenberger1968}
Eilenberger, G.
\newblock Transformation of {Gorkov}'s equation for type {II} superconductors
  into transport-like eq\ uations.
\newblock {\em Zeitschrift f{\"u}r Physik} {\bf 1968}, {\em 214},~195--213.
\newblock
  doi:{\changeurlcolor{black}\href{https://doi.org/10.1007/BF01379803}{\detokenize{10.1007/BF01379803}}}.

\bibitem[Eschrig(2000)]{Eschrig2000}
Eschrig, M.
\newblock Distribution functions in nonequilibrium theory of superconductivity
  and Andreev spectroscopy in unconventional superconductors.
\newblock {\em Physical Review B} {\bf 2000}, {\em 61},~9061--9076.
\newblock
  doi:{\changeurlcolor{black}\href{https://doi.org/10.1103/physrevb.61.9061}{\detokenize{10.1103/physrevb.61.9061}}}.

\end{thebibliography}

\end{document}